\pdfoutput=1

\documentclass[
 reprint,
 superscriptaddress,
 amsmath,amssymb,
 aps,
 prx,%
 longbibliography,
 preprintnumbers,%
]{revtex4-2}

\usepackage[T1]{fontenc}
\usepackage{lmodern}
\usepackage{graphicx}
\usepackage{bm}
\usepackage{xcolor}
\usepackage[colorlinks=true,allcolors=blue]{hyperref}
\usepackage{enumitem}
\graphicspath{{figures/}}

\newif\ifshownotes
\shownotesfalse

\newcommand{\sectionleads}[1]{\noindent\textit{Section leads: #1}\par\medskip}

\newcommand{\contribauthors}[1]{\noindent\textit{#1}\par\smallskip}

\makeatletter
\def\@collaboration@present#1#2#3#4{%
 \par\begingroup\frontmatter@collaboration@above\@affilID@def{}\@tempcnta\z@
 \@author@present{}{\textbf{\ignorespaces#3\unskip}}{#4}\par\endgroup\set@listcomma@list#1}%
\def\frontmatter@collaboration@above{\addvspace{4pt}}%
\makeatother

\let\contactemail\email
\renewcommand{\email}[1]{}

\begin{document}

\preprint{FERMILAB-CONF-26-0938-AD-CMS-CSAID-ETD-LBNF-LDRD-PPD-SQMS-TD}

\title{Fast Machine Learning for Science: A Community Vision\texorpdfstring{\\[8pt]\includegraphics[width=2.2cm]{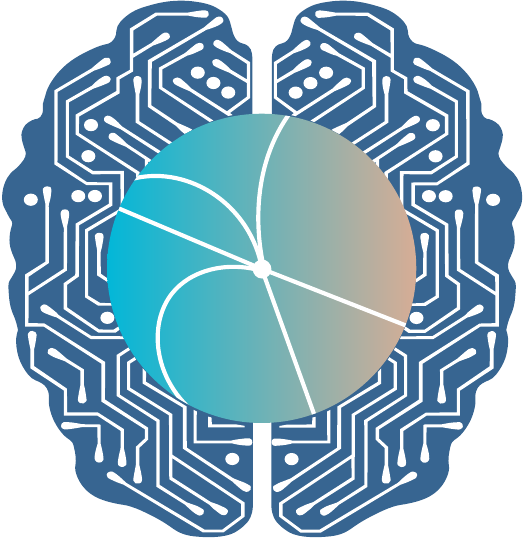}}{}}%

\collaboration{Editors}\noaffiliation
\author{Javier Duarte}
\contactemail{jduarte@ucsd.edu}
\affiliation{University of California San Diego, La Jolla, California, USA}
\author{Ryan Kastner}
\affiliation{University of California San Diego, La Jolla, California, USA}
\author{Thea Aarrestad}
\affiliation{ETH Zurich, Zurich, Switzerland}
\author{Gert Cauwenberghs}
\affiliation{University of California San Diego, La Jolla, California, USA}
\author{Yuan-Tang Chou}
\affiliation{National Tsing Hua University, Hsinchu, Taiwan}
\author{Philip Harris}
\affiliation{Massachusetts Institute of Technology, Cambridge, Massachusetts, USA}
\author{Tae Min Hong}
\affiliation{University of Pittsburgh, Pittsburgh, Pennsylvania, USA}
\author{Maira Khan}
\affiliation{Fermi National Accelerator Laboratory, Batavia, Illinois, USA}
\author{Zepeng Li}
\affiliation{University of Hawai`i at M\={a}noa, Honolulu, Hawai`i, USA}
\author{Mia Liu}
\affiliation{Purdue University, West Lafayette, Indiana, USA}
\author{Yue Ma}
\affiliation{University of California San Diego, La Jolla, California, USA}
\author{Benedikt Maier}
\affiliation{Imperial College London, London, United Kingdom}
\author{Joey McClenaghan}
\affiliation{General Atomics, San Diego, California, USA}
\author{David W. Miller}
\affiliation{University of Chicago, Chicago, Illinois, USA}
\author{Corrinne Mills}
\affiliation{University of Illinois Chicago, Chicago, Illinois, USA}
\author{Jennifer Ngadiuba}
\affiliation{Fermi National Accelerator Laboratory, Batavia, Illinois, USA}
\author{Joseph D. Osborn}
\affiliation{Brookhaven National Laboratory, Upton, New York, USA}
\author{Rayan Saab}
\affiliation{University of California San Diego, La Jolla, California, USA}
\author{Jan-Frederik Schulte}
\affiliation{Purdue University, West Lafayette, Indiana, USA}
\author{Nhan Tran}
\affiliation{Fermi National Accelerator Laboratory, Batavia, Illinois, USA}

\collaboration{Contributors}\noaffiliation
\author{Daniel Abadjiev}
\affiliation{University of Chicago, Chicago, Illinois, USA}
\author{G Abarajithan}
\affiliation{University of California San Diego, La Jolla, California, USA}
\author{Sagar Addepalli}
\affiliation{SLAC National Accelerator Laboratory, Menlo Park, California, USA}
\author{Divij Agarwal}
\affiliation{Purdue University, West Lafayette, Indiana, USA}
\author{Samer Ali}
\affiliation{Arizona State University, Tempe, Arizona, USA}
\author{Kevin H. Alvarez}
\affiliation{Imperial College London, London, United Kingdom}
\author{Chiara Amendola}
\affiliation{Carnegie Mellon University, Pittsburgh, Pennsylvania, USA}
\author{Benedict Armstrong}
\affiliation{Max Planck Institute for Intelligent Systems, T\"ubingen, Germany}
\affiliation{ELLIS Institute T\"ubingen, T\"ubingen, Germany}
\affiliation{ETH Zurich, Zurich, Switzerland}
\author{Aman Arora}
\affiliation{Arizona State University, Tempe, Arizona, USA}
\author{Akbota Assan}
\affiliation{University of California San Diego, La Jolla, California, USA}
% ...

\date{\today}

\begin{abstract}
  The fast machine learning (ML) community has demonstrated that ML can operate within the real-time constraints of scientific experiments.
  This roadmap draws on 65 contributions to the 7th Fast Machine Learning for Science Conference and looks ahead 5--10 years.
  Over this period, the field is expanding beyond particle physics into many other domains such as fusion energy, quantum computing, neutrino and dark matter experiments, gravitational-wave astronomy, accelerator control, materials science, and superconducting magnets, and its focus is shifting from fast inference toward adaptive, closed-loop scientific instruments for current and future experiments.
  We review progress and identify open challenges in efficient algorithms, hardware and toolchains, intelligence at the sensor, real-time ML across science, inference as a service, and community infrastructure and benchmarks, as well as emerging directions such as foundation models and artificial intelligence (AI) agents.
  For each area, we propose shared milestones for the community.
\end{abstract}

\maketitle

\tableofcontents%

\section{Introduction and outlook}
\label{sec:intro}
\sectionleads{Javier Duarte, Thea Aarrestad, and Nhan Tran}

Scientific discovery is increasingly limited by our ability to process vast amounts of data.
Scientific experiments produce data at rates that challenge the capabilities of conventional computing architectures, while also requiring decisions within timeframes ranging from nanoseconds to milliseconds.
At particle colliders, which collisions to store or permanently discard must be decided in microseconds.
In fusion experiments, plasma instabilities need to be identified and mitigated as they are developing.
In quantum computing, errors need to be detected and corrected on timescales set by the dynamics of the underlying system, typically from nanoseconds to microseconds.
Across all of these domains, the ability to extract information and act on it in real time defines the scientific reach of the experiment.

Machine learning (ML) offers a powerful way to address these challenges.
However, whereas progress in ML has largely been driven by increasing model capacity, training datasets, and compute, scientific instruments often need to operate in a regime where latency, throughput, power consumption, and reliability impose strict constraints on the algorithms that can be deployed.
The Fast Machine Learning for Science (Fast ML) community addresses this by prioritizing hardware-software co-design, novel computing architectures, and high-fidelity deployment of ML algorithms in real-time scientific systems.

Over the past decade, the Fast ML community has demonstrated that sophisticated ML algorithms can operate within the real-time constraints of scientific experiments~\cite{Duarte:2018ite,Deiana:2021niw,Summers:2026gqa}.
Neural networks are now deployed in hardware triggers at the CERN Large Hadron Collider (LHC), performing nanosecond inference.
Advances in quantization techniques, knowledge distillation, efficient neural architectures, and automated hardware generation have extended the complexity of models that can be deployed in real-time systems.
Emerging computing architectures are also opening new opportunities for embedded intelligence throughout the full data acquisition pipeline.

\begin{figure*}
    \centering
    \includegraphics[width=0.99\linewidth]{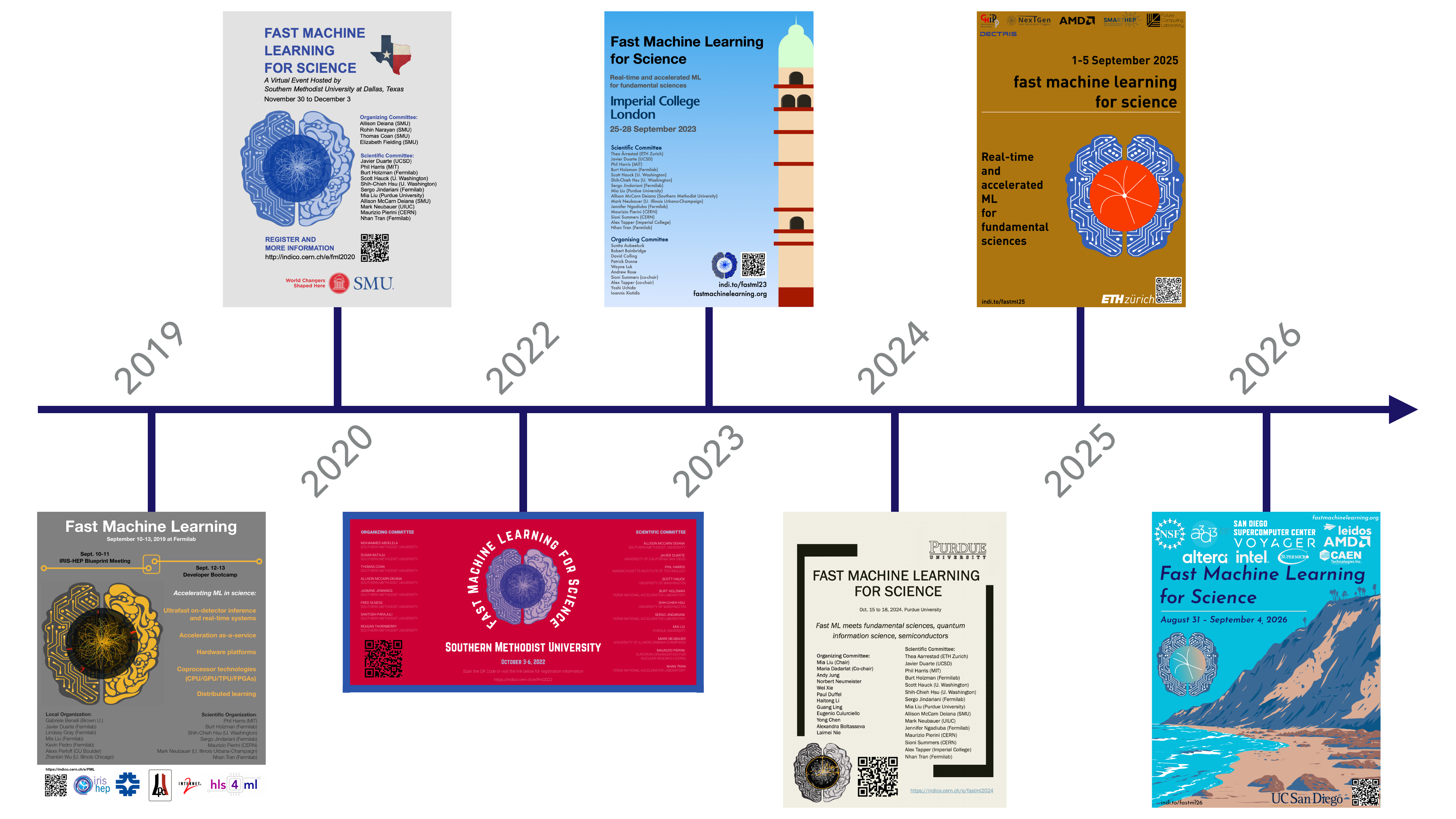}
    \caption{Editions of the Fast Machine Learning for Science Conference.}
    \label{fig:conference_timeline}
\end{figure*}

Neural networks in the data acquisition chain of a physics experiment were first proposed for track finding in high-energy physics (HEP) as early as 1987~\cite{Denby:1987rk}.
The Fast ML community was formed around 2017 with the development of hls4ml~\cite{Duarte:2018ite,fastml_hls4ml}, an open-source software package for translating neural networks into highly efficient firmware.
A first Fast ML workshop at Fermilab in 2019 grew into the conference series listed in Table~\ref{tab:history} and Fig.~\ref{fig:conference_timeline}: seven editions on two continents, including one held virtually in 2020 due to the COVID-19 pandemic.
Over the same period, the number of contributions grew about fourfold, and the scope widened from particle physics to astrophysics, materials science, quantum information science, and fusion, fields united by the need for low-latency, high-bandwidth processing.

\begin{table}[htb]
    \caption{\label{tab:history}Editions of the Fast Machine Learning for Science Conference and the number of contributions to each, as listed in each event's Indico timetable.
        SMU stands for Southern Methodist University.}
    \begin{ruledtabular}
        \begin{tabular}{llr}
            Dates                    & Host                    & Contributions \\
            \colrule 10--13 Sep 2019 & Fermilab                & 33            \\
            30 Nov--3 Dec 2020       & SMU (virtual)           & 47            \\
            3--6 Oct 2022            & SMU                     & 67            \\
            25--28 Sep 2023          & Imperial College London & 82            \\
            15--18 Oct 2024          & Purdue University       & 125           \\
            1--5 Sep 2025            & ETH Z\"urich            & 126           \\
            31 Aug--4 Sep 2026       & UC San Diego            & 125           \\
        \end{tabular}
    \end{ruledtabular}
\end{table}
The informal collaboration behind the series has since become a nonprofit, the Fast ML Research Foundation (Sec.~\ref{sec:talk128}), and the 2026 edition was the first to accept and review extended abstracts, 18 of which were accepted and are available on OpenReview~\cite{Eghtesad:2026fastml,Gaur:2026fastml,Sneiderman:2026fastml,Yoo:2026fastml,Chung:2026fastml,Tahseen:2026fastml,GaytanVillarreal:2026fastml,Maczan:2026fastml,Vage:2026fastml,Sloot:2026fastml,das2026scaling,Assan:2026fastml,Sorenson:2026fastml,Ehrle:2026fastml,Jin:2026fastml,Hasnip:2026fastml,talk72_fastML26,Sherwood:2026fastml}.

\begin{figure*}[tb]
    \centering
    \includegraphics[width=\textwidth]{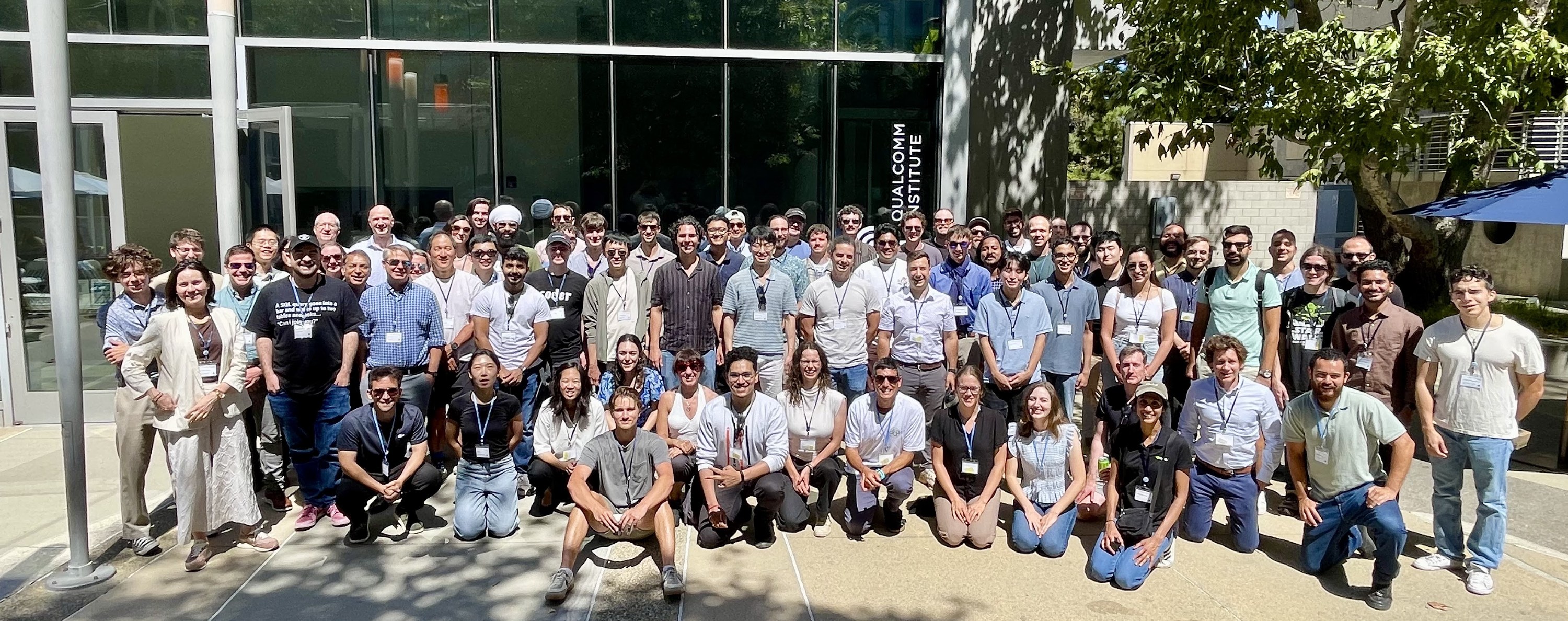}
    \caption{\label{fig:groupphoto}Participants of the 7th Fast Machine Learning for Science Conference in front of the Qualcomm Institute at UC San Diego on September 3, 2026.
        Photo: Ian Swirka.}
\end{figure*}

The 7th Fast Machine Learning for Science Conference, held at UC San Diego from August 31 to September 4, 2026, brought together about 200 researchers (Fig.~\ref{fig:groupphoto}) working on technologies and strategies to accelerate deep learning and inference for scientific discovery, with applications in particle physics, neutrino and dark matter experiments, fusion energy, quantum computing, gravitational-wave astronomy, accelerator operations, and beyond.

\subsection*{The path forward}

In the past few years, the rise of large language models (LLMs) and agentic artificial intelligence (AI) has led to an explosion in the number of ideas, hypotheses, theoretical calculations, and simulations that can be generated and explored.
Agentic systems now propose hypotheses, write and debug analysis code, and iterate on results with little human intervention~\cite{lu2024aiscientist,gottweis2025coscientist,mitchener2025kosmos,novikov2025alphaevolve}, and AI coding agents are rapidly becoming capable software engineers~\cite{jimenez2024swebench,yang2024sweagent}.
Early demonstrations in autonomous laboratories~\cite{boiko2023coscientist,szymanski2023alab} show the same trend.
Most recently, teams of AI agents were reported to have generated a large catalog of candidate biological discoveries in about two months, with funding now offered to outside scientists to test them~\cite{nolan2026fortune}.
However, these hypotheses remain unconfirmed until they are tested.
In this world, the central bottleneck is no longer generating ideas but \emph{experimentation}: measuring, validating, and falsifying them at the pace they are produced.
This is where the Fast ML community comes in.
Fast, low-latency, high-throughput, and reliable ML embedded in instruments can close the loop between hypothesis and measurement, so that experiments keep pace with ideas.
The community has existed for nearly a decade, and it is now essential to build on it to advance community science and accelerate scientific discovery.

Looking ahead, we anticipate that the role of ML in scientific experiments will grow further.
Moving computation closer to the sensor reduces data movement and enables feature extraction before conventional algorithms.
Learned representations could replace task-specific algorithms, similar to foundation models in language modeling.
Online learning and real-time feedback could enable instruments to adapt to changing detector conditions.
This requires progress across several interconnected research directions:
\begin{itemize}
    \item Software-hardware co-design: Designing algorithms where the computational structure, numerical precision, and memory requirements are optimized jointly with the underlying hardware.
    \item Intelligent sensors: Moving inference, feature extraction, compression, and learning closer to the sensor, with the goal of preserving scientifically relevant information while reducing data movement and downstream compute demands.
    \item Scalable and heterogeneous computing: Developing toolchains and distributed inference architectures that span the computing stack, from embedded devices and custom silicon to large-scale accelerator clusters and high-performance computing (HPC).
    \item Reliable and robust algorithms: Establishing methods for real-time uncertainty quantification, robustness, calibration, monitoring, and fault tolerance.
    \item Adaptive algorithms: Extending fast inference to online learning, real-time control, and autonomous operations, while ensuring stability and safety.
    \item Shared community infrastructure: Developing open-source software, benchmark datasets, and accessible hardware platforms that allow for reproducible comparisons and transfer of technologies across disciplines.
\end{itemize}

Pursuing these directions also requires that we connect with the broader AI community, which is developing many of the capabilities we must interface with.
In particular, \emph{digital twins} of instruments, detectors, and experimental facilities, each coupled to its physical counterpart through bidirectional data flows~\cite{nasem2024digitaltwins}, can accelerate development by providing realistic simulation environments for training, validating, and stress-testing Fast ML models before deployment.
Digital twins are also needed to build robust physical systems.
Likewise, agentic AI can help to automate the design, calibration, and operation of such systems.
Enabling these advances means co-developing standards, benchmarks, and interfaces with the wider AI community, so that Fast ML in the experiment and AI for discovery are connected parts of one workflow.

This roadmap builds on the contributions presented at the 2026 Fast Machine Learning for Science Conference and looks at the future of fast ML for science over the next 5--10 years.
Section~\ref{sec:algorithms} discusses algorithmic developments for resource- and latency-constrained inference.
Section~\ref{sec:hardware} addresses hardware architectures and toolchains.
In Sec.~\ref{sec:sensor}, methods for on-sensor inference are discussed.
Section~\ref{sec:realtime} discusses applications across scientific domains.
Section~\ref{sec:service} introduces methods for inference as a service at scale.
In Sec.~\ref{sec:emerging}, emerging directions in foundation models, agentic workflows, and closed-loop instruments are discussed.
Finally, in Sec.~\ref{sec:community}, we address community infrastructure, benchmarks, and collaborative efforts needed to support these developments.
Each section opens with an overview by its section leads, followed by short contributions based on the invited and contributed talks presented at the conference.

\section{Algorithms}
\label{sec:algorithms}
\sectionleads{Rayan Saab, Philip Harris, and Jennifer Ngadiuba}

At the LHC, a Level-1 (L1) trigger has only microseconds to select collisions for further processing.
Several contributions in this section show how the structure of the data can guide the design of algorithms that operate under such constraints.
The SAL-T and PHAT-JeT architectures exploit the spatial organization of particles within jets, HEPTv2 uses locality to reconstruct charged-particle tracks, and LEAF maps parts of an attention model to lookup tables (LUTs) on a field-programmable gate array (FPGA).
Other contributions examine how much a model can be compressed while retaining sensitivity to rare signals.
These include quantization methods that compensate for rounding errors, tensor networks for anomaly detection, and compact models that learn anomaly scores or shared event representations from larger models.
The section also covers joint optimization of trigger stages, low-cost uncertainty estimates from logic gates, on-chip learning for real-time control, and physics-informed simulation of particle energy loss.

Over the next five to ten years, several challenges must be addressed.
Among them is predicting how architecture design choices and numerical precision affect a scientific result and the cost of obtaining it on hardware.
For example, with a collider trigger, this requires measuring the fraction of rare signals retained at the background acceptance rates used in operation.
Milestones toward resolving these challenges include error bounds that connect quantization on calibration data to downstream observables, and comparisons of complete trigger chains that measure signal efficiency, latency, and resource use under the same operating conditions.
Demonstrating on collision data that several trigger selections can share one event representation while meeting their rate and latency budgets would mark a further step toward deployment.
For accelerated simulation, a corresponding milestone is to reproduce energy-loss distributions over complete particle trajectories in realistic detector geometries while achieving end-to-end speedup.

\subsection{Beyond rounding: Error-shaping quantization for fast neural network inference}
\label{sec:talk124}
\contribauthors{\textbf{Rayan Saab}}
Modern neural networks achieve remarkable performance, but their size and computational cost can make deployment challenging, particularly in settings with constraints on memory, latency, or energy.
Quantization addresses these issues by replacing high-precision weights and activations with low-precision representations.
The challenge in quantization is to preserve the input-output behavior of the trained model.
Recent works treat post-training quantization as an error-shaping problem.
For example, using a small calibration set, greedy path-following quantization (GPFQ) and its stochastic counterpart (SPFQ) sequentially quantize weights while compensating for accumulated output error~\cite{LybrandSaab2021,ZhangSaab2026SPFQ}.
These algorithms require no retraining and admit rigorous analysis, including full-network guarantees for SPFQ.
Similarly, OPTQ, also known as GPTQ~\cite{FrantarEtAl2023GPTQ}, is a widely used algorithm that uses least-squares updates to compensate for rounding errors within a layer.
However, it does not explicitly account for the fact that quantizing earlier layers also changes the inputs seen by later layers.
Given layer weights $W$, Qronos~\cite{ZhangEtAl2026Qronos} addresses this mismatch by targeting
\[
    \min_{Q:\,Q_{ij}\in\mathcal{A}}
    \bigl\|XW-\widetilde{X}Q\bigr\|_\mathrm{F}^2.
\]
Here $X$ and $\widetilde{X}$ contain calibration activations from the original and partially quantized networks, and $\mathcal{A}$ is the quantization alphabet.
Alternating error correction with least-squares diffusion allows the remaining weights to compensate for both inherited mismatch and new rounding errors~\cite{ZhangEtAl2026Qronos}, and an analysis of the method provides accompanying error guarantees~\cite{ZhangEtAl2025ProvablePTQ}.
In practice, Qronos improves on OPTQ at matched low-bit settings and is compatible with commonly used transformations such as QuaRot~\cite{AshkboosEtAl2024QuaRot} and SpinQuant~\cite{LiuEtAl2025SpinQuant}.

Recent results for OPTQ connect regularized calibration error to population error~\cite{GeorgeSaab2026Generalization}.
A central remaining challenge is to extend such generalization guarantees to entire trained networks.
This requires understanding error propagation through (among other things) attention, residual connections, and nonlinearities.
For scientific applications, the relevant accuracy criteria must also account for rare events, distribution tails, and downstream observables where appropriate.
We will therefore need calibration procedures and rigorous bounds that reflect these requirements.
Progress will likely depend on closer interaction between quantization theory, algorithms, hardware, and domain applications.
Indeed, methods should select precision using both error estimates and measured costs, and be evaluated not only on error but also on end-to-end latency, memory traffic, and energy.
This will require better mathematical understanding of these costs as a function of quantization design choices.
The aim is to determine how few bits a scientific task needs, with a quantifiable loss in the quantities that matter.

\subsection{Efficient attention architectures for real-time jet tagging at the LHC: SAL-T and PHAT-JeT}
\label{sec:talk003}
\contribauthors{Aaron Wang, Abhijith Gandrakota, Alan Xia, Chang Sun, Javier Duarte, Jennifer Ngadiuba, Richard Cavanaugh, Vaibhav Lohia, and \textbf{Zihan Zhao}}

\begin{figure}[tb]
    \includegraphics[width=\columnwidth]{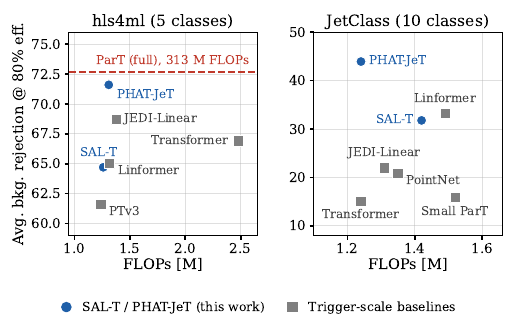}
    \caption{\label{fig:talk003}Average background rejection at 80\% signal efficiency versus FLOPs for trigger-scale ($\sim$1--2.5\,MFLOP, single attention layer) jet taggers on the hls4ml (left) and JetClass (right) benchmarks~\cite{Wang:2026lqb}.
    The dashed line marks the unconstrained Particle Transformer at $\sim$240$\times$ the compute.
    HEPT and PointNet (rejection below 30 on hls4ml) are omitted for clarity.}
\end{figure}

Transformers are the most accurate jet taggers at the LHC, but the Level-1 trigger, which must decide within microseconds on FPGAs, leaves room for only $\mathcal{O}(10^3)$ parameters and $\mathcal{O}(1)$ million floating-point operations (MFLOP) per jet.
We presented two attention architectures that bring physics-motivated structure into this regime instead of shrinking general-purpose networks.
SAL-T~\cite{Wang:2025dky} makes Linformer's low-rank attention spatially aware: constituents are ordered by $k_{\mathrm{T}}=p_{\mathrm{T}}\Delta R$, the key and value projections are partitioned so that each projected token summarizes a localized group of particles, and a depthwise convolution over the attention logits mixes neighboring particles.
At linear cost, it matches a full-attention transformer on the hls4ml dataset (81.2\% versus 81.3\% accuracy) with roughly one third of the FLOPs.
PHAT-JeT~\cite{Wang:2026lqb} keeps exact attention but confines it to fixed-size patches, restores global context through attention over pooled patch tokens, and adds a geometric message-passing module, a depthwise convolution over a coarse $(\eta,\phi)$ grid, that supplies detector-plane locality.
At $\sim$1.3\,MFLOP it achieves the best accuracy and background rejection among trigger-scale models on hls4ml, JetClass, Top Tagging, and Quark--Gluon, within 2\% of a 240$\times$ larger Particle Transformer~\cite{Qu:2022mxj} on hls4ml (Fig.~\ref{fig:talk003}), and its performance is independent of the constituent ordering as long as training and inference agree, so no additional real-time sorting is needed.
The common lesson is that in the low-capacity regime, inductive bias substitutes for scale.

Three challenges remain.
First, neither model has yet been synthesized to firmware: attention, softmax, partitioning, and patch pooling need resource-aware implementations in hls4ml~\cite{Duarte:2018ite} and quantization-aware training, and FLOP counts remain a poor predictor of FPGA resources and latency, as the JEDI-linear deployment showed~\cite{Que:2025mhf}.
Second, within the trigger budget the accuracy frontier is nearly flat in compute: on hls4ml, tripling the FLOPs of PHAT-JeT changes accuracy by 0.2\%, and most trigger-scale architectures land within 0.5\% of each other at matched cost, so it is not yet understood whether the binding constraint is the training data or the priors themselves, and therefore how a larger HL-LHC budget should be spent.
Third, validation on real detector data with pileup, and extension to tracking, pileup mitigation, and anomaly detection, are open.
Over the next 5--10 years, we expect, and need, a co-design loop in which architectures are scored directly on synthesized resources and latency rather than FLOPs, standardized trigger-level benchmarks that report hardware metrics, and, with the HL-LHC Level-1 upgrade providing particle-flow inputs, the first attention-based taggers running in the trigger.

\subsection{LEAF: LUT-aware efficient attention on FPGAs}
\label{sec:talk070}
\contribauthors{\textbf{Arianna Cox}, Chang Sun, Lauri Laatu, Benedikt Maier, Aadeesh Sharma, Leo Rozanov, Wayne Luk, Alexander Tapper, Maria Spiropulu, and Zhiqiang Que}

Transformers are promising for real-time intelligent systems, but their deployment in ultra-low-latency applications remains limited.
For applications like the trigger systems at CERN, models must be large enough to perform well, small enough to fit on an FPGA, and fast enough to meet the sub-microsecond timescales, yet the pairwise attention that lets transformers capture relationships across data also carries a high arithmetic complexity that makes them costly to implement in hardware.

We introduce LEAF (LUT-aware Efficient Attention on FPGAs)~\cite{LEAF2026}, which combines heterogeneous quantization and LUT-aware training to map compact transformer models into hardware-efficient lookup-table structures.
LEAF converts the query, key, and value projections and the final output feed-forward layer into table-based layers to create the first nanosecond-scale LUT-aware transformer for FPGAs.
The end-to-end workflow is easy to implement, using the HGQ-LUT method~\cite{hgqlut} for LUT-aware training and Alkaid~\cite{Sun:2026alkaid} for register-transfer level (RTL) generation and optimization.
The LEAF transformer and Linformer~\cite{Wang:2020linformer} layers have been incorporated into the open-source high-granularity quantization (HGQ)~\cite{hgq} repository for the wider Fast ML community.

\begin{figure}[tb]
    \includegraphics[width=\columnwidth]{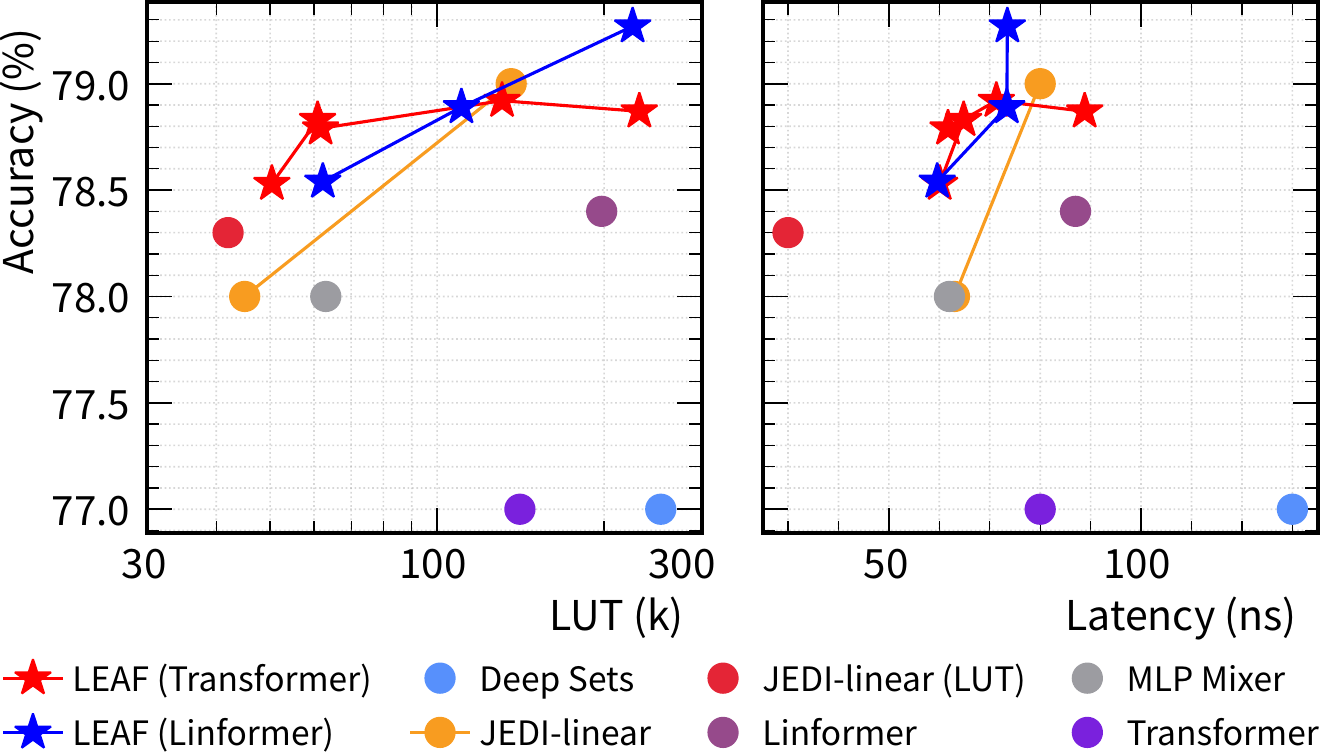}
    \caption{\label{fig:talk070}Accuracy against LUT usage and latency for jet tagging models with 32 input particles.
    We compare LEAF transformers and Linformers~\cite{LEAF2026} to the first microsecond-scale transformer and Linformers~\cite{Laatu:2025xsw}, Deep Sets~\cite{Laatu:2025xsw}, MLP Mixer~\cite{mlpmixer} and JEDI-linear~\cite{Que:2025mhf,Sun:2026alkaid} models.}
\end{figure}

We compare LEAF to other models on a jet-tagging task using the hls4ml LHC jet dataset~\cite{pierini_hls4ml_2020}.
Figure~\ref{fig:talk070} shows this comparison for models with 32 input particles.
We see an improvement in accuracy by 1.8 percentage points while using 2.9 times fewer LUTs than the previous state-of-the-art sub-microsecond transformer~\cite{Laatu:2025xsw}.
LEAF also achieves better accuracy-latency-resource trade-offs than previous models such as Deep Sets~\cite{Laatu:2025xsw} and MLP Mixer~\cite{mlpmixer} and brings transformers onto the Pareto front with other state-of-the-art models such as JEDI-linear~\cite{Que:2025mhf}.
These results show that LUT-aware mixed-precision training is an effective approach for deploying transformers in latency-critical applications.

Looking ahead, the ability of attention to learn complex relationships between particles makes transformers a natural choice for particle-level trigger data.
Their cost has kept them out of ultra-low-latency systems until now, but LEAF lowers that barrier and makes them more viable for real-time deployment on trigger systems.
We envision applying LEAF to tasks such as anomaly detection and foundation models, where modeling subtle correlations and contextual relationships between particles is essential.

\subsection{HEPTv2: End-to-end efficient point transformer for charged-particle reconstruction}
\label{sec:talk050}
\contribauthors{Siqi Miao, Shitij Govil, Jack Patrick Rodgers, Mia Liu, Javier Duarte, Shih-Chieh Hsu, \textbf{Yuan-Tang Chou}, Pan Li, Arnav Chandra Singh, Chia-En Chang, Divij Agarwal, Bo-Cheng Lai, Yu-Hao Hu, Karma Luitel, Yue Xu, and \textbf{Jan-Frederik Schulte}}

\begin{figure}[tb]
    \includegraphics[width=0.8\columnwidth]{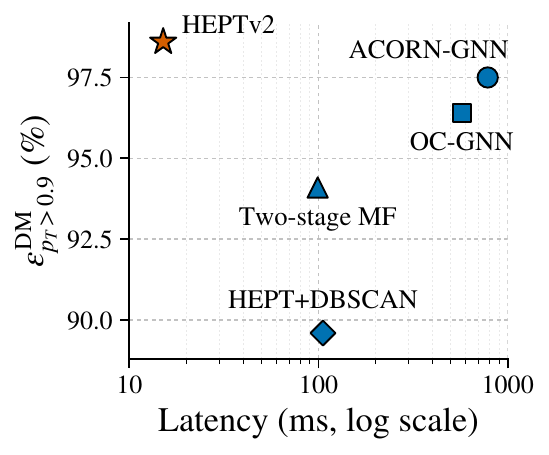}
    \caption{\label{fig:talk050}Trade-off between DM efficiency and latency for all compared methods on TrackML, with latency on a logarithmic scale.
    HEPTv2 increases DM efficiency while significantly reducing latency.}
\end{figure}

Higher pileup at the High-Luminosity LHC (HL-LHC) demands faster charged-particle tracking without sacrificing accuracy.
We presented HEPTv2~\cite{Miao:2026yvl}, a single end-to-end point transformer.
Building on HEPT~\cite{Miao:2024oqy}, its encoder uses locality-sensitive hashing (LSH) to serialize hits for local attention, while a sectorized decoder predicts tracks directly without graph construction or clustering.
On TrackML's pixel-detector benchmark~\cite{Amrouche:2019wmx}, it achieves 98.6\% double-majority (DM) efficiency and a 0.8\% fake rate, using 15.1\,ms and 0.4\,GB per event on one NVIDIA A100.
Compared with ACORN-GNN~\cite{ExaTrkX:2021abe} and two-stage MaskFormer~\cite{VanStroud:2024fau}, DM efficiency improves by 1.1 and 4.5 percentage points, respectively, with about $52\times$ and $7\times$ faster inference (Fig.~\ref{fig:talk050}).

Three challenges remain.
First, we need to extend HEPTv2 to full-detector inputs with pixel and strip measurements in experiment-specific geometries and integrate it with downstream ambiguity resolution and track fitting.
Second, we must test robustness under higher pileup and broader detector effects, and understand merged, split, and duplicate tracks.
Third, quantization and fused kernels could further reduce latency and memory use.
Over the next 5--10 years, we expect locality-aware end-to-end transformers to become practical methods for HL-LHC-era tracking, with the lesson that preserving locality matters more than using a graph also carrying over to other sparse, irregular reconstruction problems.

To move toward trigger-level latency, we implemented a full HEPT attention layer in Vitis HLS with 8-bit fixed-point arithmetic.
HEPT's local LSH attention parallelizes naturally and maps onto a streaming dataflow architecture.
An approximate bucket sort replaces the costly comparison-based sort, trading about 1\% accuracy for a $20\times$ resource reduction.
Events of up to 600 hits fit on an AMD Alveo U250, with latency scaling linearly in sequence length.
We also replaced the $\mathcal{O}(N^2)$ DBSCAN clustering with a sort based on principal component analysis (PCA) followed by sliding-window clustering.
This matches DBSCAN's efficiency (87.0\% versus 86.8\%) with about 5\% of the computation, at 308 clock cycles and 0.32M events/s.

\subsection{Real-time quantum-inspired algorithms for anomaly detection in collider triggers}
\label{sec:talk032}
\contribauthors{\textbf{Sagar Addepalli}, Deniz Yilmaz, Prajita Bhattarai, Abhilasha Dave, and Julia Gonski}

Tensor networks (TNs) are factorized representations of high-dimensional tensors.
They were developed for quantum many-body physics, most notably as the matrix product states (MPS) that underlie the density-matrix renormalization group~\cite{PhysRevLett.69.2863,Or_s_2014}, and have since been adopted as trainable machine-learning models~\cite{NIPS2016_5314b967,wang2020anomalydetectiontensornetworks}.
A TN replaces a dense weight tensor with a chain of small tensors joined by contracted bond indices.
The bond dimension $b$ sets both the model's capacity and its size, which grows only polynomially in $b$.
This structural sparsity makes TNs a natural fit for latency- and resource-constrained inference~\cite{Coppi_2026}.

We apply this idea to unsupervised anomaly detection at the Level-1 trigger with a spaced matrix product operator (SMPO)~\cite{addepalli2026hardwareawaretensornetworksrealtime}.
The SMPO is trained on simulated background, dominated by quantum chromodynamics (QCD) multijet events, from the ADC2021 dataset~\cite{govorkova2021lhcphysicsdatasetunsupervised}.
Each of the 19 L1-resolution objects (four electrons, four muons, ten jets, and the missing transverse momentum) enters as one site carrying its $(p_\mathrm{T}, \eta, \phi)$ three-vector.
Site ordering matters for MPS-type models since the nodes are not fully connected.
We therefore derive this ordering from the entropy of the training data, so that strongly correlated objects are placed next to each other and a smaller bond dimension provides sufficient learning capacity.
The compression structure and training target are optimized for anomaly detection performance of the model~\cite{addepalli2026hardwareawaretensornetworksrealtime} on benchmark datasets of signals from physics beyond the standard model (BSM).

With $b=4$, the SMPO matches the best neural network baselines of Ref.~\cite{Govorkova:2021utb} at a false-positive rate (FPR) of $10^{-5}$, for example reaching a true-positive rate (TPR) of 6.35\% for $A\to4\ell$.
It does so with 936 parameters and 1255 multiply-accumulate operations (MACs), about an order of magnitude fewer than a comparable dense network.
The model is fully linear, and its local contractions can be evaluated in parallel with logarithmic depth in the number of sites.
With 16-bit post-training quantization, it synthesizes on an FPGA with no digital signal processor (DSP) usage and no measurable loss in performance, at a latency of 369\,ns.
This latency can be reduced further by splitting the bond dimension of one SMPO layer across two layers, exploiting the linearity of the network to reduce the computational complexity, which is quadratic in the bond dimension.

\begin{figure}[tb]
    \includegraphics[width=\columnwidth]{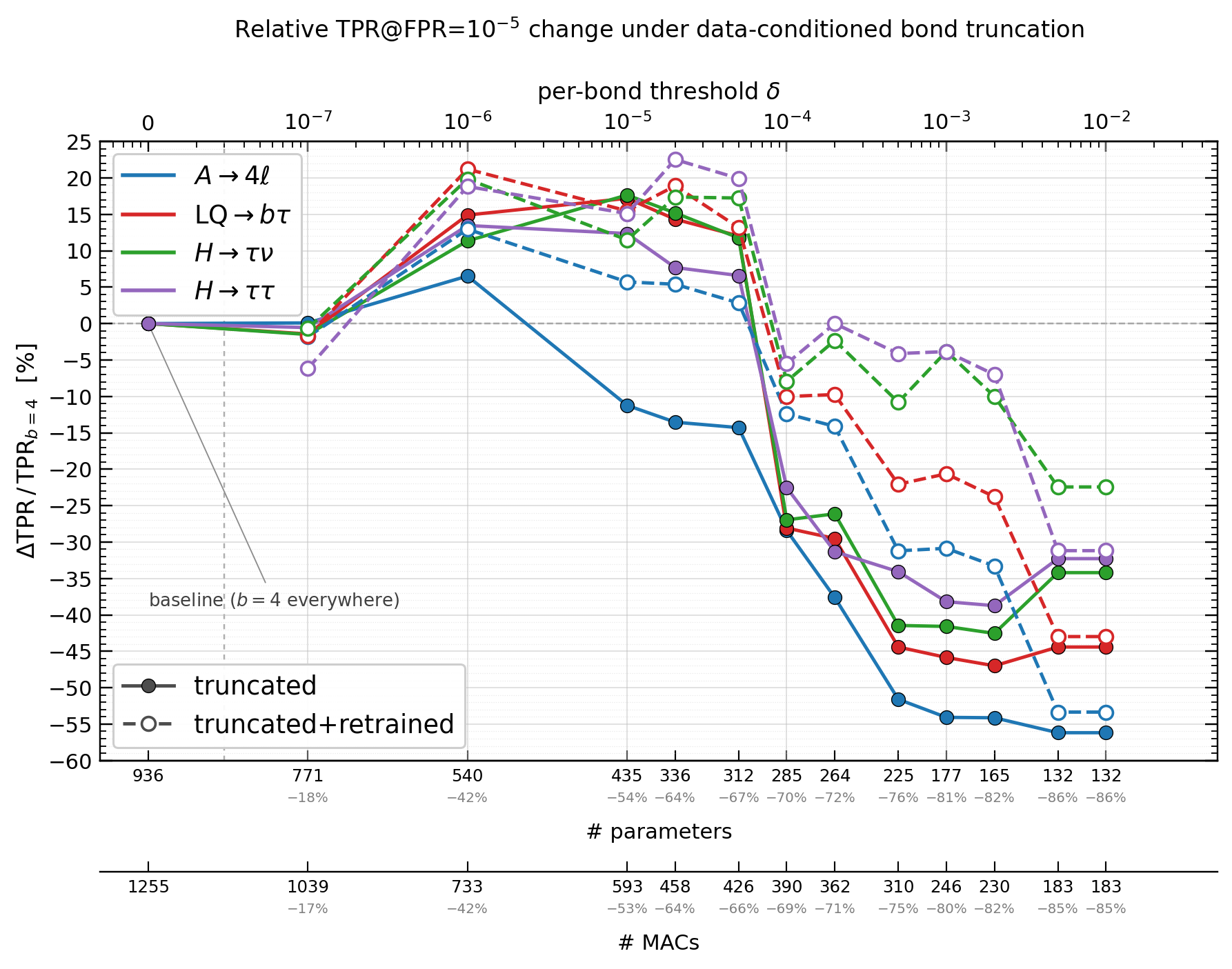}
    \caption{\label{fig:talk032}Relative change in TPR at FPR$=10^{-5}$ for the SMPO anomaly detector under data-conditioned bond truncation, as a function of the per-bond threshold $\delta$ (top axis) and the resulting number of parameters and MACs (bottom axes).
    Solid markers show truncated models and open markers show truncated models after retraining.
    The baseline is $b=4$ on every bond.}
\end{figure}

Furthermore, the SMPO's contraction structure can be exploited for further savings.
Contractions carry information inward from both ends of the chain, so the bonds nearest the output site do most of the work, while those at the edges carry little and can afford a much smaller dimension.
Pruning by weight magnitude ignores this, and in our tests it costs performance.
We instead taper the network using the training data itself: each bond is truncated according to how much information it actually transmits, with a single threshold setting the overall level of compression.
After retraining a pruned model, roughly two-thirds of the parameters can be removed with no loss in sensitivity, and for some signals a modest gain.
The smaller network also leaves room for loop unrolling, and together the two bring the latency down by a factor of four, to under 100\,ns (Fig.~\ref{fig:talk032}).
The method is not specific to anomaly detection: applied to a TN jet tagger~\cite{Coppi_2026}, it halves the parameter count at negligible cost in the area under the receiver operating characteristic (ROC) curve (AUC).
Alongside other recent FPGA implementations~\cite{Borella_2025,Coppi_2026}, this suggests that tensor networks are well suited to trigger hardware, and that they offer a concrete route toward quantum machine learning at the edge.

\subsection{Distilling normalizing flows for real-time anomaly detection at the LHC}
\label{sec:talk098}
\contribauthors{\textbf{Noah Clarke Hall}, \textbf{Tara Tahseen}, Nikos Konstantinidis, and Paula Martinez Suarez}

Knowledge distillation brings expressive probabilistic models into the nanosecond inference regime required by LHC hardware triggers.
We demonstrated this approach by distilling a large conditional normalizing flow into lightweight boosted decision tree and quantized neural network students~\cite{Tahseen:2026Flows,Tahseen:2026fastml}.
The teacher models event kinematics conditional on particle multiplicities, combining a continuous density with a categorical prior to capture the sparse structure of trigger inputs.
The students learn the resulting negative log-likelihood directly from detector-level features, incorporating the teacher's feature transformations into compact inference models.
Across four new-physics benchmarks, both students reproduce the teacher's AUC within one percentage point.
RTL synthesis estimates yield latencies of 5 and 25\,ns, respectively, at a 200\,MHz clock.
This establishes a practical connection between expressive density estimation and hardware-efficient event selection.

We expect anomaly detection to become an established component of collider trigger menus, broadening their coverage of physics signatures.
The community's central task is to translate advances in model performance into sustained scientific benefit during data taking.
This requires representative trigger-level datasets, reproducible comparisons at the background acceptance rates used in operation, and consistent reporting of synthesized latency and resource usage.
Maintained software-to-firmware tools will make these comparisons accessible across model architectures and hardware platforms.
Operational experience with monitoring, calibration, and rate control will provide a shared foundation for deployment.
Together, these capabilities will allow experiments to assess anomaly triggers by their additional physics reach within an available bandwidth and computing budget.

\subsection{To chop or not to chop: The question for variational autoencoders as anomaly detectors in high-energy physics}
\label{sec:talk004}
\contribauthors{Dylan Sheldon Rankin, Max Michael Cohen, Rajat Gupta, Sergey Alexander Scoville, \textbf{Sterre Hoogendoorn}, and Tae Min Hong}

Anomaly detection (AD) triggers based on ML are a promising alternative to conventional search strategies in HEP.
Two deployment strategies are emerging as the main options for integration into LHC triggers: ``chopping,'' in which only half of a trained variational autoencoder (VAE) is deployed because the AD score is derived solely from latent-space quantities; and ``distillation,'' in which the AD score from a larger trained model (generally a VAE) is distilled into a small deployable student model.
In this work, we directly compare the two methods and explore their combination to understand what drives their success and determine whether there is a single best choice for future AD trigger development.

\begin{figure}[tb]
    \includegraphics[width=\columnwidth]{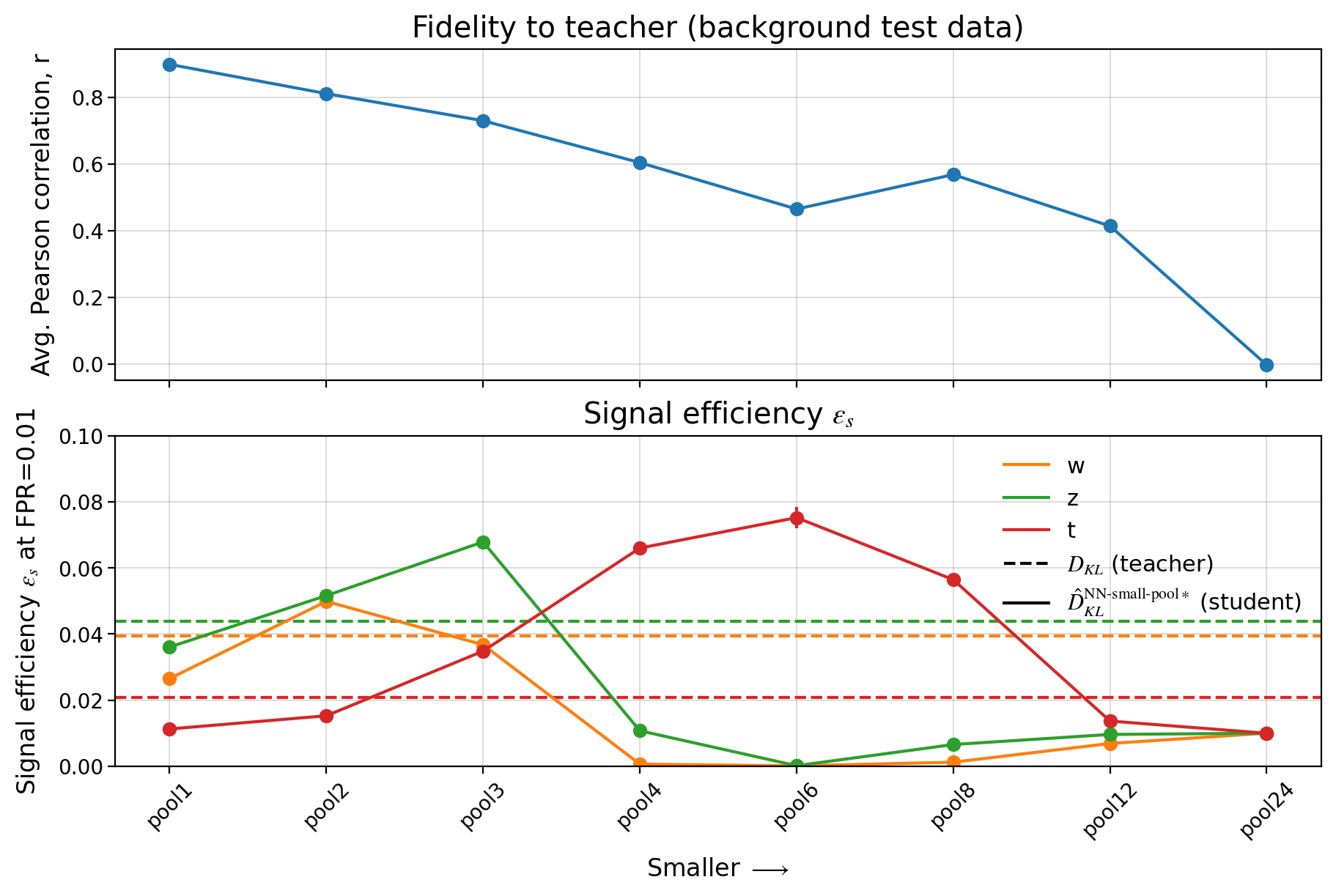}
    \caption{\label{fig:talk004} Fidelity to the teacher model (left) and signal efficiencies (right) scanning over small student architectures with a larger pooling number indicating a smaller model.
    The students are regressed to learn the Kullback--Leibler (KL) divergence (anomaly) scores from a teacher variational autoencoder over background quark and gluon samples, and are evaluated with W boson (w), Z boson (z), and top quark (t) signals as anomalies.}
\end{figure}

We find that chopping, distilling, and their combination all perform well and are therefore viable methods for compressing VAE architectures.
The best choice depends on the exact dataset, preprocessing, and trigger working point.
With some tuning, distillation often slightly outperforms chopping alone and, in some cases, distillation on chopped results is even capable of outperforming the teacher and other student models while further reducing latency and resource requirements.
We suggest the success of distillation for AD can be attributed to its ability to smooth the results of the teacher and shift probability mass from the tails to the bulk, thereby lowering the overlap between poorly reconstructed signals and background.
Notably, this happens when the student is small enough that it cannot reproduce the teacher scores precisely, resulting in a lower fidelity to the teacher but a higher signal efficiency for certain signals as demonstrated in Fig.~\ref{fig:talk004}.

We identify several open questions based on our work.
First, we found that predicting the success of a particular model, whether chopping, distillation, or their combination, remains difficult.
An improved theoretical understanding of these strategies would help maximize the sensitivity of future AD triggers to potential new physics.
Second, we find that distillation for AD is a highly viable, and perhaps underutilized, strategy for compressing models.
This poses the question of how large a model can be effectively distilled~\cite{mirzadehImprovedKD} and what the limitations of such techniques are in a HEP context.
While research in AD triggers often prioritizes small efficient architectures from the start, our research suggests focusing first on designing large models with much higher efficiencies and then distilling those into deployable trigger algorithms.
We are already seeing a greater community interest in foundation models and larger transformer models for various applications in HEP~\cite{park_fm4npp_2025,young_panda_2026,mikuni_solving_2025,bhimji_foundation_2026,li_accelerating_2024,tsoi_jbot_2026,rankin_superjepa_2026} and suggest this interest could also extend to trigger applications with careful use of distillation techniques.

\subsection{Real-time event-level zero-shot learning at 40\,MHz}
\label{sec:talk067}
\contribauthors{\textbf{Leo Rozanov}, Aadeesh Sharma, Alexander Tapper, Arianna Cox, Benedikt Maier, Lauri Laatu, and Zhiqiang Que}

\begin{figure}[tb]
    \includegraphics[width=\columnwidth]{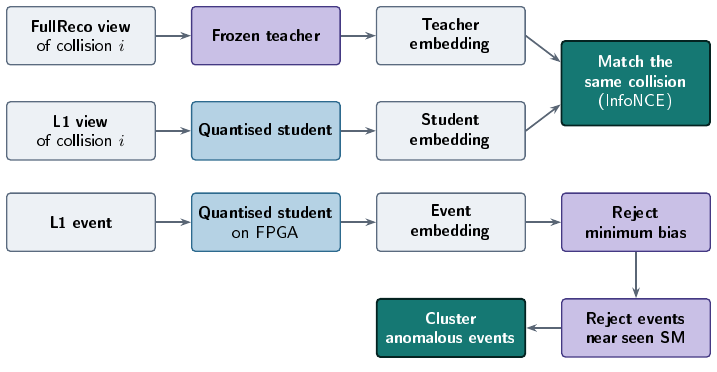}
    \caption{\label{fig:talk067}Training and use of the L1 encoder.
    Top, a frozen teacher trained on the offline reconstruction supervises a quantized student that reads the L1 reconstruction of the same collision.
    Bottom, the student's embedding feeds a gate against minimum-bias events, a gate against seen SM processes, and clustering of the surviving events without labels.}
\end{figure}

The L1 trigger of an LHC experiment has microseconds to make decisions on which of the 40 million bunch crossings per second to keep.
This has traditionally been done with a menu of hundreds of algorithms, each tuned to a specific physics signature~\cite{Zabi:2020gjd}, with a recent shift toward machine-learning-driven methods~\cite{Govorkova:2021utb,Pol:2023ots,CMS:2026cla,Laatu:2025xsw}.
We present a single small encoder that maps every L1 event to a vector (Fig.~\ref{fig:talk067}), from which several trigger decisions follow without retraining.
The encoder works for seen and unseen processes, making it a true zero-shot learning (ZSL)~\cite{Xian:2018zsl} encoder.

The COLLIDE-2V dataset~\cite{Moreno:2025collide} provides the offline and the L1 reconstruction of the same simulated collisions.
We train an offline transformer with a triplet loss on 25 standard model (SM) processes and distill it~\cite{Hinton:2015ouy}, event by event, into a Linformer~\cite{Wang:2020linformer} that reads the 32 leading L1 particles.
A contrastive loss~\cite{Tian:2020crd} pulls the student's embedding of each L1 event toward the teacher's embedding of the same collision.
We quantize the student with HGQ~\cite{hgq}, which learns a bit width for every weight and activation under a resource budget.
After placement and routing it fits in one of the four super logic regions of an AMD VU13P, with almost all arithmetic in lookup tables, and computes the embedding in 147\,ns.

The main function of a trigger is to reject background while keeping signal.
A gate scores each event by its distance to the nearest minimum-bias events, the soft collisions that make up almost all of the input rate.
Set to accept 1\% of them, it retains a median of 90\% of the seen SM processes, 96\% of 27 unseen SM processes, and 88\% of 52 BSM samples.
An additional function of the trigger enabled by the ZSL encoder is to flag unusual events.
For this, we apply a second gate to score the distance to the seen SM processes.
Together, the gates pass 0.23\% of minimum-bias events and keep about a quarter of the high-mass dimuon and long-lived signals, which are signals current triggers struggle to select.

This encoder is only trained on a fraction of the available data, and the teacher model was not fully optimized since the focus was on the student.
More processes, further splits into seen and unseen classes, other objectives, and larger teachers would show how far the transfer to unseen processes can be pushed.
Over the next 5--10 years, we expect L1 menus in which several algorithms read one shared embedding to become the norm, allowing for flexible and efficient trigger decisions.

\subsection{GASP: Cheap uncertainty quantification with logic neural networks}
\label{sec:talk064}
\contribauthors{\textbf{Liv Helen V{\aa}ge} and Lino Oscar Gerlach}

Machine learning models are increasingly deployed in performance-critical domains, yet uncertainty quantification (UQ) is often avoided since it can be computationally expensive.
We argue that this cost reduces dramatically for fast architectures that reduce to binary computations, such as logic neural networks.
Replacing floating-point arithmetic with Boolean gates makes inference fast and exposes the internal statistics needed for UQ almost for free.
We introduce GASP (Gate-Activation Surprise Profile)~\cite{Vage:2026fastml}, a monitor derived from trained logic neural networks.

\begin{figure}
    \centering
    \includegraphics[width=0.9\linewidth]{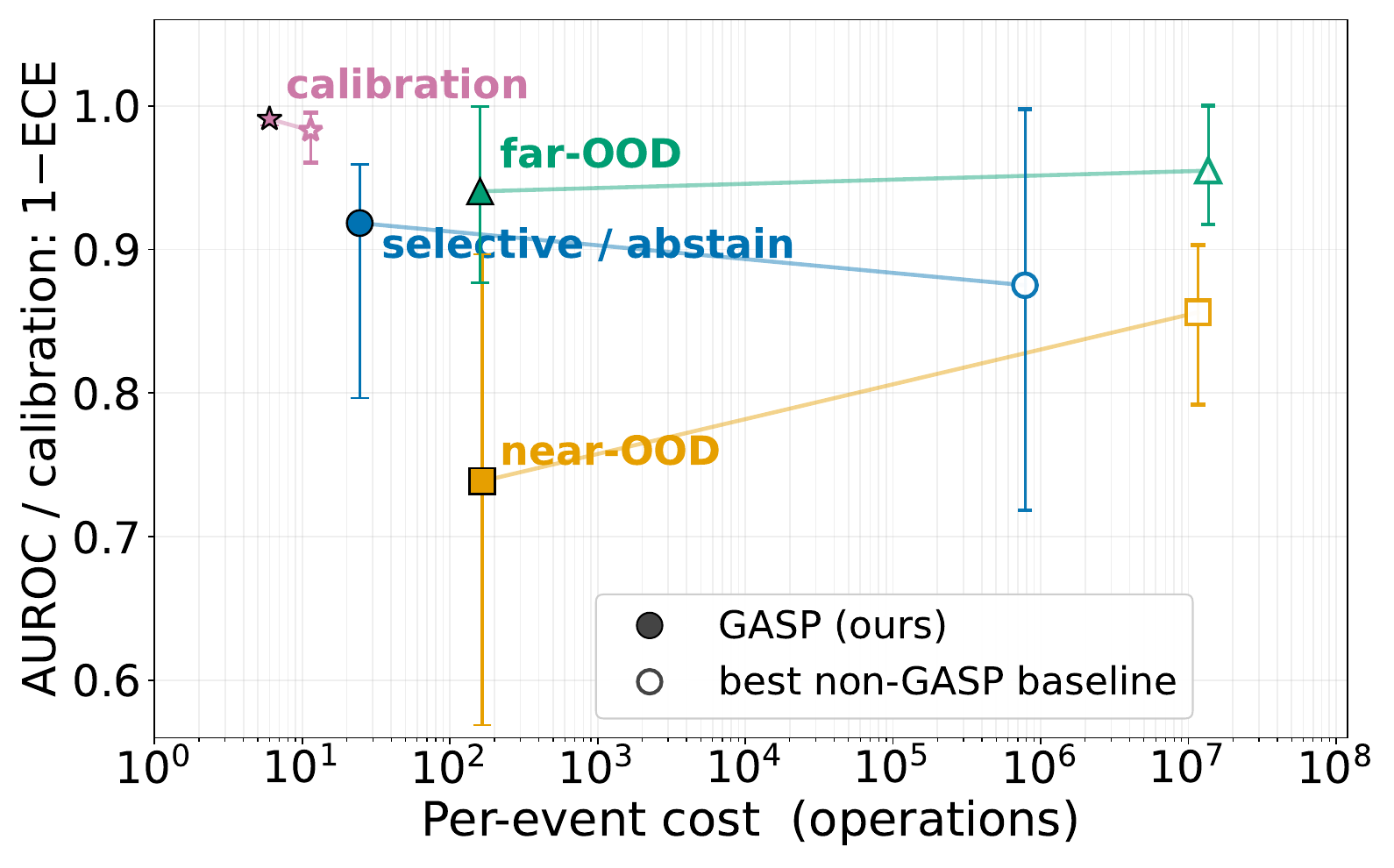}
    \caption{Performance of GASP versus the best-performing standard algorithms as measured across four datasets (MNIST, MIT-BIH, NSL-KDD, hls4ml).
    GASP achieves equal or close to equal performance in three out of four categories at a fraction of the computational cost.}
    \label{fig:talk64}
\end{figure}

Because the activations in logic neural networks are binary, one can count activation patterns seen during training.
When an inference activation pattern differs substantially from these patterns, it indicates that the input differs from the training data.
We furthermore find that estimating these patterns from an informative subset of gates is sufficient.
The result is a strong out-of-distribution (OOD) signal at a very low cost, as shown in Fig.~\ref{fig:talk64}.
We combine this with a calibrated confidence function and an abstain signal based on the confidence score.
Together, this method provides a full UQ stack at very low cost.
The performance has been demonstrated across four datasets---particle-physics jet tagging~\cite{pierini_hls4ml_2020}, network intrusion~\cite{tavallaee_detailed_2009}, ECG arrhythmia~\cite{moody_impact_2001}, and image recognition~\cite{lecun_gradient-based_1998}.
GASP achieves strong performance on selective prediction, calibration, and far-OOD detection with three to five orders of magnitude less compute than other algorithms, ceding only the near-OOD tier that requires gate covariance.
With a very low added latency, this opens the door to cheap and deployable UQ in risk-critical areas.

\subsection{Ultrafast on-chip online learning via spline locality in Kolmogorov--Arnold networks}
\label{sec:talk089}
\contribauthors{Aarush Gupta, Duc Hoang, and \textbf{Philip Harris}}

Many high-frequency systems, from quantum-computer controls to fusion plasmas and remote networks, change configuration on microsecond timescales and need models that adapt just as quickly to the changing environment.
Until now, online learning has operated on timescales greater than $100\,\mu$s, because of the need to train with floating-point arithmetic on a central processing unit (CPU) or graphics processing unit (GPU).
Learning faster requires moving training onto an FPGA, with fixed-bit precision arithmetic in both the forward and backward passes, a regime in which multilayer perceptrons (MLPs) are known to be inefficient and numerically unstable~\cite{Kara2017FPGA}.

Kolmogorov--Arnold networks (KANs) offer a solution to this problem.
By the Kolmogorov--Arnold theorem, any multivariate function can be written as a sum of one-dimensional functions.
KANs build on this through the use of layers of learned B-splines, $\phi(x)=\sum_i c_iB_i(x)$.
In KANEL\'E~\cite{Hoang:2025sdb} (ISFPGA'26 Best Paper) we showed that splines map directly onto FPGA lookup tables, making them more power efficient than other architectures.
Additionally, we noticed something surprising: in some scenarios, KANs were \emph{better} at fixed-bit-width learning than at floating-point learning.
This follows from three properties.
First, the outputs are bounded and independent of the input.
Second, gradients are bounded, since $B_i(x)\in[0,1]$, which mitigates the impact of both the vanishing and exploding gradient phenomena.
Third, updates are local: for a single-sample (batch-1) update, only $S{+}1$ coefficients per spline receive a gradient (a fraction ${\sim}S/G$, e.g.\ $3/64$), whereas MLPs require all weights to be updated. %

\begin{figure}[tb]
    \centering
    \includegraphics[width=0.49\linewidth, trim=5 20 10 10, clip]{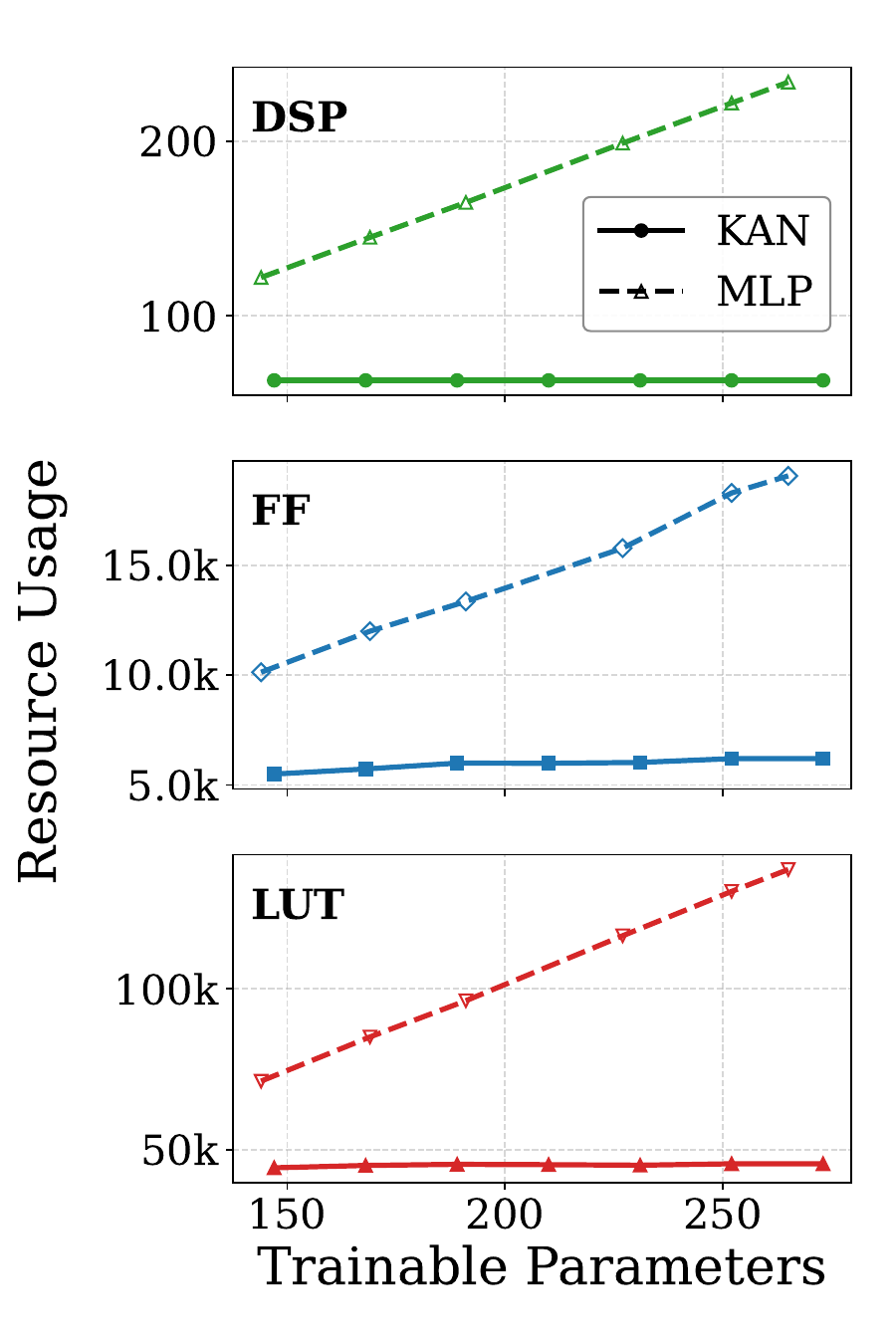}\hfill
    \includegraphics[width=0.49\linewidth, trim=5 20 10 10, clip]{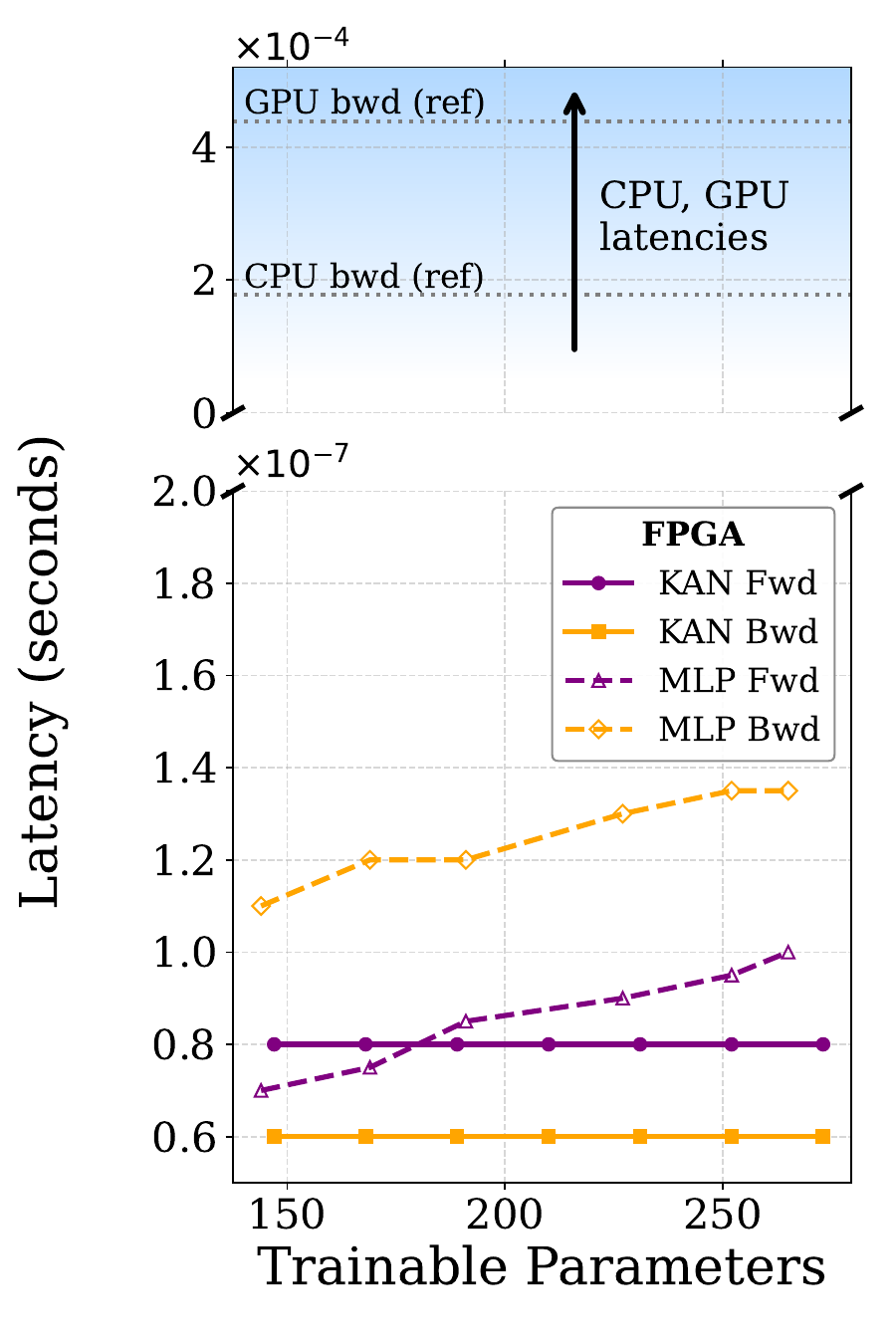}
    \caption{Hardware scaling under on-chip online learning~\cite{kanonline}.
    Fixed-point training on a drifting qubit-readout task (AMD XCVU13P, 200\,MHz).
    MLP resources (DSPs, flip-flops, and LUTs; left) and forward/backward latency (right) grow roughly linearly with parameter count.
    KANs gain capacity through grid size $G$ at near-constant resources and sub-100\,ns latency.
    CPU/GPU (A100) lines are PyTorch references.}
    \label{fig:kanscaling}
\end{figure}

Building on this, we developed a full on-chip implementation that runs inference, backpropagation, and parameter updates in a single streaming FPGA kernel~\cite{kanonline}.
On a dynamically changing regression, qubit readout under drift, and a non-stationary Acrobot reinforcement learning task, KANs learn and remain stable in fixed point, while fixed-bit MLPs converge slowly or diverge altogether.
KANs achieve stable nanosecond-scale online learning (Fig.~\ref{fig:kanscaling}), roughly $1000\times$ faster than CPUs or GPUs, and the first model-free online learning at sub-microsecond latency, scaling to networks of up to 150\,000 parameters.
This opens the door to real-time control in many fields, including qubit auto-calibration and drift correction (${<}10\,\mu$s), plasma control (${<}50\,\mu$s), and adaptive remote networks (${<}100\,\mu$s).

\subsection{Toward the end-to-end optimization of LHC triggers}
\label{sec:talk012}
\contribauthors{\textbf{Noah Clarke Hall}, Ioannis Xiotidis, Nikos Konstantinidis, and David W. Miller}

End-to-end optimization enables trigger algorithms to work collectively toward a shared physics objective.
We demonstrated this approach using a differentiable, L1-style jet-trigger chain comprising calorimeter quantization, pileup suppression, jet clustering, and calibration~\cite{ClarkeHall:2026Triggers}.
A unified objective combines signal discrimination with momentum reconstruction, while a learnable monotonic mapping connects physical observables to classification scores.
Comparing identical processing chains from the same initial conditions isolates the effect of optimization strategy and objective.
In simulation, joint optimization increases \(HH\to b\bar b b\bar b\) efficiency by approximately a factor of 3.6 for the single-jet selection at a background acceptance of \(10^{-3}\), retaining interpretable jet observables and threshold-based decisions.
The result establishes optimization strategy as an important design choice for real-time scientific processing.

We expect the performance of complete processing chains to become an increasingly important measure of progress in fast ML.
For collider triggers, this means evaluating scientific sensitivity together with the latency, bandwidth, and hardware resources required to achieve it.
Reproducible comparisons using common inputs, selections, and operating conditions will help experiments identify the benefits of different design choices.
Maintained implementations connecting training, simulation, and firmware will support this evaluation, while measurements on hardware and collision data will connect algorithm development to operational performance.
End-to-end optimization provides a framework for pursuing these goals while preserving the modular organization and physical observables through which trigger systems are understood and operated.

\subsection{Passage of particles through matter and the effective straggling function: High-fidelity accelerated simulation via physics-informed machine learning}
\label{sec:talk008}
\contribauthors{Oleksandr Borysov, \textbf{Rotem Dover}, Eilam Gross, Nilotpal Kakati, and Noam Tal Hod}

High-fidelity simulations of elementary particle interactions with matter are a cornerstone of modern research across diverse scientific disciplines.
For decades, the standard-bearer for Monte Carlo (MC) simulation of particle-matter interactions has been \textsc{Geant4}~\cite{agostinelli2003geant4, 1610988, ALLISON2016186}.
This state-of-the-art toolkit encapsulates extensive theoretical and experimental research carried out by thousands of scientists.
However, \textsc{Geant4}'s detailed simulations have become a major computational bottleneck for current and future experiments.
Consequently, the \textsc{Geant4} roadmap identifies a critical need for a 10- to 100-fold acceleration to reconcile the physics goals of future experiments with sustainable computing budgets~\cite{g4fastsim}.
The community is primarily pursuing two distinct strategies:
developing fast generative surrogates that bypass \textsc{Geant4} and adapting parts of its physics engine to run on GPUs.
The disparity between the rapid approximations of generative models and the bounded speedups of full-fidelity approaches highlights the need for a hybrid framework.

\begin{figure}[tb]
    \centering
    \includegraphics[width=\columnwidth]{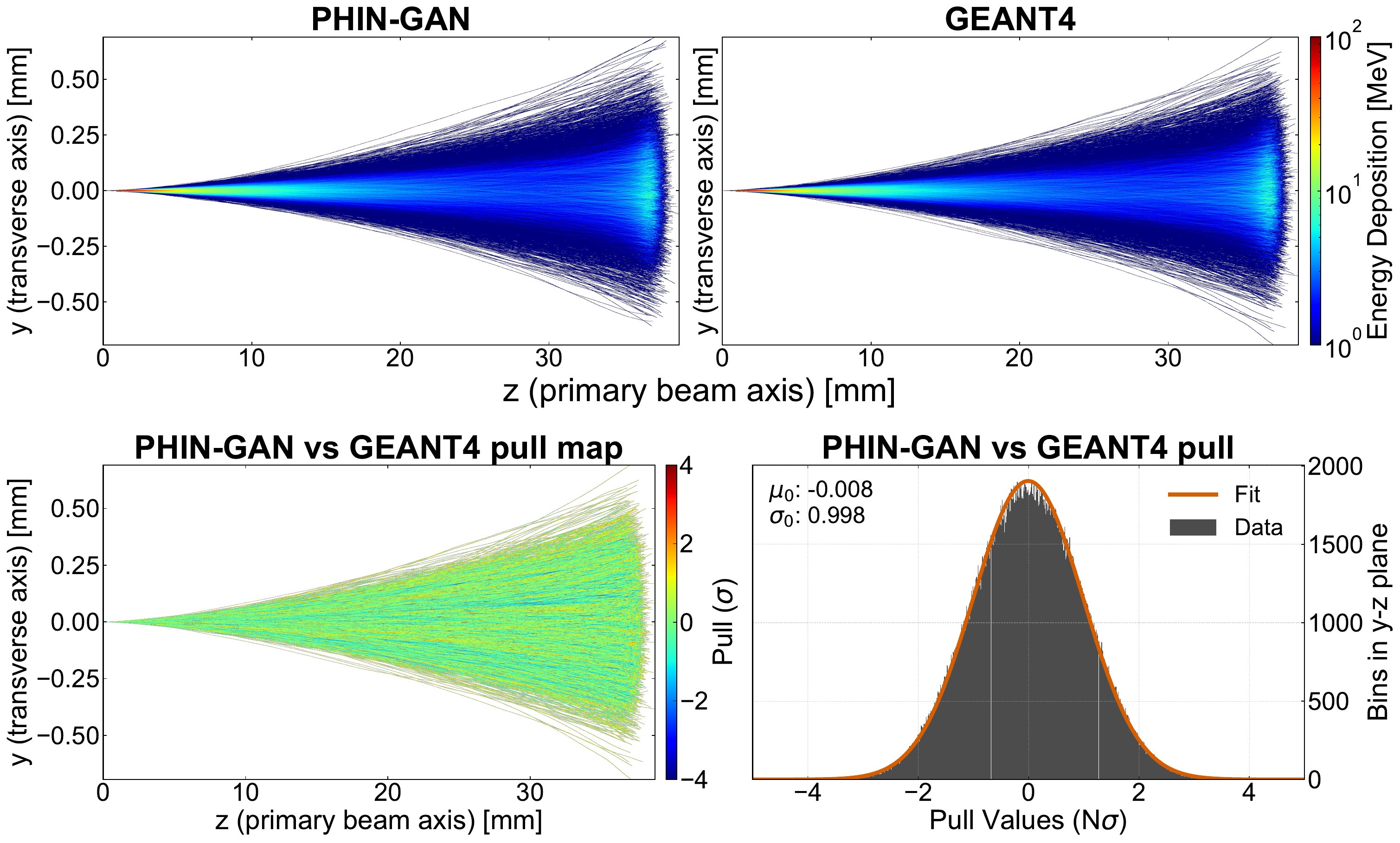}
    \caption{Trajectory-level comparison between PHIN-GAN and \textsc{Geant4}.
    Top: the energy deposited by $10\,000$ protons of 100\,MeV each in aluminum.
        Bottom: the pulls between the two simulations.
        Similar performance is observed for different materials.}
    \label{fig:talk008}
\end{figure}

Filling this gap, our bottom-up approach accelerates the \textsc{Geant4} transport engine by replacing its fundamental per-step MC sampling with fast generative networks.
As an advanced proof of concept~\cite{vlq6-x64d}, we trained PHIN-GAN, a physics-informed generative adversarial network, on \textsc{Geant4} steps of proton trajectories in a material bulk.
To constrain its learning by the physics, we derived, for the first time, analytical probability density functions (PDFs) of \textsc{Geant4}'s per-step energy-loss fluctuations due to excitation and ionization~\cite{lassila1995energy}, and used them as a distribution-level loss penalization.
Extensive validation shows its output to be statistically indistinguishable from that of \textsc{Geant4} at both the step and the trajectory level.
In this extensive validation, the trajectory-level comparison shown in Fig.~\ref{fig:talk008} is the most stringent test: each trajectory chains tens of thousands of generated steps, so even tiny step-wise deviations would accumulate into sizable discrepancies, and none are observed.
This performance is enabled by the physics penalization: a similar baseline model without it significantly underperforms.
This fidelity comes with a $327\times$ speedup on a GPU compared to the same pipeline simulated by \textsc{Geant4} on a CPU.

Following this proof of concept, we are expanding the physics coverage substantially, improving the generalization, and moving toward more realistic geometries.
In parallel, we are departing from data-driven training toward a totally physics-based strategy, in which the generators learn from the analytical PDFs alone.
We expect this and similar approaches to become more common for such tasks across physics in the foreseeable future.

\section{Hardware and toolchains}
\label{sec:hardware}
\sectionleads{Ryan Kastner and Gert Cauwenberghs}

The Fast ML community was founded to develop tools for hardware-accelerated machine learning for scientific applications.
The most popular tool in the Fast ML community is hls4ml~\cite{Schulte:2025mai}, which translates machine learning models into high-level synthesis (HLS) code that existing hardware design tools then compile into FPGA bitstreams or application-specific integrated circuit (ASIC) layouts.
hls4ml is a mature tool; it has been used to develop ML accelerators for a variety of scientific applications, including the CERN LHC, quantum computing, fusion devices, and biomedical applications~\cite{Schulte:2025mai}.

\emph{A question that the Fast ML community continually asks itself is: ``What is next?''}

Clearly, much work remains to develop new tools to support the next generation of ML algorithms and hardware accelerators.
The most mature hls4ml flow produces an FPGA bitstream.
ASIC design is much more challenging because it requires additional back-end steps to translate the description into a physical layout (GDSII).
Surrogate models that predict ASIC synthesis results in milliseconds make large design-space explorations practical, since full synthesis can take hours per candidate (Sec.~\ref{sec:talk075}).
SNAC-Pack (Sec.~\ref{sec:talk082}) places an FPGA surrogate model inside a neural architecture search, so hardware cost shapes the model from the start rather than being checked after design.
Alkaid (Sec.~\ref{sec:talk021}) streamlines the ML model-to-hardware compilation process: rather than relying on predefined layer templates, it compiles a wide range of ML workloads directly into RTL or HLS code in seconds.
HGQ provides more sophisticated quantization methods, an essential optimization for fast ML applications (Sec.~\ref{sec:talk051}).
Compilation techniques for advanced ML models, such as autoregressive transformers (Sec.~\ref{sec:talk066}), are key to advancing tools for modern workloads.
Vendor tools are also moving toward this spatial deployment style.
For example, Altera's HLS IP Gen and FPGA AI Suite map each network layer to dedicated FPGA logic and connect to the hls4ml ecosystem.

A tool's front end plays a critical role in design entry.
A key aspect of Fast ML tools is moving away from RTL hardware design specifications, which require low-level details.
Yet RTL provides important features for optimization.
pyrtlnet bridges this gap by allowing for Pythonic representation of RTL hardware (Sec.~\ref{sec:talk046}).
Hardware design tools are also difficult to use in practice: deployment is fragmented across many tools and areas of expertise, and the tools themselves require complex installation and heavy computing resources.
KalEdge addresses this fragmentation with a cloud-based, hardware-aware workflow connecting machine learning development with hardware implementation (Sec.~\ref{sec:talk030}).
Much additional research remains to develop better front ends, optimizations, and back ends, especially to support modern and future machine learning computations and next-generation architectures.

A significant near-term trend (5-year horizon) for the Fast ML community is incorporating neural processing units (NPUs) into its applications.
Thus, it is crucial to update the tools to target these custom hardware architectures.
Since they are tailored toward ML workloads, they offer unique computing opportunities and benefits.
Data movement is critical in these spatial architectures (Sec.~\ref{sec:talk117}), and future tools must treat data movement as a first-class design consideration.
The AMD AI Engine (AIE) is an intriguing spatial architecture that enables larger ML workloads than programmable logic alone, with reasonable latencies.
AI Engines require a different programming model focused on data movement between kernels and memories.
AIE4ML~\cite{11552717} addresses these challenges by providing an end-to-end compilation and optimization framework for mapping neural networks onto AMD Versal AI Engines, with automated parallelization, data movement, and latency-aware optimizations.
IRONSmith provides a graphical design environment for programming AI Engines on the Ryzen AI NPU (Sec.~\ref{sec:talk027}).
Understanding the relative benefits of performing computations on AI Engines versus programmable logic is important, and Sec.~\ref{sec:talk081} empirically models these trade-offs.
Transformers are a powerful class of ML models, and Secs.~\ref{sec:talk061} and~\ref{sec:talk097} provide two approaches to mapping transformers onto AI Engines for particle-physics data.
The latter also shows that moving data between programmable logic and the AI Engines can limit their use for ultra-low-latency inference.

Future enhancements to Fast ML tools are necessary to keep pace with trends in the scientific community.
Reliable operation in extreme environments is important for many scientific applications, e.g., in HEP and space.
Fault resilience is a critical metric alongside traditional metrics of power, performance, and area.
Tools such as SliceFI and FlowFI are a first step toward fault-resilient system design (Sec.~\ref{sec:talk085}).
Even longer term, novel architectures will play a central role in addressing further gaps in fast ML for scientific computing.
Neuromorphic AI architectures can compute at orders of magnitude lower energy than today's conventional CPU, GPU, and FPGA architectures (Sec.~\ref{sec:talk115}).
Their massive parallelism lets throughput scale linearly with power, which could serve a wide range of fast ML use cases in physics, from ultra-low-power real-time control at the edge to ultra-large-scale models running in the cloud.

Several milestones would mark progress over the next 5--10 years.
Hardware surrogate models should carry over to new devices and process nodes, including cryogenic ones, without retraining from scratch (Secs.~\ref{sec:talk075} and~\ref{sec:talk082}).
A common dataflow representation across vendors' spatial accelerators would let a single design target FPGAs, AI Engines, and NPUs (Sec.~\ref{sec:talk027}).
HLS compilers should natively support dynamic control flow and partition large models across multiple FPGAs (Sec.~\ref{sec:talk066}).
Neuromorphic architectures offer a promising approach for streaming applications~\cite{khodamoradi2021s2n2} and should be seriously investigated for fast ML applications.
Finally, accelerator designers and domain scientists should agree on scientific error budgets and acceptable failure rates, validated against radiation measurements, so that resilience can be designed in rather than evaluated after the fact (Sec.~\ref{sec:talk085}).

\subsection{Memory trade-offs in spatial programming of embedded accelerators}
\label{sec:talk117}
\contribauthors{\textbf{Stephen Neuendorffer}}

Recent advances in ML and AI have resulted in rapidly increasing compute capabilities, both for data center devices, such as GPUs, and embedded accelerators.
However, our ability to leverage this compute capability is highly dependent on the ability of programmers to effectively manage data movement.
We must ensure that the right data gets to the right place at the right time to process it effectively.
Spatial locality and data movement considerations arise in many architectures, including data center GPUs and embedded devices appropriate for fast ML.
In particular, effective programming of FPGAs and AMD AI Engine accelerators often requires careful analysis of both external connectivity and on-chip connectivity.
In ML systems, this analysis often needs to take into account weight storage in addition to sampled data, since larger models often imply increasing on-chip and off-chip memory bandwidth requirements.

\begin{figure}[htb]
    \includegraphics[width=\columnwidth]{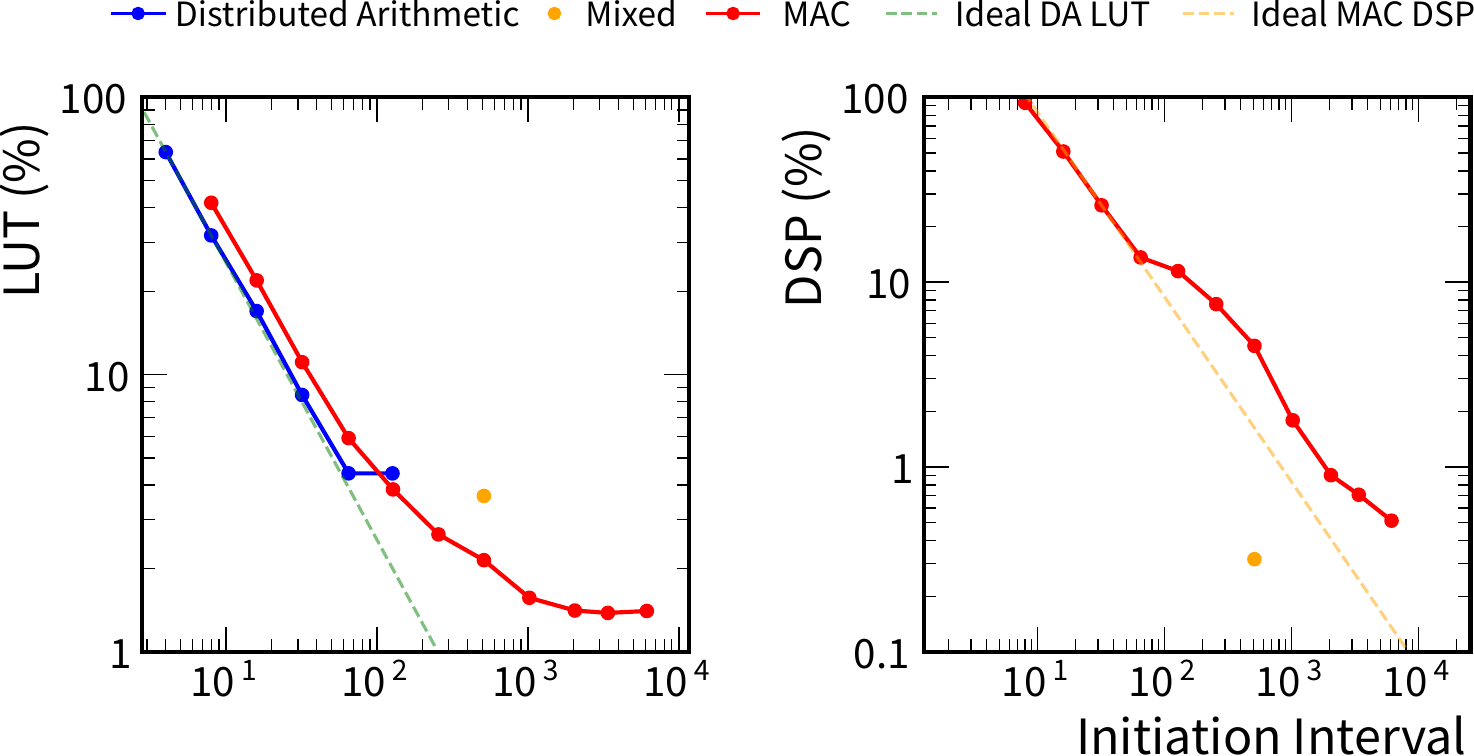}
    \caption{\label{fig:talk021}LUT and DSP utilization on AMD VU13P versus initiation interval (II) ($\text{II}=4$ to $6144$) for the 64-particle Spikformer jet classifier (82.5\% accuracy on the hls4ml jet tagging dataset) compiled with Alkaid across distributed arithmetic (DA), mixed, and time-multiplexed MAC strategies for constant matrix-vector multiplication.}
    \vspace{-1em}
\end{figure}

\subsection{Alkaid: A compiler framework for low-latency kernels on hardware}
\label{sec:talk021}
\contribauthors{\textbf{Chang Sun}, Zhiqiang Que, Dimitrios Danopoulos, Maurizio Pierini, Wayne Luk, Maria Spiropulu, Bakhtiar Zadeh, Qibin Liu, and Kevin H. Alvarez}

Existing ML-to-hardware tools rely on predefined layer templates coupled to vendor HLS toolchains, requiring manual hardware engineering for new operators and multi-hour synthesis runtimes.
A Library for Kernel Accelerator Implemented on Device (Alkaid)~\cite{Sun:2026alkaid} is proposed as an open-source compiler framework (\url{https://github.com/calad0i/alkaid}) that compiles dataflow models directly into vendor-agnostic RTL or HLS code in seconds for FPGAs and ASICs.

Alkaid uses NumPy-like symbolic tracing on fixed-point tensors as its front end, and new operators require no back-end changes as long as they can reasonably be represented as a composition of supported operations.
Framework-level plugins define full-model tracing for Keras and PyTorch and include first-class support for the state-of-the-art quantization-aware training libraries HGQ2~\cite{hgq} and PQuantML~\cite{Niemi:2026rha}; alternative approaches, such as FQTree~\cite{fqtree} for quantized XGBoost-based boosted decision trees (BDTs) and an hls4ml-to-Alkaid converter, are supported with standalone plugins.
Supported workloads span MLPs, convolutional neural networks (CNNs), graph and message-passing networks~\cite{Que:2025mhf}, linear and multi-head self-attention~\cite{Laatu:2025xsw, LEAF2026, sharma2026} with FlashAttention-style online normalization, spiking neural networks with spiking self-attention, BDTs~\cite{Que:2025mhf}, LUT-based networks~\cite{hgqlut} or logic-gate~\cite{torchlogix} networks, and non-ML kernels such as sorting networks and histograms within a single dataflow graph.

For multi-cycle scheduling, traced operations form an actor-edge graph that a polyhedral scheduler maps onto fully unrolled ($\text{II}=1$) pipelines or time-multiplexed hardware (Fig.~\ref{fig:talk021}), sizing buffers via token lifetime tracking and pipelining recurrent loops.
Scheduled blocks and combinational kernels lower to finite-state-machine and static single-assignment representations with bit- and cycle-exact C++ emulation, where distributed-arithmetic decompositions~\cite{Sun:2025orx}, interval narrowing, LUT packing, ternary-adder fusion, and common subexpression elimination reduce hardware cost.
An analytical surrogate model predicts primitive usage and latency in milliseconds to guide local optimization of unrolling, implementation strategy, and tiling under a target initiation interval.
On identical low-latency benchmarks, Alkaid achieves state-of-the-art quality of results and fast compilation, reducing LUTs by 20--70\% over prior flows while compiling in seconds with sub-hour synthesis.
On 2-layer, 4-head JetClass transformers with pipelined FlashAttention at $\sim 4\text{M}$\,jets/s, Alkaid reaches 75.2\% accuracy in $\sim 1.4\,\mu\text{s}$ (70k LUTs, 100 DSPs, 9.5 BRAM36s), 78.7\% in $\sim 1.7\,\mu\text{s}$ (350k LUTs, 280 DSPs, 27 BRAM36s), and 81.3\% in $\sim 2.6\,\mu\text{s}$ (950k LUTs, 910 DSPs, 39 BRAM36s), alongside smooth area--throughput scaling on 64-particle Spikformer jet tagging (Fig.~\ref{fig:talk021}).
Over the next 5--10 years, this streamlined workflow could enable $\mathcal{O}(0.1\text{--}10)\,\mu\text{s}$ applications under area and power constraints, including quantum error correction (QEC), accelerator beam control, high-frequency trading, data center congestion control, packet filtering, and sensor front ends.

\begin{figure}[htb]
    \includegraphics[width=\columnwidth]{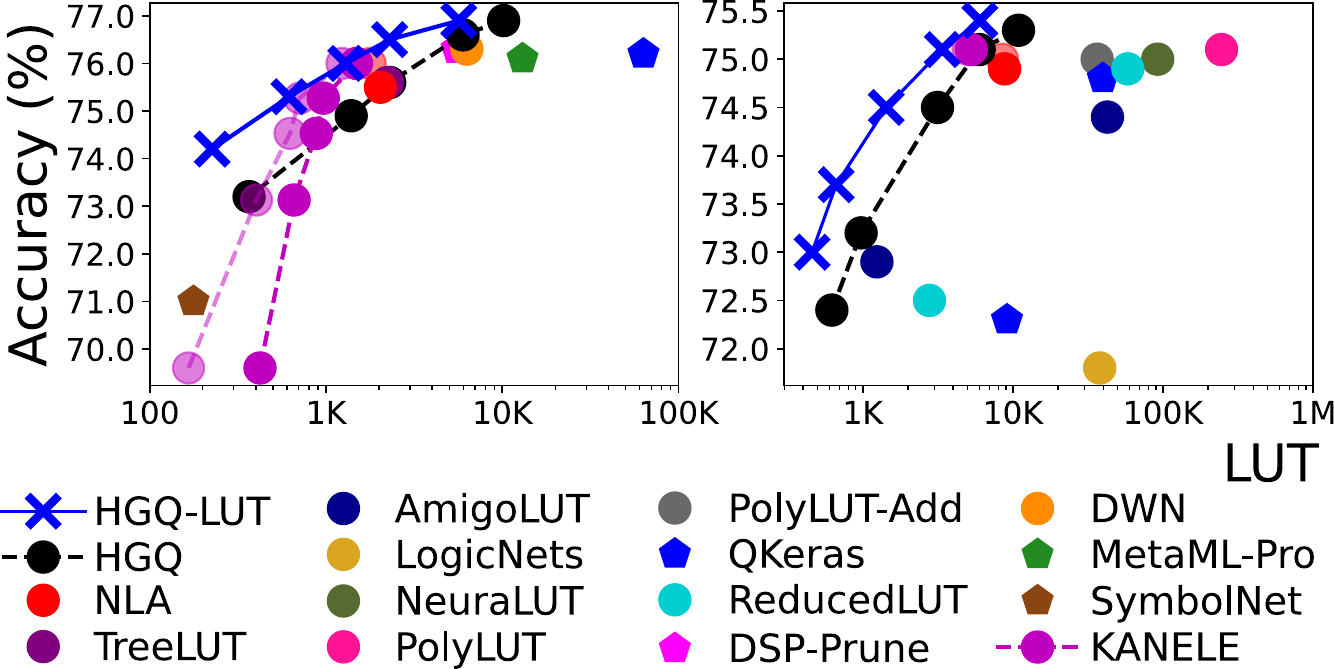}
    \caption{\label{fig:talk051}Accuracy versus LUT utilization on AMD VU13P for high-level feature jet substructure classification on the OpenML (left) and CERNBox (right) datasets, comparing HGQ-LUT and HGQ2 against prior quantized and LUT-based networks.}
    \vspace{-1em}
\end{figure}

\subsection{HGQ and Alkaid for end-to-end system design}
\label{sec:talk051}

\contribauthors{\textbf{Chang Sun}, Zhiqiang Que, Thea Aarrestad, Vladimir Loncar, Jennifer Ngadiuba, Bakhtiar Zadeh, Qibin Liu, Kevin H. Alvarez, Wayne Luk, and Maria Spiropulu}

Deploying neural networks under sub-microsecond latency and strict FPGA resource budgets requires fine-grained quantization, pruning, and efficient hardware primitive mapping.
This tutorial presents an end-to-end design workflow combining HGQ2~\cite{hgq} (\url{https://github.com/calad0i/HGQ2}), its LUT-based extension HGQ-LUT~\cite{hgqlut}, and Alkaid~\cite{Sun:2026alkaid}.
Built on Keras~v3 across JAX, TensorFlow, and PyTorch back ends with XLA compilation, HGQ2 jointly optimizes task accuracy and hardware cost through differentiable fixed-point quantization at arbitrary granularity, down to individual weights and activations.
Parameters driven to zero bits are automatically removed, unifying unstructured pruning and mixed-precision quantization within a single training loop.
A differentiable hardware cost proxy, effective bit operations (EBOPs), estimates post-routing LUT and DSP consumption and allows for an explicit accuracy-area trade-off.
The framework also achieves 50--90\% of native floating-point Keras speed.
By quantizing layer inputs by default and managing rounding and overflow modes through hierarchical configuration scopes, HGQ2 ensures that all arithmetic operands remain bounded and bit-exact between software and generated hardware without manual quantizer placement.
TrustQAT~\cite{trustqat} further extends HGQ-based quantization-aware training to jointly optimize predictive accuracy, uncertainty calibration, and hardware efficiency, improving the trustworthiness of quantized neural networks.

HGQ-LUT~\cite{hgqlut} extends the framework to LUT-aware training with drop-in \texttt{LUT-Dense} and \texttt{LUT-Conv} layers that replace affine-nonlinear operations with sums of learned logic lookup tables.
By constructing the table evaluations as regular GPU tensor operations, a speedup of two orders of magnitude over prior LUT-based methods (e.g., $200\times$ faster than NeuraLUT-Assemble~\cite{nla}) is achieved.
With element-wise HGQ quantizers and the EBOPs surrogate model, it also automatically prunes redundant connections and tunes each table's input and output bit widths.
Both layer types can be mixed within hybrid architectures to handle high-dimensional inputs and multi-cycle resource reuse where pure LUT networks struggle to scale.

After training, the saved checkpoints can be directly imported into Alkaid~\cite{Sun:2026alkaid} for bit- and cycle-exact C++ emulation, Verilator~\cite{verilator}/GHDL~\cite{ghdl} co-simulation, and vendor-agnostic RTL or HLS generation in seconds, with command-line utilities automating batch conversion and synthesis reporting.
Across jet substructure classification, 32/64-particle graph neural network (GNN) jet tagging, ATLAS TGC muon tracking, SVHN digit classification, and CEPC drift chamber cluster counting, HGQ2 and HGQ-LUT reduce LUT utilization by up to two orders of magnitude and latency by $2$--$5\times$ compared with uniform fixed-point quantization-aware training (QAT) and prior LUT-based networks.
On high-level jet tagging (Fig.~\ref{fig:talk051}), they achieve 3--10\,ns inference latency with 226--6042 LUTs and zero DSPs; on particle-level GNN and hybrid muon-tracking models, they achieve 23--31\,ns latency with 20k--42k LUTs.

\subsection{pyrtlnet: An end-to-end Python workflow for quantized inference hardware development}
\label{sec:talk046}
\contribauthors{Jeremy Lau and \textbf{Timothy Sherwood}}

As quantized neural network inference moves from the cloud to the edge, the demand for custom hardware accelerators tailored to specific models, precisions, and deployment constraints continues to grow.
While frameworks for training and deploying quantized models in software are mature, the path from a trained model to working custom hardware remains steep and requires expertise spanning machine learning frameworks, hardware description languages (HDLs), synthesis toolchains, and FPGA deployment flows.
To ease innovation across these different layers of abstraction, we present pyrtlnet~\cite{Sherwood:2026fastml,pyrtlnet-github}, an open-source Python-based framework that provides an end-to-end workflow from quantization-aware training in TensorFlow~\cite{tensorflow} to custom inference hardware running on an FPGA, all without ever leaving Python.

\begin{figure}[tb]
    \includegraphics[width=\columnwidth]{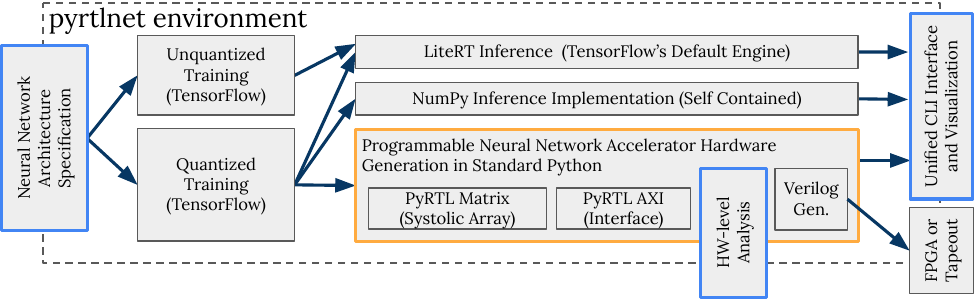}
    \caption{\label{fig:talk046}Overview of the pyrtlnet framework.
    A neural network architecture specification flows through matched workflows at increasing levels of hardware detail (from TensorFlow training through NumPy and PyRTL inference implementations to FPGA deployment) with a unified command-line interface providing consistent visualization at every stage.}
\end{figure}

The core idea behind pyrtlnet is to provide a sequence of matched workflows (Fig.~\ref{fig:talk046}) that progressively move from software to hardware: a TensorFlow quantization-aware training flow produces 8-bit integer weights and 32-bit integer biases; a LiteRT-based inference flow validates the quantized model in software; a NumPy reimplementation of that same inference exposes the quantization math in detail; a PyRTL~\cite{pyrtl} hardware description reimplements the NumPy version as synthesizable digital logic; and finally a PYNQ~\cite{pynq} deployment flow targets the design to an FPGA with AXI data transport.
Because each workflow reimplements the same computation at a different level of abstraction, researchers can verify correctness at every step and build intuition for how software-level decisions (such as quantization bit widths or layer structure) manifest in hardware cost and behavior.
The generated hardware is easy to inspect, modify, and extend, so researchers can experiment with new layer types, quantization schemes, or dataflow organizations without navigating the complexity of industrial HDL toolchains.
The result is a system that enables researchers to move from a trained model to synthesized hardware in an afternoon, opening the door to rapid co-exploration of model architecture and hardware design.

\subsection{IRONSmith: A visual dataflow design environment for AMD Ryzen AI NPUs}
\label{sec:talk027}
\contribauthors{\textbf{Brock Sorenson}, Samer Ali, Curt Bansil, and Aman Arora}

NPUs, such as the AMD Ryzen AI NPU, now ship in consumer and enterprise laptops, but programming them remains an expert task.
The Ryzen AI NPU is programmed through IRON Python and the mlir-aie compiler~\cite{mlir-aie:github,AMD:IRON2025}, which expose a tile-level programming model in which the developer places compute kernels on AI Engine tiles, declares inter-tile buffers (ObjectFIFOs), and schedules host--device data transfers.
Errors often surface only as opaque compiler or runtime failures.

\begin{figure}[tb]
    \includegraphics[width=\columnwidth]{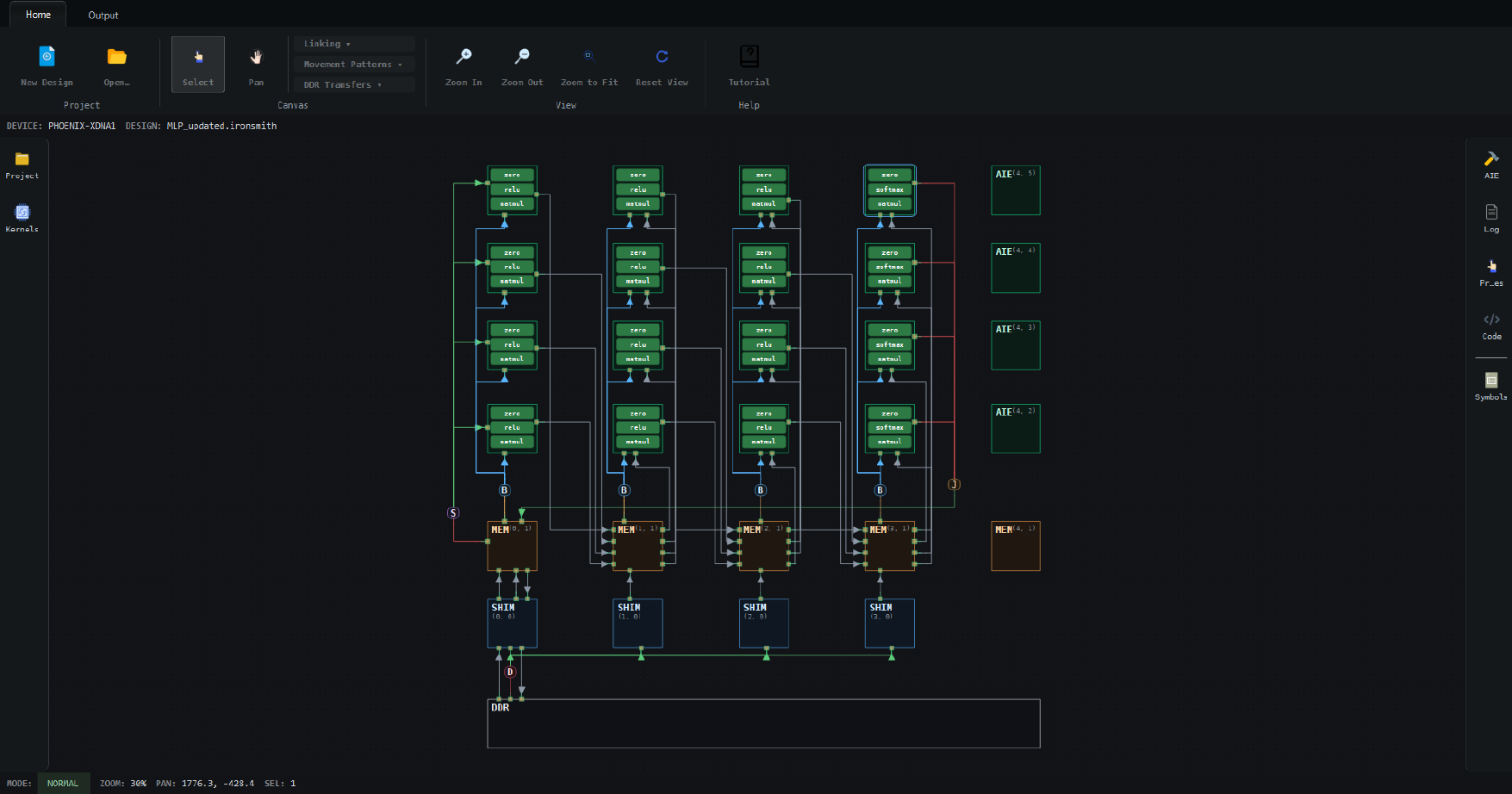}
    \caption{\label{fig:talk027}Four-layer MLP designed in the IRONSmith canvas: 16 compute tiles running three matrix-multiply--ReLU layers and a matrix-multiply--softmax output layer, with weight matrices broadcast from DDR to each tile column and inter-layer activations routed through memory tiles (42 FIFOs in total).}
\end{figure}

IRONSmith is an open-source visual design environment~\cite{Sorenson:2026fastml} that replaces this text-first workflow with an interactive canvas of the AI Engine tile grid.
Users wire tiles with typed connections for each IRON dataflow pattern (ObjectFIFOs, split/join, broadcast, and forwarding), assign kernels from an mlir-aie library, and configure FIFOs, tensor access patterns, and runtime sequences through property panels.
Structural verification flags common errors before code generation, and a back end lowers the canvas into complete, executable IRON Python.
We validated IRONSmith on seven benchmarks, from a single-tile passthrough to a 16-tile general matrix multiplication (GEMM), and on a four-layer MLP across 16 compute tiles (Fig.~\ref{fig:talk027}), all designed without writing code and executed on Ryzen AI hardware.
The tool is available at \url{https://github.com/advent-lab/IRONSmith}.

\emph{Outlook.}
Over the next 5--10 years, NPUs are likely to become as common as GPUs are today, making them a low-cost platform for scientific instruments and teaching.
Yet students, educators, and developers new to hardware are often kept out by the expertise needed to place computation and data movement by hand.
IRONSmith targets this audience: by keeping placement manual but visual, it lets newcomers learn how tiling, buffering, and data movement shape performance, lowering the barrier to entry for hardware optimization of machine learning.
We see three main challenges.
First, tools need in-canvas profiling that shows how each placement choice affects bandwidth and tile utilization.
Second, a common dataflow representation across vendors' spatial accelerators would allow a single design to target many devices.
Third, verification must catch deadlocks and numerical-precision problems before code reaches hardware.
User studies are also needed to measure how much visual tools shorten the learning curve.

\subsection{KalEdge: Bridging ML models and edge AI}
\label{sec:talk030}
\contribauthors{\textbf{Romina Soledad Molina}}

For edge neural network inference, FPGAs offer significant advantages, including reconfigurable parallelism, energy efficiency, and deterministic latency.
However, deploying neural networks on FPGAs remains a major practical challenge.
The main obstacle is not the lack of algorithms but rather the fragmentation of the deployment process.
Meeting the real-world constraints of edge applications requires coordinated decisions across neural network design, compression, hardware implementation, high-level synthesis, and vendor-specific toolchains, demanding expertise across multiple domains.

\begin{figure}[tb]
    \includegraphics[width=.9\columnwidth]{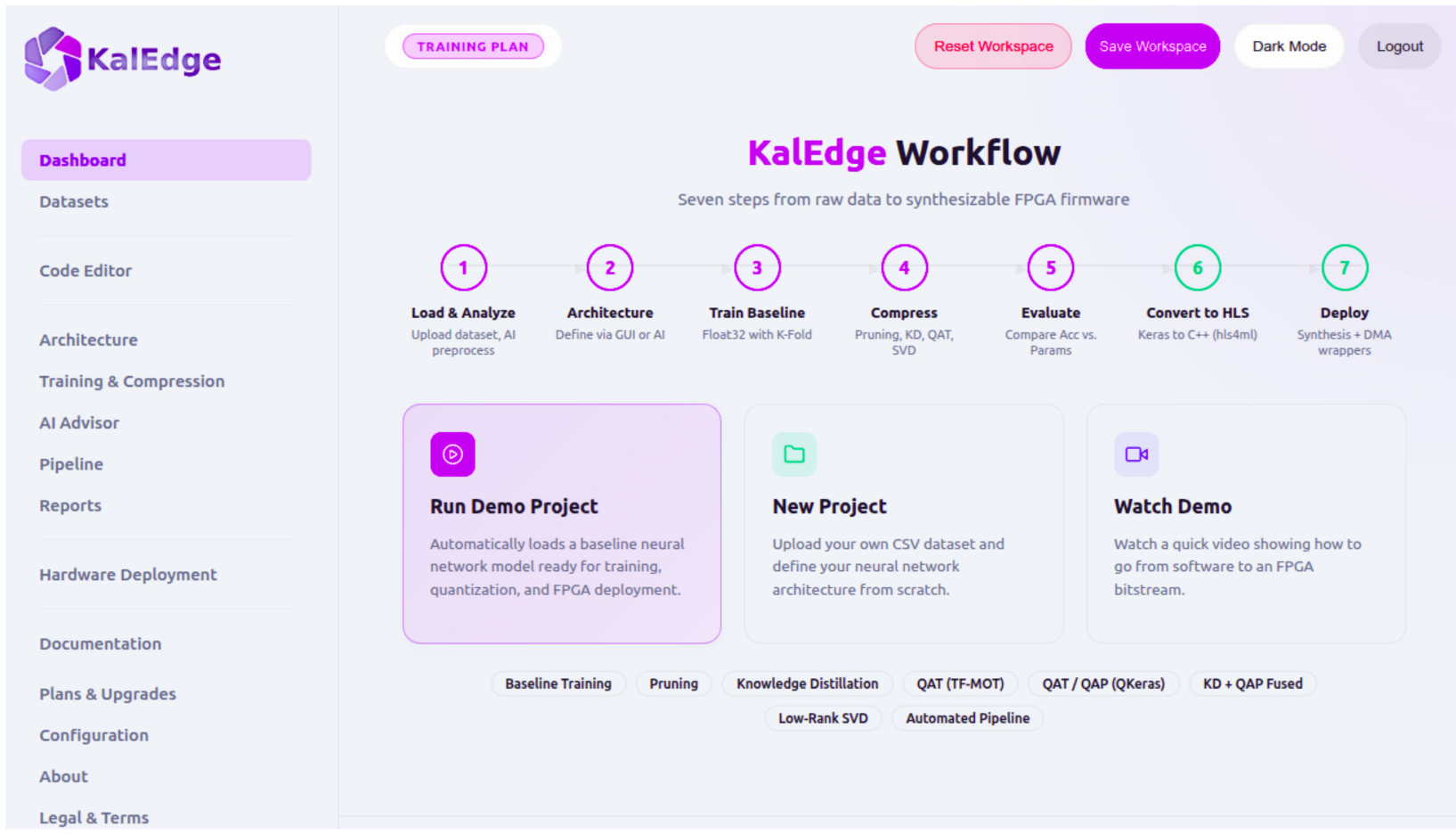}
    \caption{\label{fig:talk030}KalEdge dashboard.}
\end{figure}

KalEdge~\cite{kaledge}, developed by KaleidoForge, addresses this fragmentation through a cloud-based, hardware-aware workflow connecting machine learning development with hardware implementation (Fig.~\ref{fig:talk030}).
The platform integrates model training and compression with hardware generation and deployment, using hls4ml and locally installed tools such as Vitis HLS and Vivado.
AI-assisted decision support guides model, compression, and hardware choices, including techniques such as pruning, quantization, knowledge distillation, and low-rank factorization.
The tutorial demonstrated this workflow with a lightweight neural network for pileup rejection in scintillation detectors, deployed on the HyperFPGA~\cite{hyperfpga}, an open MPSoC-FPGA cluster for research on heterogeneous and energy-efficient computing developed and maintained by the Multidisciplinary Laboratory within the STI Unit of the Abdus Salam International Centre for Theoretical Physics.

Looking ahead, key challenges include automating hardware-aware design and improving reliability after deployment.
Resource and performance estimators could enable tighter integration with neural architecture search, while reliability-aware design and fault-injection capabilities could assess robustness to hardware faults.
Emerging paradigms such as split and neuromorphic computing, including spiking neural networks, as well as heterogeneous platforms based on RISC-V and automated ASIC flows, will require increasingly flexible deployment workflows.
Crucially, these capabilities should not increase user-facing complexity.
Platforms such as KalEdge can help integrate specialized tools such as hls4ml into broader workflows, moving toward an ecosystem where deploying sophisticated AI models to custom hardware becomes as straightforward as compiling traditional software.

\subsection{Scaling out hls4ml for ASICs: A surrogate model for neural network accelerator synthesis metrics}
\label{sec:talk075}
\contribauthors{Aaron R. Young, Angelos Ioannou, \textbf{Arghya Ranjan Das}, Benjamin Hawks, David Burnette, Davide Braga, Farah Fahim, Giuseppe Di Guglielmo, Harish Jamakhandi, Hershel Weiner, Jason Weitz, Javier Duarte, Kyle Woodworth, Mia Liu, and Nhan Tran}

Modern scientific instruments and edge computing systems increasingly require machine learning inference within stringent latency, power, and resource budgets.
Applications in radiation environments and at cryogenic temperatures further motivate custom ASIC accelerators tailored to their operating conditions.
Designing these accelerators requires exploring network architectures, numerical precisions, and hardware configurations, but synthesis can take hours per candidate.
Surrogate models that predict synthesis metrics in milliseconds make this exploration practical.

We extend the FPGA surrogate methodology of wa-hls4ml~\cite{Hawks:2025hew} to the hls4ml~\cite{Schulte:2025mai} ASIC flow, using over half a million designs synthesized with Siemens Catapult HLS across Nangate 45\,nm and GlobalFoundries 22FDX.
Our transformer and graph neural network surrogates predict the area and latency of dense neural network accelerators.
On held-out Nangate designs within the training distribution, the best model achieves $R^2=0.9997$ for latency and $R^2=0.9991$ for area~\cite{das2026scaling}; throughput is computed analytically.

Beyond interpolation, a sum-decomposition readout head learns per-layer cost contributions and sums them to predict accelerator metrics.
This structure enables accurate extrapolation from shallow training networks to deeper architectures, including networks with ten layers.
Transfer learning further adapts the Nangate model to room-temperature GF22FDX by fine-tuning only the readout head, using a target-node dataset approximately one tenth the size of the Nangate corpus.
Together, these results demonstrate that the learned representations of synthesis behavior support both depth extrapolation and efficient adaptation between technology nodes.

\begin{figure}[tb]
    \centering
    \includegraphics[width=\columnwidth]{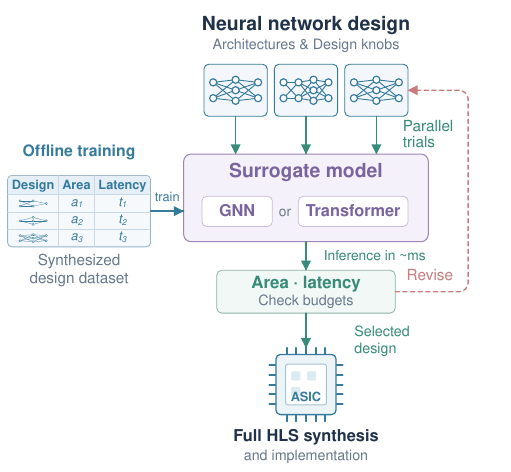}
    \caption{\label{fig:talk075}Surrogate model pipeline for ASICs, which predicts area and latency with milliseconds of inference time.}
\end{figure}

In the near future, extending this approach to additional architectural designs and further technology nodes would broaden the range of scientific workloads supported by automated accelerator design.
Cryogenic GF22FDX is a particularly relevant target, requiring adaptation and validation as cryogenic process design kits become available.
Integrating these surrogates into hardware-aware architecture search and agentic design workflows (Fig.~\ref{fig:talk075}) could allow thousands of candidates to be evaluated against area and latency budgets, with full synthesis reserved for selected designs.
This would support closer co-design of scientific algorithms and their hardware implementations.

\subsection{SNAC-Pack: Surrogate neural architecture codesign package for hardware-aware machine learning}
\label{sec:talk082}
\contribauthors{\textbf{Jason Weitz}, Aaron Wang, Benjamin Hawks, Dmitri Peter Demler, Javier Duarte, and Nhan Tran}

\begin{figure}[tb]
    \includegraphics[width=\columnwidth]{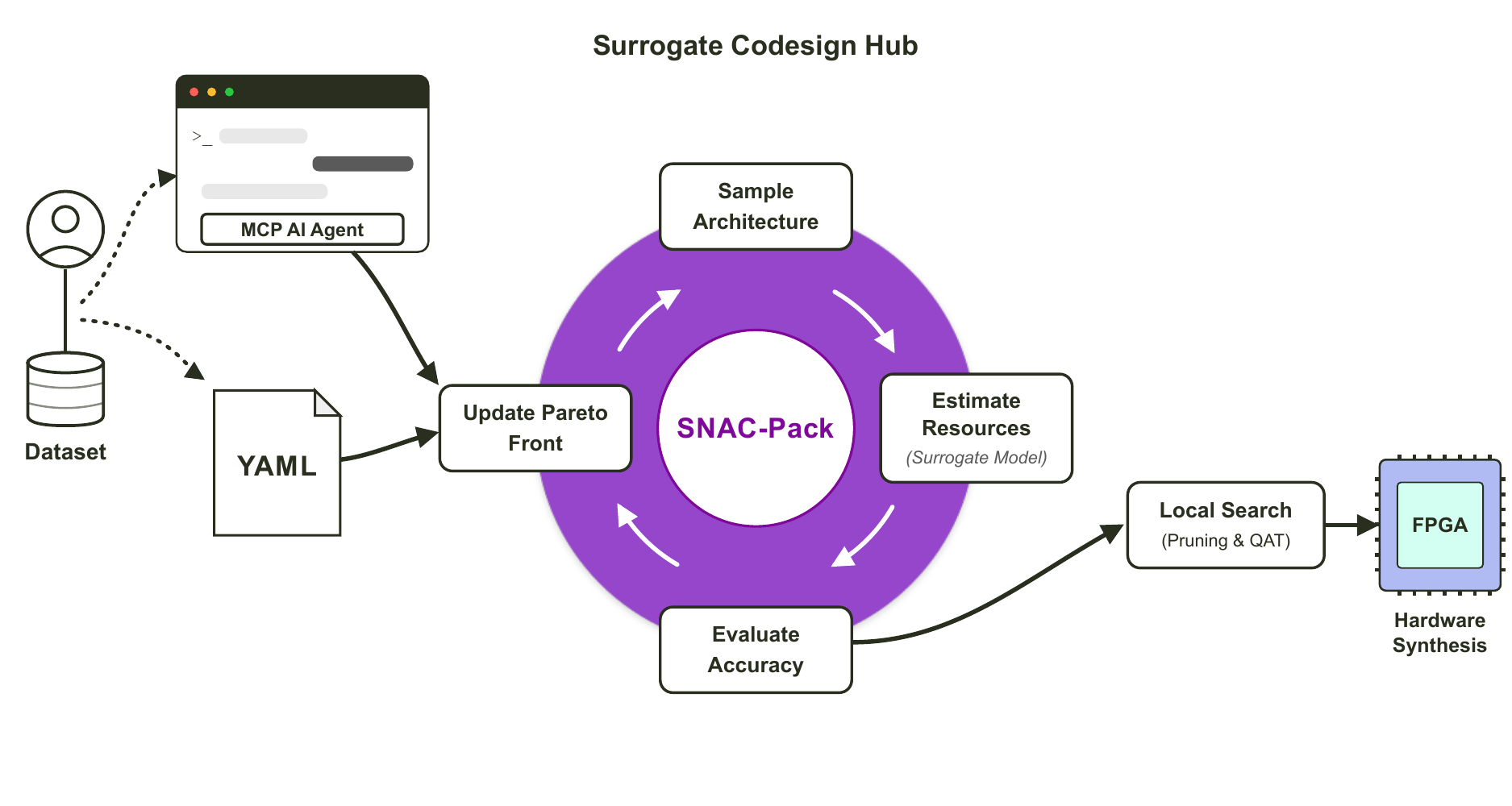}
    \caption{\label{fig:talk082}SNAC-Pack pipeline.}
\end{figure}

Neural architecture search (NAS) is a powerful approach for automating model design, but existing methods often optimize for accuracy alone or rely on proxy metrics such as bit operations (BOPs) that correlate poorly with hardware cost.
This gap is particularly large for FPGA deployment, where cost is dominated by a multidimensional budget of LUTs, DSPs, flip-flops, block RAM (BRAM), and latency.
We present the Surrogate Neural Architecture Codesign Package (SNAC-Pack), an open-source framework for hardware-aware neural architecture co-design and end-to-end FPGA deployment~\cite{Weitz:2025dia,Weitz:2026xsv} (Fig.~\ref{fig:talk082}).
SNAC-Pack runs a multi-objective global search with Optuna and NSGA-II, using a hardware surrogate model to provide per-trial resource and latency estimates and avoid the synthesis cost that would otherwise dominate the search loop.
A local search stage then applies QAT and iterative magnitude pruning, after which the final model is synthesized to FPGA firmware via the hls4ml library.
We demonstrate SNAC-Pack on jet classification at the LHC and superconducting qubit readout, discovering compact architectures that match or exceed strong baselines on the task metric while reducing FPGA resource utilization.
For qubit readout, SNAC-Pack reduces design-space exploration from months of manual tuning to hours of automated search.

Several challenges remain before this type of automated co-design can be applied broadly.
Hardware surrogate models are typically trained for a particular design flow and target device, making it expensive to extend searches to new hardware platforms.
Developing surrogates that can generalize or be efficiently adapted across devices, technologies, and model families would substantially expand the accessible design space.
Search methods must also move beyond a small set of objectives to consider quantities such as power, throughput, memory, and robustness while keeping the optimization computationally tractable.
Over the next 5--10 years, we expect advances in surrogate modeling, automated hardware design tools, and scalable optimization to enable much broader exploration of the joint model and hardware design space.
Rather than designing a neural network first and determining how to deploy it afterward, these tools could make deployment constraints part of model design from the beginning.

\subsection{Design rules for extreme-edge scientific computing on AI Engines}
\label{sec:talk081}
\contribauthors{\textbf{Zhenghua Ma}, G Abarajithan, Dimitrios Danopoulos, Olivia Weng, Francesco Restuccia, and Ryan Kastner}

Machine learning inference for extreme-edge scientific applications requires microsecond latency, high throughput, and fully on-chip weight storage.
Spatial dataflow implementations are common for extreme-edge applications.
Spatial dataflow works well for small networks, but it fails to scale to larger models due to inherent resource scaling limitations.
AIEs on modern FPGA SoCs offer a promising alternative with high compute density and additional on-chip memory.
However, the architecture, programming model, and performance-scaling behavior of AI Engines differ fundamentally from those of the programmable logic (PL), making direct comparison nontrivial and the benefits of using AI Engines unclear.
Our work~\cite{Ma2026DesignRules} addresses how and when extreme-edge scientific neural networks should be implemented on AI Engines versus programmable logic.

Through architectural characterization and microbenchmarking, we derive practical criteria for choosing between PL and AIE implementations.
The latency-adjusted resource equivalence (LARE) metric identifies the PL resource budget required to match AIE performance and facilitates decision-making.
We further propose spatial and API-level dataflow optimizations tailored to low-latency scientific inference.
In cycle-accurate emulation targeting the Versal VEK280, optimized mappings of three 8-bit networks achieve 58.8 to 97.9 million inferences per second at latencies of 1.2 to 2.0\,$\mu$s.
The evaluated hls4ml~\cite{Schulte:2025mai} implementations of these networks on PL could not meet the 40\,MHz throughput target.

These results demonstrate the potential of AIEs for low-latency extreme-edge scientific applications.
Future work should extend design-space exploration to convolutional, graph, recurrent, and attention-based neural networks, assessing whether these architectures can meet on-chip inference latency requirements on throughput-optimized AIEs.
Design rules should also be grounded in lower-level architectural analysis.
Analytical models and simulations should explain how hardware constraints, mapping choices, and scheduling decisions determine performance.
This foundation would help generalize the design rules to other neural networks and edge AI architectures.

\subsection{Accelerating the full Particle Transformer on the AMD Versal AI Engine}
\label{sec:talk061}
\contribauthors{\textbf{Yuheon Joh} and Ryan Kastner}

Detectors at the LHC produce tens of terabytes of data per second, and the Level-1 trigger must decide within a few microseconds which collisions to keep.
The Particle Transformer (ParT) reaches 86.1\% accuracy on the JetClass dataset, but it has so far run offline on GPUs.
This work asks whether the full ParT can be mapped onto the AMD Versal AIE, an array of vector-processor tiles that offers deterministic latency without off-chip memory traffic.

We build on a framework for mapping integer-only transformers to the AIE~\cite{koski2026reconfigurable}; this framework provided dense, residual, attention-score, and integer softmax kernels and a simplified ParT.
The full model is considerably larger: 128 particles with 128-dimensional embeddings, a particle-embedding network ($24\!\to\!128\!\to\!512\!\to\!128$), eight particle-attention blocks with eight heads whose attention is biased by pairwise particle features, a learned class token followed by two class-attention blocks, a final LayerNorm, and a ten-class output layer.
We added the missing operations, including LayerNorm and GELU, and addressed two mapping problems on the VCK190.

First, the limited memory of each AIE tile requires careful movement of the weights.
Each AIE tile has 32\,KiB of data memory, while the int8 weights of a single feed-forward layer take 64\,KiB.
We therefore shard each layer's weights across several tiles, broadcast the activations to all of them, and combine the partial results.
Second, the original attention mapping placed the $Q$, $K$, and $V$ projections, the softmax of $QK^{\mathrm{T}}$, and the multiplication by $V$ on separate tiles, so attention consumed most of the array.
Fusing all these steps for one head onto one tile reduced the attention tile count from 400 to 80, and the full design uses 328 tiles.

In AIE simulation with synthetic int8 inputs and weights, the particle embedding takes 0.61\,ms, multi-head attention 2.85\,ms, one particle-attention block 3.82\,ms, one class-attention block 4.08\,ms, and the classifier and argmax 0.09\,ms.

These latencies are still about three orders of magnitude above the Level-1 budget, so the immediate value of this work is showing that the whole architecture fits on a spatial AI accelerator.
The remaining steps include implementing the pairwise-feature embedding (PairEmbed), simulating the complete 328-tile design end to end (currently prohibitively slow), and evaluating accuracy with trained weights and real jet data.
Larger per-tile memories in newer AIE generations, together with reduced-precision kernels, are the most direct routes to lower latency.

\subsection{Extensible transformer architecture implementation on AMD AI Engines for ultra-low-latency stream-data processing}
\label{sec:talk097}
\contribauthors{\textbf{Elias Leutgeb}, \textbf{Fabian Helmberger}, and \textbf{Thomas Owen James}}

This project, funded by Oracle in partnership with CERN openlab, aims to use AMD Versal AIEs to implement a configurable transformer architecture capable of stream-processing large amounts of detector data with latencies on the order of microseconds.
Some AMD Versal devices contain both a traditional FPGA component, known as the programmable logic, and a linear algebra accelerator, made up of AIE cores~\cite{AMDVersalAIEngine}.
The target is to use the increased computational capabilities afforded by the AIEs to implement deep learning models not possible on previous generations of FPGAs.
The current target platform for the work is the AMD VEK280 development kit with the Versal AI Edge 2802 device.

The initial implementation, based on the example model in Ref.~\cite{Vaswani2017}, consisted of four attention heads, followed by a layer normalization and two fully connected layers.
The softmax function, necessary for calculating the attention, was implemented in a small lookup table for performance optimization.
This implementation used only 27 out of the 304 AIE tiles available on the device and was tested with up to 64 input tokens per inference.
In this configuration, the end-to-end latency with eight and four dimensions per head was measured at 54 and 40\,$\mu$s, respectively.

\begin{figure}[tb]
    \centering

    \begin{tabular}{@{}c@{\hspace{0.5cm}}c@{}}
        (a) &
        \hspace{0.25cm}\raisebox{-0.5\height}{\includegraphics[width=6cm]{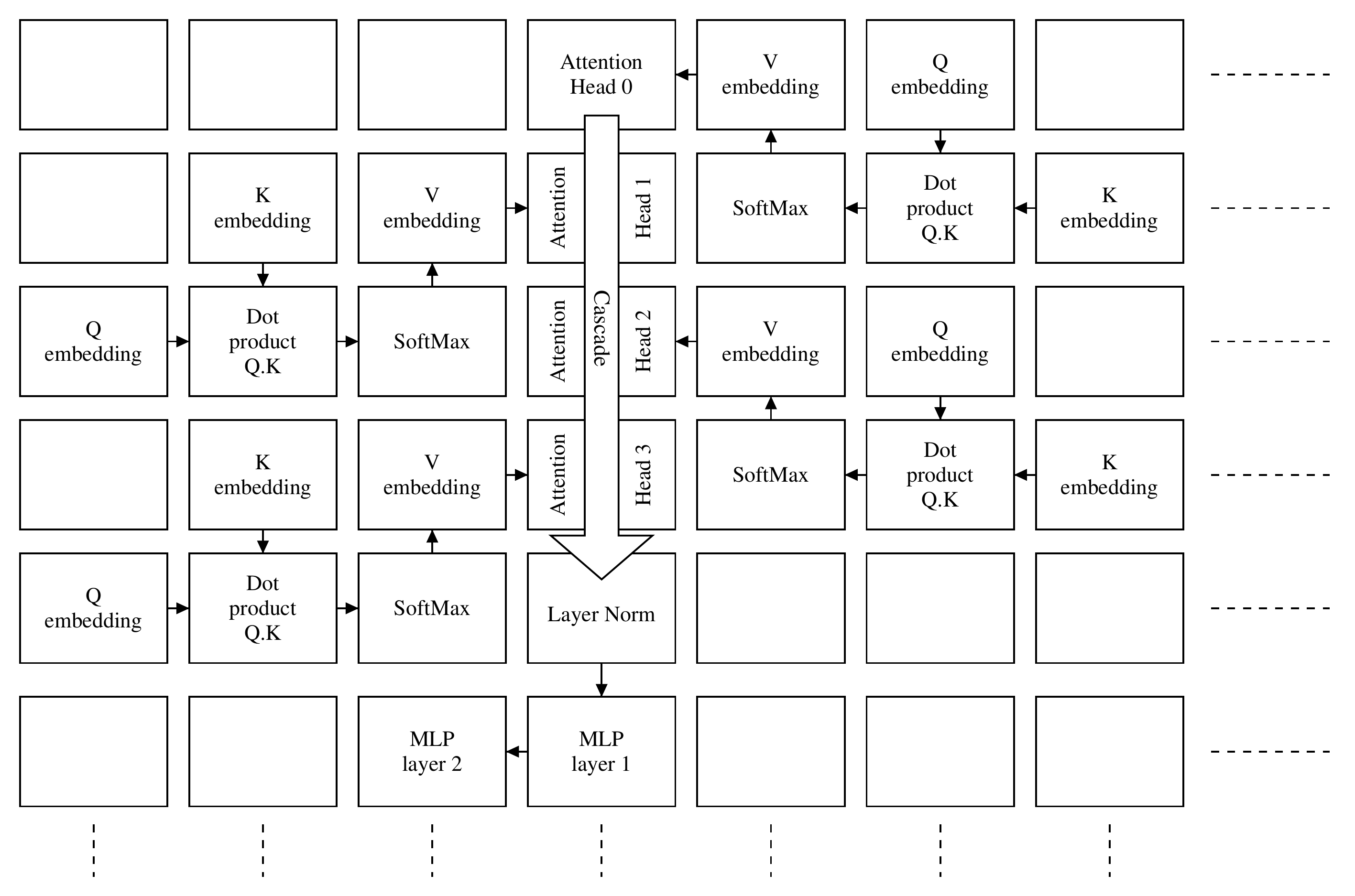}}\vspace{0.6cm}
        \\[1cm] (b) &
        \raisebox{-0.5\height}{\includegraphics[width=6.5cm]{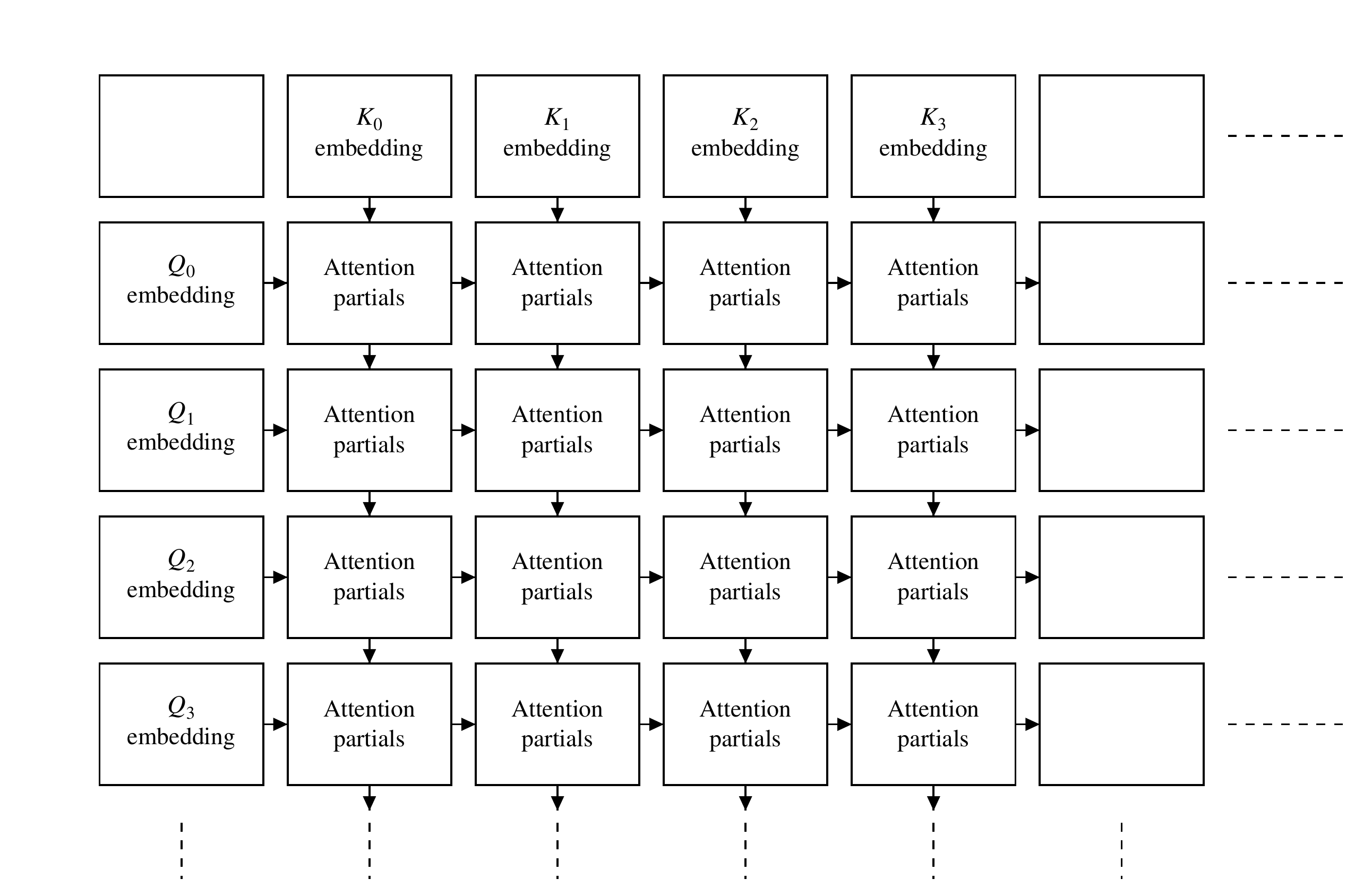}}
    \end{tabular}

    \caption{(a) Initial transformer architecture on AIE tiles.
        (b) Second version of the implementation.
        Each box represents an AIE tile, and arrows show the dataflow between tiles.}
    \label{fig:talk097}
\end{figure}

An improved version of the architecture, depicted in Fig.~\ref{fig:talk097}, was developed to improve the model throughput and allow for better scaling with the number of input tokens.
This implementation borrows from the ideas of FlashAttention~\cite{FlashAttention2022} and Exact Linear-Scan Attention~\cite{ELSA2026} to break down the attention mechanism into attention partials that can be computed independently and summed.
Both architectures use 16-bit integer inputs and outputs, and 32-bit integers for the attention scoring.
In this implementation, a latency of around 1.7\,$\mu$s was achieved up to the layer normalization step.
More recent improvements reduce this latency further by fusing several steps into a single kernel.

By 2030, the HL-LHC will begin operation, with an instantaneous luminosity about five times the original LHC design value.
As we prepare for this challenge, the wider market forces are not in our favor.
Dramatically increasing prices of DRAM, storage, and compute driven by the AI boom mean that it is now unlikely that we will be able to afford the level of compute and storage that we had originally envisioned for the experiments.
Allocating those limited resources to interesting physics is therefore more important than ever, and high-throughput data-streaming processors, such as our AIE transformer implementation, will be a powerful tool to maximize physics impact in a resource-constrained world.

\subsection{Autoregressive models with HGQ and hls4ml on Altera FPGAs}
\label{sec:talk066}
\contribauthors{Bu{\u{g}}ra Ceylan, \textbf{Lauri Laatu}, Alisa Nikiforova, Jovan Mitrevski, Chang Sun, Suleyman Demirsoy, and Alexander Tapper}

\paragraph{Current state and recent advances.}
Autoregressive transformers hold great potential for computationally intensive scientific simulations, such as particle physics event generation and time-series modeling.
Because sequential next-token prediction repeatedly accesses model weights and a growing key-value (KV) cache, inference is typically memory-bandwidth bound on standard processors.
FPGAs overcome this bottleneck by storing both weights and the KV cache directly in on-chip BRAM for ultra-low-latency retrieval.

Building on hls4ml, we developed an accelerator flow targeting Altera Agilex~7 FPGAs (BittWare IA-840f) using the Open FPGA Stack (OFS) and the Altera HLS compiler.
We introduced a causal multi-head attention layer and an on-chip feedback loop that processes an initial host prompt via PCIe before switching to autonomous on-chip next-token generation.
Models were compressed using HGQ2, which learns optimal per-tensor bit widths during training by minimizing EBOPs.
On the TinyStories benchmark, our implementation achieves host-to-host throughputs of ${\sim}116\text{k}\text{--}229\text{k}$\,tokens/s at clock frequencies up to 351\,MHz.
Applied to high-energy physics on the JetClass dataset---discretizing continuous particle kinematics ($p_\mathrm{T}, \Delta\eta, \Delta\phi$) to generate 64-particle jets sequentially---the accelerator achieves ${\sim}50\text{k}\text{--}100\text{k}$\,tokens/s.

\paragraph{Open technical challenges.}
Fully exploiting FPGA pipelines for autoregressive generation requires resolving several hardware and compiler bottlenecks:
\begin{itemize}
    \item \textbf{Causal einsum contention:} The primary compute bottleneck is the causal attention einsum, which executes a dense operation between the input vector and the KV cache while simultaneously storing incoming $k$ and $v$ vectors.
    While loop tiling and bypassing the cache to compute directly with incoming $k/v$ vectors eliminate immediate read-after-write delays, further architectural optimization is required.
    \item \textbf{Token-level pipelining:} While internal layer loops are pipelined, sequential token dependencies prevent cross-token pipelining.
    Memory-mapped batch processing across $N$ independent prompts is needed to interleave tokens and keep the pipeline saturated during generation.
    \item \textbf{Speculative exit stalls:} Dynamic termination relies on reading an exit flag from the incoming pipe, which blocks loop pipelining.
    Forcing loop pipelining via speculative iterations (\texttt{speculated\_iterations=1}) risks a read stall on the empty pipe after the final token before the task sequence exits, requiring safer hardware- or compiler-level flush mechanisms.
    \item \textbf{Resource reuse and low-bit-width accuracy:} Instantiating separate softmax lookup tables per layer wastes memory; sequential execution allows layers with similar quantization precisions to share tables.
    Additionally, while HGQ enables mostly 1-bit weights, extreme binary quantization degrades sensitive distributions like jet pseudorapidity ($\Delta\eta$), requiring more efficient utilization of ultra-low bit widths to balance hardware area and model accuracy.
\end{itemize}

\paragraph{5--10 year outlook.}
Transitioning FPGA-based autoregressive models from compact prototypes into workhorse engines for real-time scientific simulation requires co-design across two primary areas:
\begin{enumerate}
    \item \textbf{HLS compiler evolution:} Compilers must natively support dynamic control flow, non-blocking speculative pipe reads, and automated memory-mapped context switching for batched autoregressive streams without manual hardware workarounds.
    \item \textbf{Scaling to larger models:} Overcoming single-chip BRAM limits to deploy larger scientific models will require automated partitioning of weights and KV caches across multi-FPGA interconnects, alongside more effective quantization-aware training strategies that maintain high fidelity at extreme compression ratios.
\end{enumerate}

\subsection{SliceFI and FlowFI: Fault injection tools for resilient edge neural networks}
\label{sec:talk085}
\contribauthors{Andres Meza, Olivia Weng, Nhan Tran, Ryan Kastner, \textbf{Raymond Duenas}, G Abarajithan, Abdulrahman Mahmoud, Jen Switzer, Danial Zuberi, Keerthivasan Vijayakumar, and Zhenghua Ma}

\paragraph{SliceFI.}
When deployed in edge applications, neural networks (NNs) undergo numerous changes to ensure they adhere to strict power, performance, and size constraints while also being robust to faults.
In prior work, NN robustness is evaluated using a bit-level ranking based on how sensitive an edge NN is to a fault in a given parameter bit.
Unfortunately, the fault injection (FI) campaigns used to generate such sensitivity rankings are extremely time-consuming.

SliceFI is a fault injection tool that enables efficient NN robustness analysis by performing a reduced number of model computations per fault injection.
Prior to fault injection, SliceFI creates layer-wise model ``slices'' and then caches the expected outputs for each slice.
During fault injection, SliceFI determines the sensitivity of a bit using a statistical heuristic involving the deviation from its slice's expected output.
By not recomputing upstream or downstream slices, SliceFI allows designers to rapidly produce bit-level sensitivity rankings during the edge NN design process.
We compare the fault injection performance (time and accuracy) of SliceFI to state-of-the-art FI tools on a variety of edge NN architectures and datasets.
On small, medium, and large NNs trained on the Smart Pixels dataset~\cite{Yoo:2023lxy}, SliceFI performs exhaustive fault injection campaigns with speedups of $85.0\times$, $60.9\times$, and $29.6\times$ compared to the ``unsliced'' baseline.

As we continue to develop SliceFI, the primary open challenge is how to apply the slicing and caching approach to NNs with complex model topologies such as recurrent NNs, which possess feedback loops.
For such models, more symbolic and empirical analysis must be done to determine how to best slice and cache the model to maintain the speedup offered by SliceFI.

\paragraph{FlowFI.}
As ML capabilities continue to advance, their adoption in both mission-critical and fault-prone environments expands.
The accelerators that support these models must preserve the validity of model measurements while operating under strict latency and power budgets.
To provide reliable intelligence at the edge, resilience must be adopted as a design objective alongside power, performance, and area.
FlowFI investigates how accelerator dataflow and quantization affect vulnerability to hardware faults.
We examine stuck-at faults in processing element (PE) registers and the supporting SRAM buffers that supply inputs and weights to systolic arrays, across weight-, input-, and output-stationary dataflows.
Furthermore, FlowFI ranks fault sites from most to least sensitive, evaluating various dataflows with different number formats.
Our results indicate that a fault in identical PE operand register bits can cause substantially different amounts of damage depending on the implemented dataflow and number format.
On the Smart Pixels dataset with INT8 quantization, stuck-at faults in the PE input register caused on average 75.5\% of inputs to be misclassified under the weight-stationary dataflow compared with 21.9\% under the output-stationary dataflow, a $3.5\times$ difference.

One challenge as we continue to develop FlowFI is to extend its fault injection capabilities beyond the systolic array registers and supporting SRAM buffers to the hardware that moves data and controls execution.
Potential targets include direct memory access controllers and configuration registers.
We expect the optimal dataflow and number format to depend on both the hardware and model architecture.
FlowFI will support design-specific exploration of power, performance, area, and resilience (PPA-R) trade-offs under both stuck-at and transient faults.

\paragraph{Looking forward.}
Over the next five to ten years, progress will require extensive collaboration among accelerator designers, reliability researchers, and domain scientists to define acceptable failure rates and scientific error budgets.
Reproducible evaluation methods across accelerator designs, scientific workloads, dataflows, and number formats benefit from domain-specific knowledge during their development.
Future validation studies, conducted separately from FlowFI's Python implementation, could compare its predictions with RTL fault injection campaigns under matched hardware configurations and fault assumptions.
Collaboration with physicists across national laboratories and academia could enable complementary irradiation experiments to inform and test future models of radiation-induced transient faults, following approaches such as that of Coelho et al.~\cite{coelho2026thinking}.
Establishing collaboration and partnerships with accelerator architects will provide access to the details needed for faithful modeling and validation of fault injection tools.
These collaborations could enable experimentally validated methods for evaluating power, performance, area, and resilience trade-offs and guiding protection strategies across accelerator architectures.

\subsection{Silicon and memristive integrated neuromorphic systems for distributed parallel AI at extreme scale and efficiency}
\label{sec:talk115}
\contribauthors{\textbf{Gert Cauwenberghs}}

The mammalian brain offers an existence proof of remarkable general intelligence for perception and cognition, realized by hierarchical assemblies of massively parallel, yet imprecise and slow, elements that operate near fundamental thermodynamic limits of noise and energy efficiency~\cite{vonNeumann_1958,Churchland_MITPress1992}.
Neuromorphic systems in custom silicon and integrated bioelectronics whose physical realization adheres to the same fundamental principles approach the brain's natural intelligence, efficiency, and resilience~\cite{Cauwenberghs_PNAS2013}.

Neuromorphic and artificially intelligent cognitive computing systems-on-chip, implemented as neurosynaptic crossbar arrays in custom CMOS compute-in-memory and memristive resistive random-access memory (RRAM) technology, combine the efficiency of local interconnects with flexibility and sparsity in global interconnects.
They realize a wide class of deeply layered and recurrent neural network topologies, with embedded local plasticity for online learning, at a fraction of the computational and energy cost of CPU and GPU implementations~\cite{Wan_Nature2022}.

Their scalability and superior efficiency derive from the massive parallelism and hierarchical structure of the neural representation.
Dense local synaptic connectivity within cores, modeled after the brain's gray matter, is combined with sparse global connectivity across cores, modeled after the brain's white matter, through high-bandwidth reconfigurable interconnects on chip and hierarchically structured interconnects across chips.
Embedded self-learning functions in the dynamically reconfigurable architecture further give these systems the capacity to adapt continuously to varying operating conditions and unpredictable environments.

\begin{figure*}[tb]
    \centering
    \includegraphics[width=0.85\textwidth]{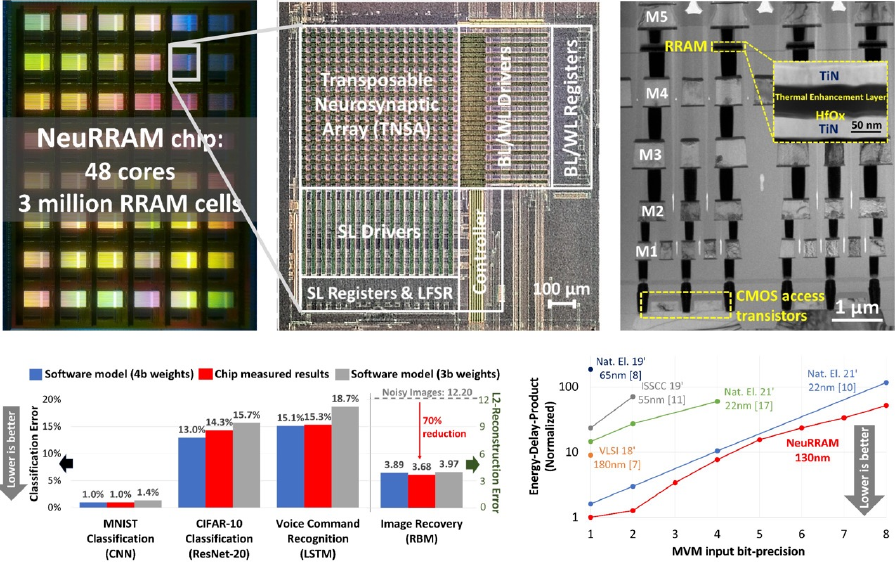}
    \caption{\label{fig:talk115}NeuRRAM~\cite{Wan_Nature2022}, an early example of neuromorphic AI hardware that is both effective and efficient.
    It is the first fully integrated RRAM-based neuromorphic compute-in-memory chip for reconfigurable, heterogeneous AI at the edge to combine superior energy efficiency, high versatility in configuring cores for diverse model architectures, and inference accuracy comparable to software.
    Top: the chip, one of its cores, and a cross section of the RRAM devices above the CMOS access transistors.
    Bottom: errors measured on the chip compared with those of software models (left), and normalized energy-delay product versus the input precision of matrix-vector multiplication (MVM), compared with previous chips (right).
    Adapted from Ref.~\cite{Wan_Nature2022}; bracketed numbers in the image refer to the bibliography therein.}
\end{figure*}

Dynamically reconfigurable neuromorphic architectures allow highly specialized custom hardware, modeled after the principles of effective and efficient information processing in the brain, to be tailored in situ to a wide range of applications.
This versatility compromises neither the accuracy nor the efficiency of the hardware, so all three can be optimized simultaneously~\cite{Wan_Nature2022} (Fig.~\ref{fig:talk115}).

Physical advances that bring the energy cost of computing closer to fundamental thermodynamic limits promise to substantially lower the energy footprint of AI at scale.
Adiabatic energy recycling in charge-mode crossbar arrays permits extreme scaling in energy efficiency, approaching that of synaptic transmission in the mammalian brain, at less than one femtojoule per synaptic operation~\cite{Karakiewicz_SJ2012}.

\section{Intelligence at the sensor}
\label{sec:sensor}
\sectionleads{Corrinne Mills and Tae Min Hong}

To maximize the science potential of next-generation colliders, including the Future Circular Collider (FCC), a muon collider, and the Electron-Ion Collider (EIC), the corresponding detectors must be built with finer segmentation than the current generation, as well as with mechanisms to reject the large instrumental backgrounds inherent to these colliders, such as beam-induced background and ``pileup'' collisions.
Reading out the corresponding billions of channels at the collision rate is a formidable challenge, analogous to the ``memory wall'' facing AI computation at scale~\cite{Gholami:2024memwall}.
In addition to the traditional strategy of using a ``trigger'' to select a subset of events considered to be most interesting for later analysis, a new area of detector development aims to move initial processing of the data onto the detector itself, co-locating computation and inference with the detector elements in the form of custom devices to perform physically motivated data reduction at the source.

The contributions in this section explore that frontier through custom ASICs that reconstruct a particle trajectory through a silicon sensor while rejecting backgrounds (Secs.~\ref{sec:talk031}--\ref{sec:talk100}), replacement of the encoding or decoding step of an autoencoder to make latent-space information decodable fast enough to use in a trigger (Sec.~\ref{sec:talk068}) or to efficiently encode the latent space on the detector (Sec.~\ref{sec:talk002}), and a spiking neural network (SNN) to measure the rates of primary ionization clusters in drift chambers for particle identification (Sec.~\ref{sec:talk016}).
These incorporate and develop edge computing technologies from the deployment of neural networks on an ASIC through more novel formats, such as memristive in-memory computing (IMC) and SNNs.

The primary challenge in the next five years will be to bring these devices into the physical world.
Many now exist as compelling simulation models and even prototype devices, but need to be deployed with sensors in particle beams and at collider detectors to prove the technology and guide its further development.
The HL-LHC---including the ALICE, ATLAS, and CMS upgrades---will be an important intermediate step and testbed.
Operating detectors with onboard AI will bring its own challenges, including the need to adapt to changing detector conditions by updating weights or analogous programmable parameters.
It is interesting to envision agentic systems that perform these updates, using conventional or reinforcement learning to maintain performance.
Intertwined with the push into the physical world is a move toward automated design, where detectors can increasingly be optimized to high-level requirements using AI.
Looking further ahead, a key challenge is to move beyond independent improvements on-sensor, near-sensor, and offline, such as those described here, toward an integrated, optimized end-to-end AI flow from raw data to physics.

\subsection{On-chip probabilistic inference for charged-particle tracking at the sensor edge}
\label{sec:talk031}
\contribauthors{Abhijith Gandrakota, Ana Sof\'ia Calle Mu\~{n}oz, Arghya Ranjan Das, Benjamin Parpillon, Benjamin Weiss, Chinar Syal, Corrinne Mills, Daniel Abadjiev, Danush Shekar, \textbf{David Jiang}, Doug Berry, Eliza Howard, Farah Fahim, Giuseppe Di Guglielmo, Harshul Gupta, Jannicke Pearkes, Jennet Dickinson, James Hirschauer, Karri Folan Di Petrillo, Keith Ulmer, Lindsey Gray, Mark S. Neubauer, Mia Liu, Mohammad Abrar Wadud, Morris Swartz, Nhan Tran, Nicholas Manganelli, Petar Maksimovic, Rachel Kovach-Fuentes, Ricardo Silvestre, Ron Lipton, Shiqi Kuang, and Vasilije Perovic}

With the upcoming HL-LHC, real-time triggering at Level-1 faces escalating pressure from increasing pileup~\cite{Zabi:2020gjd, run3_detector_paper, TRIG-2022-01}, and the correspondingly higher momentum thresholds needed to control rates threaten to limit the physics reach of the experiment.
The physics goals of the HL-LHC, such as measuring the Higgs boson self-coupling or searching for rare new-physics signatures, are constrained by the quality of the Level-1 trigger, which saves less than 2\% of all collisions.
Because information from the inner tracker (pixel) region of the detector is not available at Level-1, events that look unremarkable to the calorimeters and muon systems may be discarded, even when the inner tracker holds a signature of interest such as displaced vertices or unusual cluster shapes.

Smart Pixels~\cite{regression, smartpixelprototype, Yoo:2023lxy, Badea:2024zoq, testing} addresses this gap by proposing to embed lightweight neural networks directly in the readout ASICs of the pixel detector.
By analyzing the spatiotemporal pattern of charge each particle deposits onto an array of pixel sensors, such on-chip networks could infer a charged particle's incidence angle and position in real time.
However, the ASIC digitizes each pixel's signal to only 2 bits, which severely limits the information available to the model.
To address this, we introduce a \textit{Soft Quantize Layer} that uses a straight-through estimator~\cite{bengio2013estimating} to learn optimal charge thresholds during training, preserving model performance despite the highly compressed input.
This makes on-chip inference viable under realistic readout constraints, reducing data rates at the source and opening a path for pixel information to contribute to Level-1 trigger decisions.

Across seven neural network implementations spanning two-dimensional convolutional networks, one-dimensional convolutional networks, and multilayer perceptrons, we demonstrate that lightweight models can accurately regress a charged particle's local impact position $(x, y)$ and direction, parameterized by the incidence angles $\alpha$ and $\beta$ in the two orthogonal sensor planes.
We explore three output configurations with increasing complexity: \textit{Slim}, predicting three parameters $(x, y, \cot\beta)$; \textit{Full}, predicting four parameters $(x, y, \cot\alpha, \cot\beta)$ and their uncertainties; and \textit{Max}, additionally predicting the full covariance matrix.
Using hls4ml~\cite{Schulte:2025mai, fastml_hls4ml, hls4ml_cnn_1} and Siemens Catapult HLS~\cite{catapult}, these models are synthesized into hardware implementations that meet the 40\,MHz throughput requirement~\cite{TRIG-2022-01}, achieving a latency of two clock cycles and an initiation interval of one.
The hardware implementations closely reproduce their software counterparts, with a per-layer mean squared error below $10^{-4}$.

Building on these results, we are working toward a tape-out, in TSMC 28\,nm technology, of a chip that integrates a region-of-interest (ROI) finder with a compact neural network using the \textit{Slim} output configuration.
The ROI finder identifies the centers of charge clusters within a $48 \times 192$ pixel array and extracts $16 \times 16$ pixel regions from the first and last timeframes, separated by 3.8\,ns, for neural network inference.
Its fully combinational RTL implementation has been validated and synthesized, achieving an estimated area of 0.655\,mm$^2$.
The Slim neural network implementations have estimated HLS areas ranging from 0.288 to 0.349\,mm$^2$, depending on the architecture.
Remaining steps include integrating the ROI finder with the neural network, retraining the models on updated datasets, improving robustness to noise, and quantifying the resulting physics impact.

\subsection{Smart pixels at a 10\,TeV muon collider: Machine learning algorithms for on-pixel rejection of beam-induced background}
\label{sec:talk039}
\contribauthors{
\textbf{Daniel Abadjiev}, Eliza Howard, Tsz Ngong You, Ryan Michaud, Benjamin Ryan Roberts, Benjamin Rosser, and Karri Folan Di Petrillo;
Doug Berry, Arghya Ranjan Das, Jennet Dickinson, Giuseppe Di~Guglielmo, Harshul Gupta, Farah Fahim, Abhijith Gandrakota, Lindsey Gray, James Hirschauer, David Jiang, Shiqi Kuang, Ron Lipton, Mira Littmann, Mia Liu, Nicholas Manganelli, Petar Maksimovic, Corrinne Mills, Mark S.~Neubauer, Aidan Nicholas, Benjamin Parpillon, Jannicke Pearkes, Adam Quinn, Danush Shekar, Ricardo Silvestre, Chinar Syal, Morris Swartz, Nhan Tran, Amit Ranjan Trivedi, Keith Ulmer, Mohammad Abrar Wadud, and Benjamin Weiss}

A 10\,TeV muon collider is a compelling option for the future of the energy frontier.
Muon colliders combine precision and energy reach in a single compact and power-efficient machine.
A muon collider would also deepen our understanding of the Higgs boson, electroweak symmetry breaking, and minimal dark matter models~\cite{TowardsMuC, themuoncollider}.
However, muon decays in the collider ring produce intense beam-induced background (BIB) that can drive detector occupancy to unmanageable levels and exceed the available readout bandwidth.
Current designs anticipate $\mathcal{O}(10^8)$ BIB particles per event, posing significant challenges for detector readout, reconstruction, and radiation hardness~\cite{MAIA:2025hzm}.
In the innermost layer of the vertex pixel tracking detector, the majority of hits are produced by $\mathcal{O}(10)\,\mathrm{MeV}$ electrons and positrons that propagate from the nozzles through the detector volume, with $\mathcal{O}(10^4)\,\mathrm{hits/cm}^2$ per bunch crossing expected just from BIB~\cite{MAIA:2025hzm}.

On-detector differentiation of BIB from signal would enable readout of the vertex detector.
Previous studies have demonstrated that pixel detector occupancy can be reduced by an order of magnitude by requiring hits to arrive in time with respect to particles produced in the collision, assuming 30\,ps timing resolution~\cite{MAIA:2025hzm}.
However, this timing resolution has not yet been demonstrated in pixel sensors that also meet the power and spatial resolution requirements, and maintaining such stable timing precision online would be challenging.
Precise timing also typically requires specialized sensors and electronics that are unlikely to match the cost of a smart-pixel approach.
A complementary selection based on cluster shape would relax the timing requirements and retain sensitivity to out-of-time signals, which a strict timing selection would discard.
Following the successful development of a prototype Smart Pixels ASIC for potential use at the HL-LHC~\cite{smartpixelprototype,Yoo:2023lxy,regression,testing}, we train analogous models to separate charge clusters of BIB from signal based on cluster geometry.

We study three classes of lightweight neural network architectures, each of which also takes the position of the cluster in the detector as input: dense neural networks that take the cluster size in $x$ and $y$, dense neural networks that take the projections of the cluster charge onto the $x$ and $y$ axes, and convolutional neural networks that take the full two-dimensional cluster.
We evaluate the feasibility of their implementation in hardware using hls4ml~\cite{Schulte:2025mai,fastml_hls4ml,hls4ml_cnn_1,hls4ml_cnn_2}, Vitis HLS~\cite{vitis}, and Siemens Catapult HLS~\cite{catapult} targeting a publicly available 32\,nm CMOS library~\cite{edk6731222} for preliminary area estimates.
Selected architectures achieve 88--90\% data reduction at 99\% signal efficiency, with a Siemens Catapult area score ranging from $0.140$ to $0.586\,\mathrm{mm}^2$.
Combining the machine learning model with a timing selection suggests that the timing resolution requirement could be relaxed by an order of magnitude relative to the assumed 30\,ps while maintaining feasible data rates.

The increased capabilities of intelligent sensors can allow future detector co-design studies to maximize physics output from a muon collider experiment.
Smart pixels at a muon collider could be extended to target a pixel sensing technology with feasible timing and spatial resolution and be expanded to more layers of the tracking detector.
In current simulations, single signal muons and single BIB particles are propagated through an individual sensor one at a time, which does not account for overlapping clusters.
A more realistic assessment of physics performance requires full-event simulation with overlaid BIB and with signal samples from benchmark physics processes, such as the Higgs boson and dark matter signatures discussed above, rather than single muons.
As the muon collider detector design develops over the next decade, on-chip machine learning will allow future detectors to operate in challenging environments and maximize their physics reach.

\subsection{A comparative study of neural network architectures for embedded on-chip inference for future MAPS pixel detectors}
\label{sec:talk100}
\contribauthors{\textbf{Marc D. Nichitiu}, Reng Zheng, Abraham Thomas Holtermann, Jelena Lalic, Ivan Amos Cali, \textbf{Pedro Vicente Leitao}, and Gian Michele Innocenti}

In monolithic active pixel sensor (MAPS) vertex detectors with continuous readout, every pixel above threshold is transmitted off-chip, whether the hit originates from a collision product or from machine background.
Such detectors are planned for the EIC and the ALICE upgrade at the LHC~\cite{Turrisi:2026fgt,Bouchhar:2026bil}, where the inner barrels are built from wafer-scale stitched sensors~\cite{VicenteLeitao:2023rch,VicenteLeitao:2025ese,Lalic:2025uae}.
Meeting the resulting bandwidth demand requires readout infrastructure that adds inactive material inside the detector acceptance, compromising tracking resolution.

An on-chip NN can compress the data stream directly at the source, analogous to smart-pixel and ECON-T approaches in hybrid pixel detectors and calorimeters~\cite{Yoo:2023lxy,Badea:2024zoq,Guglielmo:2021,Lalic:2026pixel}.
However, in MAPS architectures, power and area budgets are tightly constrained, with power densities limited to tens of mW/cm$^2$, because the readout circuitry and sensing volume share the same silicon substrate.

\begin{figure}[tb]
\centering
\includegraphics[width=\columnwidth]{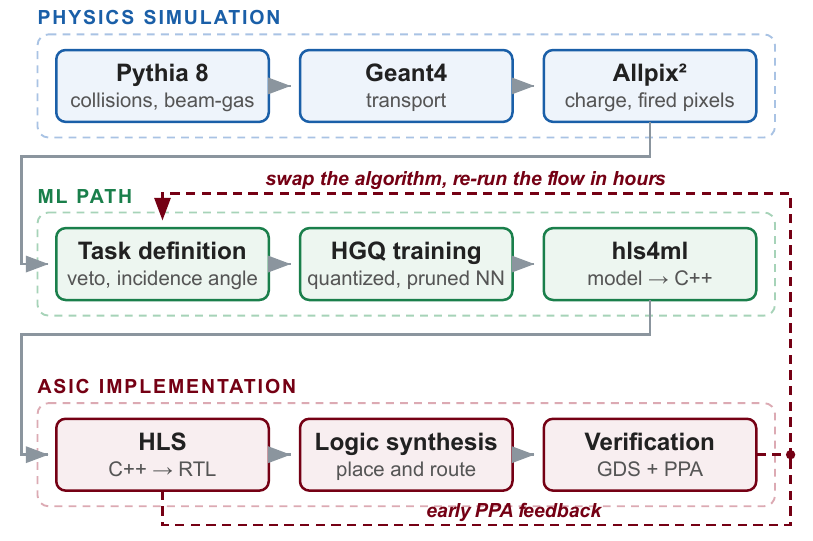}
\caption{\label{fig:talk100}End-to-end design flow: physical detector simulation, quantized neural network training, and automated ASIC implementation, closing the loop by feeding PPA constraints back into architectural choices.
Only the final back-end stage depends on the technology node.}
\end{figure}

To assess the feasibility of on-chip NNs, we present an automated, end-to-end design flow (Fig.~\ref{fig:talk100}) spanning from full-detector simulation to a placed-and-routed ASIC layout with evaluated power, performance, and area (PPA) metrics~\cite{Nichitiu:2026fastml,VicenteLeitao:2026fastml,VicenteLeitao:2026twepp}.
Collisions and beam-gas interactions are modeled using \textsc{Pythia}~8~\cite{Bierlich:2022pfr}, \textsc{Geant4}~\cite{agostinelli2003geant4}, and \textsc{Allpix}$^2$~\cite{Spannagel:2018usc} to generate realistic pixel hit patterns.
A compact NN trained with HGQ~\cite{hgq} determines weight bit widths and aggressively prunes inactive connections, improving PPA.
Finally, hls4ml~\cite{Duarte:2018ite} converts the network into an HLS description, which is synthesized and then placed and routed in a 28\,nm CMOS process; the entire pipeline can be rerun within hours.

When benchmarked on a generic vertex tracker where the innermost layer suffers from 99.8\% beam-gas background hits, a 54-parameter convolutional neural network retains 99\% of primary collision hits while rejecting 29\% of the beam-gas background based on cluster topology.
This yields a $6.4\times$ data compression factor at a cost of only 0.71\,mW and 0.0026\,mm$^2$.
Furthermore, when the pixel pitch is reduced from $25\,\mu\text{m}$ to $12.5\,\mu\text{m}$, the retrained network maintains an output data rate of 0.55--0.60\,Gb/s, even though the raw input hit rate more than doubles.
Thus, moving to finer spatial granularity incurs no bandwidth penalty.
Compared with traditional zero-suppression schemes, on-chip inference offers a compelling pathway for intelligent data reduction in next-generation vertexing.

The primary open challenges concern system scope and architectural integration.
Currently, these networks are trained on simulated hit patterns and assessed via local proxy metrics, whereas the ultimate figure of merit is full-detector tracking performance.
Fewer off-chip data links directly reduce cabling and mechanical support, thereby lowering inactive material in the tracking volume, yet active on-chip inference introduces additional power dissipation and cooling requirements.
These competing constraints form a global Pareto front that existing electronic design automation and detector simulation flows cannot yet co-optimize.

Over the coming decade, embedded machine learning is poised to become an integral building block of MAPS readout chains.
Beyond HEP, this edge-inference paradigm readily translates to other high-rate imaging domains, such as medical radiation imaging, cryo-electron microscopy, and synchrotron beamline detectors, where real-time data rates severely bottleneck readout pipelines.
Realizing this vision requires open, standardized benchmark datasets of sensor frames with clear figures of merit; unified co-design toolchains interfacing tracking performance with silicon process design kits; and hardware provisions for runtime-reconfigurable weights alongside an unbiased bypass path to ensure robust calibration over the detector's operational lifetime.

\subsection{Distributed machine learning for low-latency triggering and reconstruction in future collider experiments}
\label{sec:talk068}
\contribauthors{Andr{\'e} David, Jean-Baptiste Sauvan, Mehmet {\"O}zg{\"u}r Sahin, and \textbf{Paul Devouge}}

Modern collider experiments must identify rare physics processes in real time while handling enormous data rates from a very large number of detector channels.
Future accelerators such as the HL-LHC will bring a substantial increase in data volume compared with previous runs, together with a dramatic increase in event rates and pileup interactions.
To cope with these conditions, next-generation detectors are being equipped with more advanced readout electronics and heterogeneous computing architectures.
These upgrades enable ML solutions within the trigger itself.

A promising path forward is the development of distributed deep NN architectures that span multiple levels of the data processing chain.
To this end, we are developing DRIFTS (Distributed Reconstruction In FPGAs and ASICs for Triggering Systems), a framework for designing and deploying distributed networks with heterogeneous quantization.

\begin{figure}[tb]
    \includegraphics[width=\columnwidth]{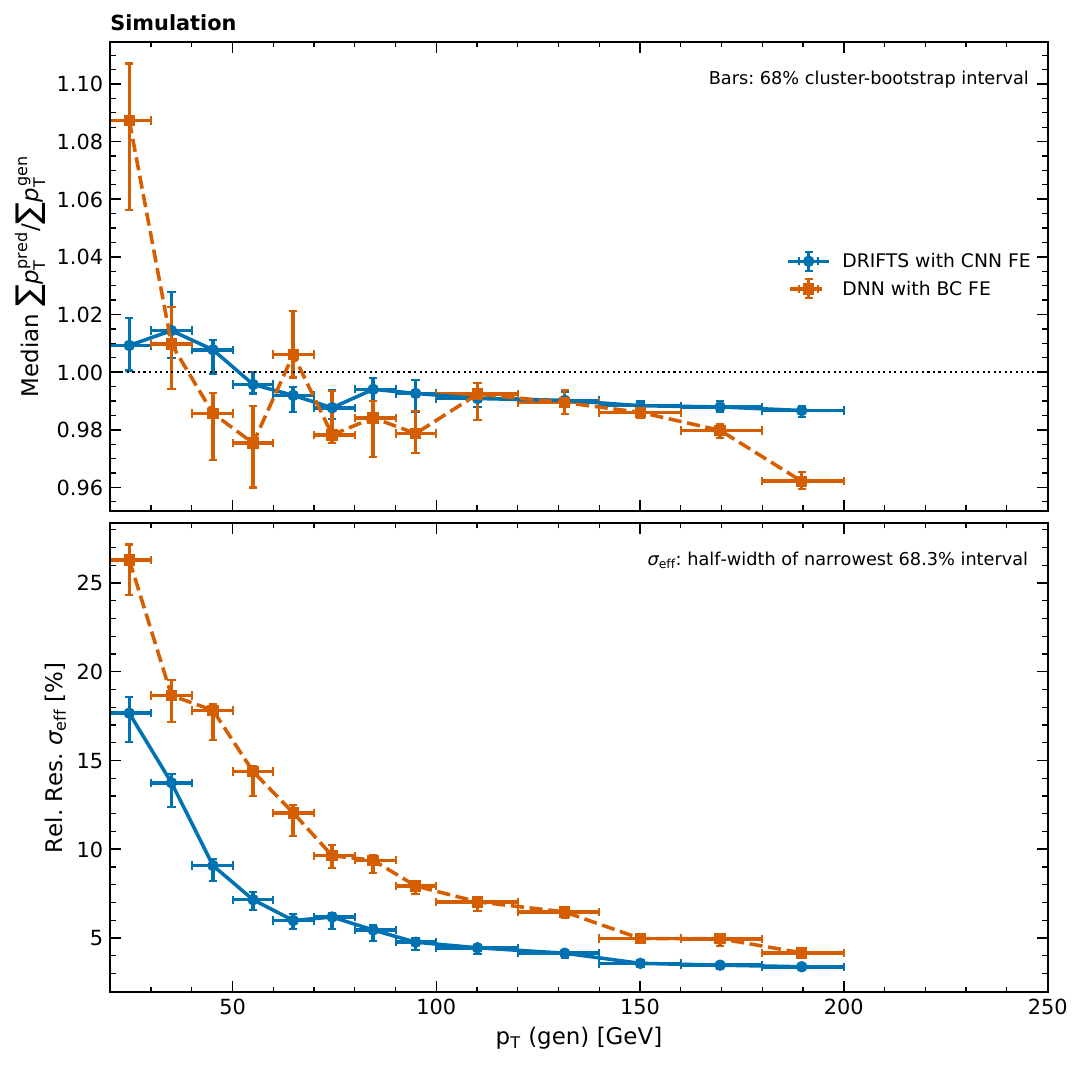}
    \caption{\label{fig:talk068}DRIFTS versus BC trigger chains in terms of linearity (top) and energy resolution (bottom).
    Both use the same back-end regression network.}
\end{figure}

A preliminary study is performed on the CMS High-Granularity Calorimeter (HGCAL)~\cite{CERN-LHCC-2017-023}, where data from the trigger cells (TCs)~\cite{shenoy:2023} are compressed in the front end before transmission to the back end.
Two of the front-end compression algorithms are compared: the Best Choice (BC) algorithm, which transmits only a selection of the highest-energy TCs, and a CNN encoder, which compresses the information from all TCs into a latent representation~\cite{Guglielmo:2021}.
Because the back end relies on traditional algorithms, the encoder output must first be decoded, which adds resource and latency costs.
This limitation disappears if the back end is itself an NN that takes the latent representation as input.
Our results (Fig.~\ref{fig:talk068}) show that the distributed NN from DRIFTS gives a clear improvement in energy regression over using BC inputs, both in terms of linearity and energy resolution.
In particular, the relative resolution improves from 26\% (BC) to 18\% (DRIFTS) in the lowest bin (20--30\,GeV), and from 4.2\% to 3.4\% in the 180--200\,GeV bin.
The decoder is retained but moved offline for monitoring and validation, where it does not compromise the trigger chain.

\subsection{Memristive tabular variational autoencoder for compression of analog data in high-energy physics}
\label{sec:talk002}
\contribauthors{\textbf{Tae Min Hong}, Aishwarya Natarajan, James Ignowski, John Moon, Luca Buonanno, Rajat Gupta, Stephen Roche, and Yuvaraj Elangovan}

We present an implementation of edge AI that compresses analog data on a custom-designed in-memory analog content-addressable memory (ACAM) device~\cite{Gupta:2026tea}.

The ACAM is a type of resistive random-access memory (RRAM) built from crossbar arrays.
In each cell, two memristors, which are reprogrammable resistors that can serve as nonvolatile memory, are combined with six transistors to compare the input value against two programmed thresholds.

\begin{figure}[tb]
\includegraphics[width=\columnwidth]{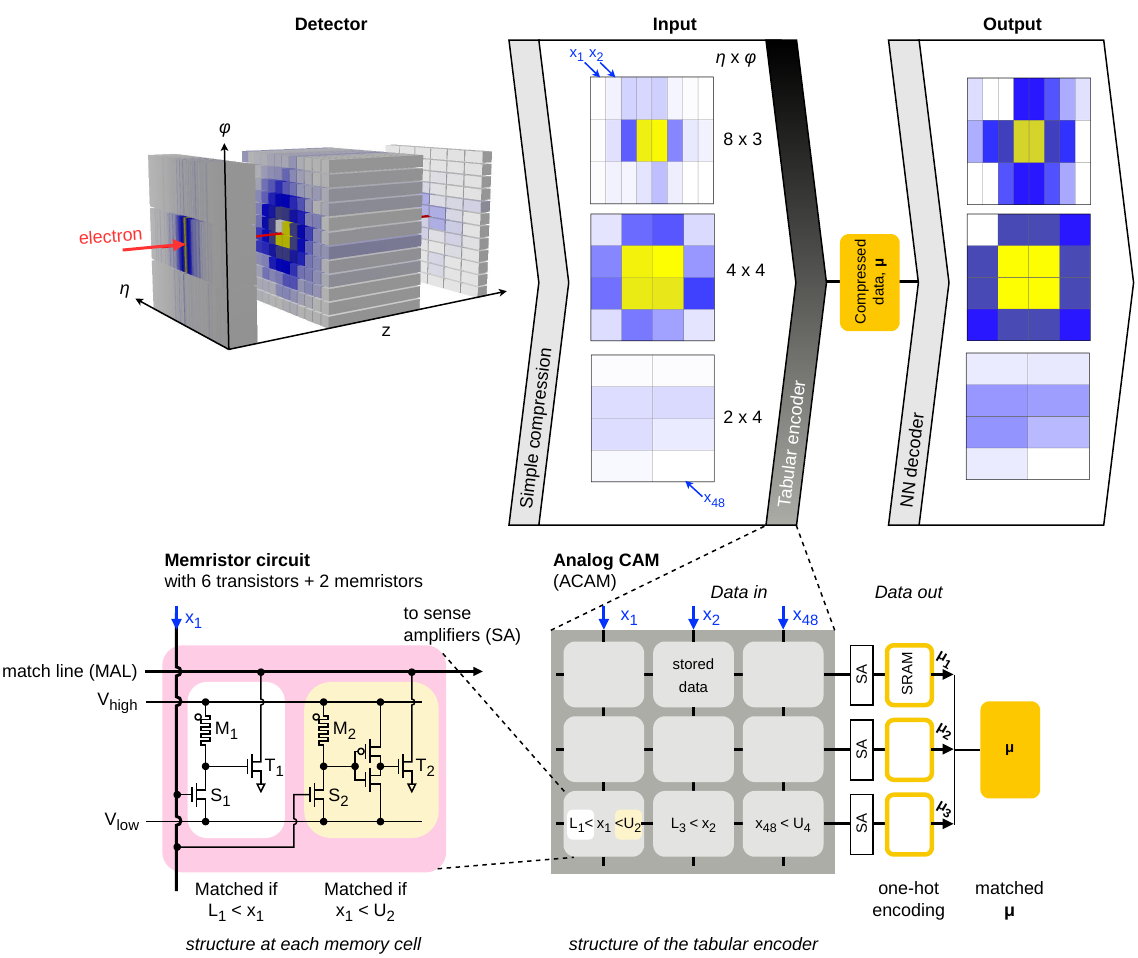}
\caption{\label{fig:talk002}Implementation of the encoding part of the tabular variational autoencoder on memristive circuits in an ACAM.}
\end{figure}

A variational autoencoder is trained on simulated energy deposits from high-energy electrons incident on a generic three-layer scintillator-based calorimeter.
Its encoder is then distilled into boosted decision trees, one regressor for each of the four latent-space variables, each with 200 trees of maximum depth four.
Every root-to-leaf path of a tree is a set of threshold conditions on the inputs, so the trees can be flattened into a table whose rows are paths and whose columns are input features, hence the name ``tabular'' autoencoder.
Each row is programmed into the ACAM, which evaluates all paths in parallel.
The distilled encoder, which uses 4-bit thresholds and 16-bit tree outputs, reproduces the latent variables of the original encoder with Pearson correlation coefficients of 0.93--0.99, and the reconstructed shower observables are nearly indistinguishable from those of the original autoencoder.
Figure~\ref{fig:talk002} shows the dataflow in the top row and the details of the ACAM and the 6-transistor 2-memristor (6T2M) circuit in the bottom row.

In real time, the ACAM compresses 48 continuously valued energies measured by the calorimeter sensors, without conventional analog-to-digital conversion, into the four-dimensional latent space, a compression factor of 12; the latent representation is then transmitted off-detector for decompression.
Simulations of the ACAM with the open-source Structural Simulation Toolkit give a latency of 24\,ns, a throughput of $330\times10^6$ compressions per second (i.e., 3\,ns between successive inputs), and an average energy consumption of 4.1\,nJ per compression.

This is one example of emerging IMC technologies that may be useful for future collider experiments, with possible use cases in streaming data acquisition, noise reduction, or a combination of both.

\subsection{SpikePID: Neuromorphic cluster counting in future drift chambers}
\label{sec:talk016}
\contribauthors{\textbf{Ho Fung Tsoi}, Kam Wai Lai, and Dylan Sheldon Rankin}

Drift chambers are central detectors in collider experiments that provide position tracking and momentum measurement for charged particles by measuring their ionization activities~\cite{Rolandi:2008ujz}.
The difference in ionization rate between particles of different masses at the same momentum allows particle identification (PID), which has traditionally been probed by measuring the ionization energy loss along the track ($dE/dx$)~\cite{allison1980a}.
As $dE/dx$ is limited by the long tail in the Landau-like distribution of the energy deposit, future collider designs have proposed the $dN/dx$ method, which counts the primary ionization clusters instead and is expected to deliver higher PID performance~\cite{Rolandi:2008ujz,4329616}.
However, $dN/dx$ requires digitizing the drift cell signals at the GHz level to resolve individual cluster peaks~\cite{IDEAStudyGroup:2025gbt}, and the data rate produced from the IDEA drift chamber proposed for FCC-ee is estimated to reach about 1\,TB/s when running at the $Z$ pole~\cite{FCC:2018evy}.
Running the cluster counting algorithm in the front-end electronics and sending only the reconstructed cluster counts off the detector would significantly reduce the required bandwidth.

We developed SpikePID~\cite{Tsoi:2026hgy} as a solution to this problem, in which SNNs~\cite{maass1997networks,gerstner2002spiking} are used to perform the cluster counting.
An SNN consists of spiking neurons that integrate their inputs and emit binary spikes only when a threshold is crossed; such event-based processing is naturally suited to counting and classifying peaks in waveform samples arriving sequentially in real time.
Demonstrated on a simulated waveform dataset~\cite{Tian:2024yfz}, a compact SNN outperforms both the classical derivative-based algorithm and an MLP baseline in kaon-pion separation.
When implemented as a streaming design in hls4ml~\cite{Schulte:2025mai,Duarte:2018ite,dillon2026spiking}, the SNN is estimated to use about ten times fewer logic resources on an FPGA than the MLP.

Looking forward, with the proof of concept demonstrated, SpikePID requires further validation on test beam data and integration into realistic readout environments.
A particular challenge is that the practical clock frequency of FPGAs at a few hundred MHz falls short of the GHz sampling rate at the drift chamber.
Possible solutions include processing multiple samples in parallel per clock cycle or running on dedicated ASICs at higher frequency.
Another prospect is implementing the SNN in analog neuromorphic circuits, performing the cluster counting directly on the front-end board and skipping the expensive digitization step entirely.
Such a route could become possible in the near future as mature SNN workflows are developed for FPGAs, ASICs, and analog neuromorphic hardware.

\section{Real-time ML across science}
\label{sec:realtime}
\sectionleads{Joey McClenaghan, Zepeng Li, and Maira Khan}

Machine learning is increasingly moving from offline scientific analysis into the real-time operation of scientific instruments.
Across particle and nuclear physics, fusion energy, accelerator science, quantum sensing and computing, and astrophysics, this transition is driven by the need to extract physically meaningful information from complex and often noisy measurements under stringent latency and computational constraints.
While the relevant timescales vary considerably across disciplines, two complementary directions emerge: real-time scientific observation through intelligent data selection, anomaly detection, and online reconstruction; and real-time intervention through state estimation, predictive modeling, and feedback control.
In both cases, ML offers opportunities to extend scientific capabilities beyond the reach of conventional computational approaches.

Over the next five to ten years, a central milestone will be the transition from proof-of-concept demonstrations to reliable integration of ML into operational scientific instruments.
Common challenges include preserving sensitivity to rare and unanticipated phenomena, bridging the gap between simulation and experiment, quantifying predictive uncertainty, adapting to evolving experimental conditions, and ensuring stability and reliability in closed-loop applications.
Cross-disciplinary collaboration offers an opportunity to develop shared methodologies for addressing these challenges, despite differences in physical systems and hardware requirements.
Ultimately, the success of real-time ML should be measured not only by computational performance, but also by its ability to expand scientific discovery, improve experimental sensitivity, and enable new regimes of operation.

\subsection{Next-generation data acquisition at the LHC: Representation learning and new paradigms of computing}
\label{sec:talk114}
\contribauthors{\textbf{Maciej Mikolaj Glowacki}}

The high collision rate and high-dimensional detector readout at the LHC impose stringent constraints on real-time data acquisition.
Trigger systems must reduce the event rate from 40\,MHz to a manageable output rate, making irreversible selection decisions using low-fidelity information under strict latency budgets.
Conventional strategies rely on prior assumptions about the physics signatures of interest, potentially limiting sensitivity to unanticipated phenomena.
An alternative is to formulate data acquisition as an information-compression problem, retaining compact representations that preserve information relevant to downstream physics tasks.

Representation learning provides a framework for this approach.
Supervised objectives optimize representations for specified physics tasks, whereas self-supervised and unsupervised objectives can extract structure from detector data without strong priors.
The challenge is to achieve substantial compression while preserving information relevant to diverse physics objectives.
Advances in heterogeneous computing increasingly enable deployment across front-end ASICs, back-end FPGAs, and, ultimately, GPUs, allowing progressively compressed representations to propagate through the acquisition pipeline.
An FPGA-based transformer encoder has demonstrated an inference latency of 185\,ns and approximately 70-fold compression, alongside zero-shot generalization.
Direct FPGA-to-GPU data streaming offers a complementary pathway toward high-throughput GPU processing of detector data.

Over the next 5--10 years, a central objective will be to establish whether learned representations improve physics sensitivity at fixed bandwidth and latency.
This requires systematic evaluation across diverse physics signatures and end-to-end co-design of learning objectives, quantization, hardware architectures, interconnects, and downstream physics tasks.
Evolving detector conditions and data distributions further necessitate robust methods for detecting distribution shifts, validating model updates, and maintaining reproducible performance.
Continual learning and robust machine-learning operations will therefore be essential to deploying learned representations reliably in experimental data acquisition.

\subsection{Evolution of real-time anomaly detection in the CMS trigger system: From Run~3 to Phase~2}
\label{sec:talk035}
\contribauthors{\textbf{Sabrina Giorgetti}}

The CMS experiment employs a two-level trigger system to select proton-proton collision events for offline analysis within processing and storage constraints~\cite{run3_detector_paper}.
The hardware-based L1 trigger reduces the bunch-crossing rate of 40\,MHz to an accept rate of approximately 100\,kHz, followed by further selection at the software-based High-Level Trigger (HLT).
Conventional trigger algorithms rely primarily on kinematic requirements targeting specific SM processes or BSM signatures.
During Run~3, CMS complemented these selections with the first deployment of unsupervised anomaly detection for real-time event selection at the LHC~\cite{CMS:2026cla}.
The autoencoder-based AXOL1TL and CICADA algorithms operate at L1 with inference latencies below 100\,ns.
Trained on samples dominated by typical collision events, they identify anomalous events through deviations from the learned background representation, providing sensitivity to signatures that may escape conventional selections without relying on predefined signal hypotheses.

\begin{figure}[tb]
    \centering
    \includegraphics[width=\columnwidth]{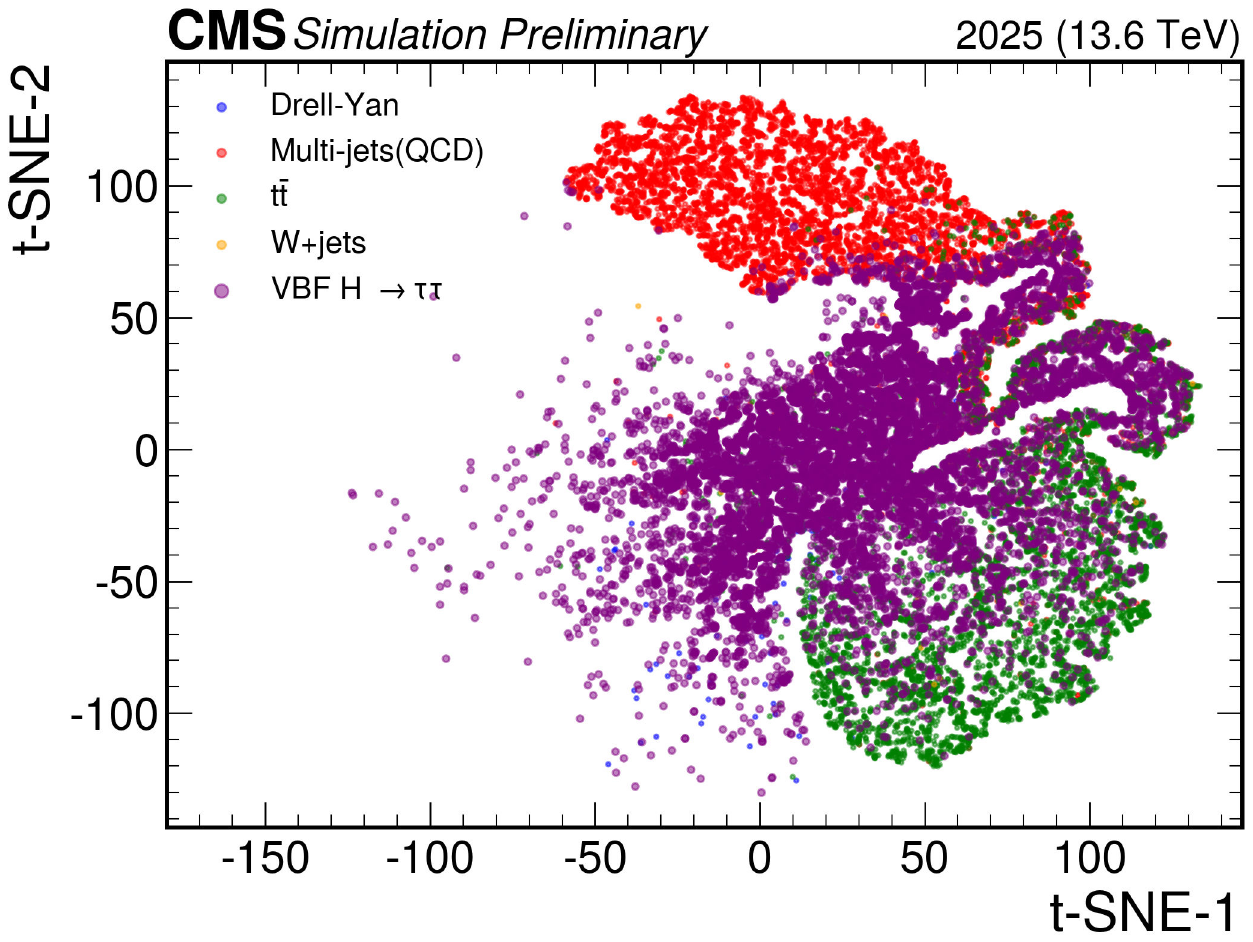}
    \caption{\label{fig:talk035}
        Two-dimensional t-SNE visualization of the learned latent space for simulated evaluation samples after the AXOL1TL selection.
        The dominant backgrounds, QCD multijet (red) and $\mathrm{t}\bar{\mathrm{t}}$ (green) events, populate different regions from the VBF $H\to\tau\tau$ signal (purple).
        The Drell--Yan and W+jets contributions are largely suppressed by the AXOL1TL selection~\cite{CMS-DP-2026-046}.}
\end{figure}

Building on this experience, a second anomaly-detection stage has been explored at the HLT to improve the purity of the AXOL1TL-selected stream and investigate transformer-based architectures~\cite{CMS-DP-2026-046}.
The study uses a Linformer model~\cite{Wang:2020linformer} to learn physics-informed event representations from reconstructed particle-flow candidates, with an anomaly score defined as the negative log-likelihood of a Gaussian mixture model fitted to the SM background embeddings.
Figure~\ref{fig:talk035} illustrates how the learned representation distinguishes a Higgs boson signal produced through vector boson fusion (VBF) and decaying to a \(\tau\) lepton pair from SM backgrounds through differences in their clustering structures in the latent space.

For Phase~2, the richer reconstruction available in the upgraded L1 trigger~\cite{Zabi:2020gjd} motivates the development of a transformer-based embedding model for the Correlator Layer-2 Trigger.
The goal is to encode the particle-level inputs into a common embedding that can be used for multiple downstream tasks, thereby reducing hardware redundancy.
Several lightweight neural network or boosted decision tree heads can be trained to perform tasks such as classification, regression, and anomaly detection across different components of the L1 trigger system, including the Global Trigger and the L1 Scouting system.
Studies are underway to explore this shared representation as a first step toward an L1 trigger foundation model.

\subsection{GELATO: A generic event-level anomalous trigger option for ATLAS}
\label{sec:talk011}
\contribauthors{\textbf{Sagar Addepalli}}

The ATLAS trigger system~\cite{TRIG-2022-01} reduces the 40\,MHz LHC bunch-crossing rate to about 100\,kHz with a hardware L1 stage, and then to about 2.5\,kHz with the software-based HLT.
Its selections rely on object energy thresholds or targeted event topologies.
As a result, unanticipated BSM signatures can be discarded before any analysis has access to them.
Unsupervised AD offers a model-agnostic complement, as CMS has demonstrated at L1 with AXOL1TL~\cite{Gandrakota:2025X5,CMS-DP-2024-059} and CICADA~\cite{CMS-DP-2024-121}.
GELATO is the first AD trigger based on a neural network to be commissioned in ATLAS, and it operates at both trigger levels.

At L1, GELATO runs on the Topological Processor~\cite{Aad:1602235}.
It uses 44 features ($p_\mathrm{T}$, $\eta$, $\phi$) from 15 L1 objects: six hadronic jets, four electromagnetic taus, four muons, and the missing transverse momentum.
The model is a variational autoencoder~\cite{kingma2022autoencodingvariationalbayes} with an adversarial discriminator, a VAE-GAN~\cite{DBLP:journals/corr/LarsenSW15}.
It is trained with quantization-aware training in QKeras~\cite{coelho2021qkeras} at L1 object precision, and it is converted to firmware with hls4ml~\cite{Schulte:2025mai} and Vitis HLS.
To meet the strict latency constraint of 25\,ns (one clock tick), only the encoder is evaluated, and the clipped KL divergence, $\Sigma_i \mu_i^2$, serves as the anomaly score~\cite{CMS-DP-2024-059,Govorkova:2021utb}.

Events accepted by GELATO L1 seed an HLT stage.
There, a floating-point autoencoder processes 47 features from 16 HLT objects (six jets, three electrons, three photons, three muons, and the missing transverse momentum), and inputs with zero $p_\mathrm{T}$ are masked in the reconstruction loss.
Both models are trained unsupervised on the 2024 Enhanced Bias dataset~\cite{ATL-DAQ-PUB-2016-002}.
The L1 training sample is reweighted to represent events that the 2024 L1 menu would reject.

\begin{figure}[tb]
    \includegraphics[width=\columnwidth]{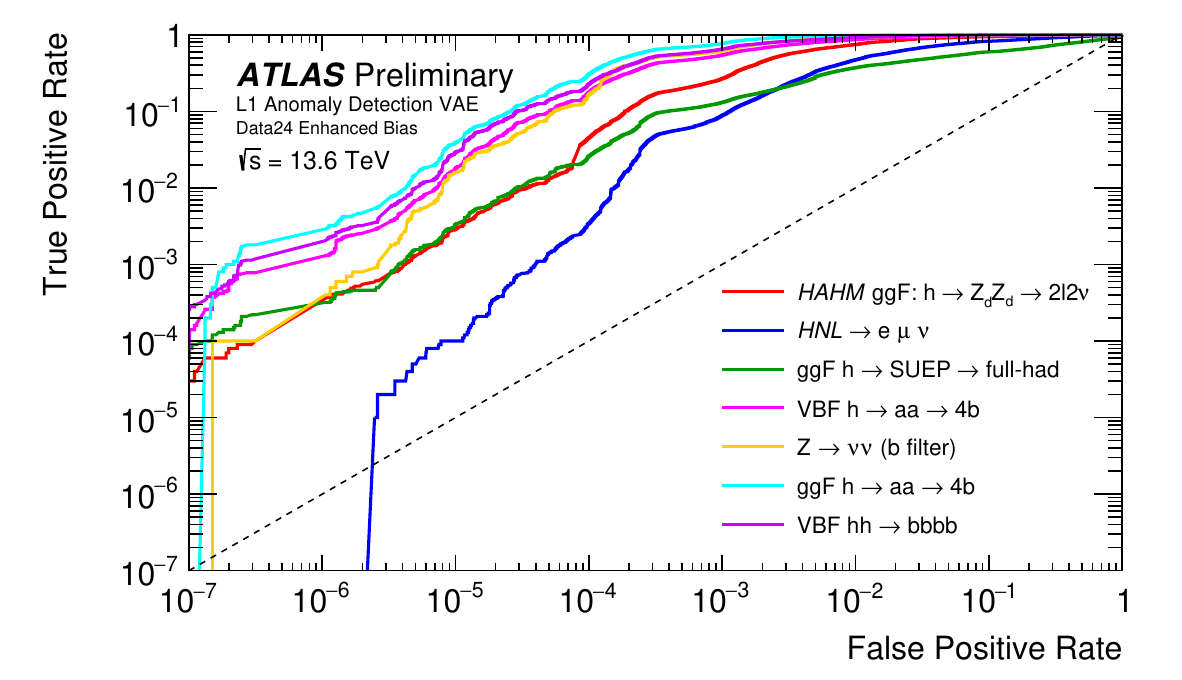}
    \includegraphics[width=\columnwidth]{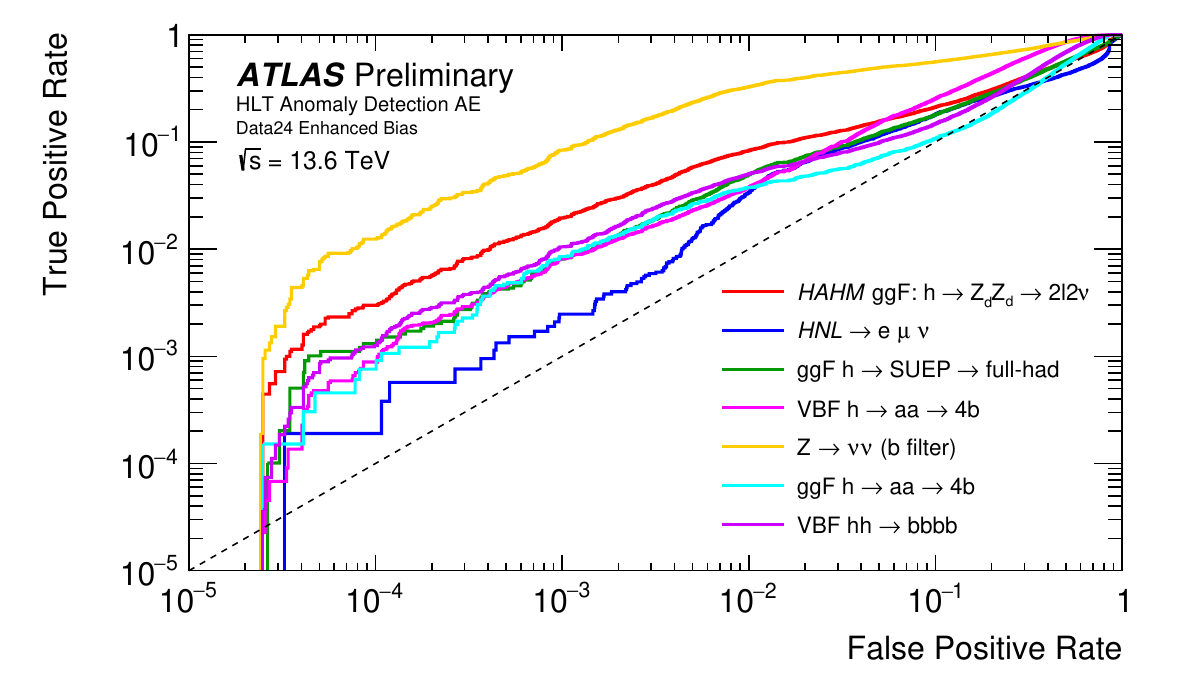}
    \caption{\label{fig:talk011}ROC curves for GELATO at L1 (top) and HLT (bottom), evaluated on 2024 Enhanced Bias data and simulated BSM benchmarks at $\sqrt{s}=13.6$\,TeV.
        Deployed operating points are 500\,Hz added L1 rate (FPR=$2.6\times 10^{-4}$) and 10\,Hz added HLT rate (FPR=$9.5\times10^{-3}$, for events accepted by GELATO L1 at 1\,kHz).
        Taken with permission from Ref.~\cite{ATLAS:CombinedTriggerPublicResults}.}
\end{figure}

At an added L1 rate of 500\,Hz, which corresponds to a false-positive rate of $2.6\times 10^{-4}$, the efficiency for simulated benchmark signals ranges from 3\% to 60\%.
These benchmarks include exotic Higgs decays to light pseudoscalars, soft unclustered energy patterns, and heavy neutral leptons.
The HLT stage adds 10\,Hz with 3--30\% efficiency, measured on events accepted by GELATO L1 at 1\,kHz (Fig.~\ref{fig:talk011})~\cite{ATLAS:CombinedTriggerPublicResults}.
After a staged commissioning in 2025, GELATO was enabled during proton-proton collisions at 13.6\,TeV in 2026, recording data corresponding to about 30\,fb$^{-1}$.
Its rates tracked luminosity as stably as those of standard single-muon and multijet triggers.
The $J/\psi$ and $Z$ resonances are visible in the selected data~\cite{ATLAS:CombinedTriggerPublicResults}.
Support triggers with loosened score thresholds are being used to characterize the trigger's high-dimensional efficiency, ahead of searches for new physics in this dataset.

\subsection{NomAD: Unsupervised machine learning for real-time anomaly detection in the ATLAS Level-1 trigger}
\label{sec:talk013}
\contribauthors{\textbf{Ben Carlson}, Isaiah Conway, Tae Min Hong, Shih-Chieh Hsu, Yue Xu, and Rajat Gupta}

The NomAD (nanosecond anomaly detection) algorithm uses a boosted decision tree to identify rare anomalies~\cite{Roche:2023int} in the ATLAS L1 trigger system.
The algorithm was implemented in the L1 Topological trigger system~\cite{Aad:1602235}, similar to the GELATO algorithm described in Sec.~\ref{sec:talk011}.

We trained the model by selecting events from the Enhanced Bias dataset~\cite{ATL-DAQ-PUB-2016-002} that contain at least two L1 muons with $p_\mathrm{T} > 3$\,GeV.
The L1 $p_\mathrm{T}$, $\eta$, and $\phi$ of the two muons were used as inputs to train a variational autoencoder whose encoder has four fully connected hidden layers with 64, 32, 16, and 8 nodes, mirrored in the decoder, and an eight-dimensional latent space.
As an auxiliary task that stabilizes training, the decoder also predicts the dimuon mass (assuming massless muons) and the $\Delta R$ and $\Delta \phi$ between the muons.

The anomaly score is the average of the eight latent standard deviations $\sigma$ predicted by the encoder.
To evaluate the model in the L1 Topological trigger firmware, we trained a boosted decision tree regression model to learn this anomaly score using the same muon kinematic inputs.
The BDT had 200 trees and a maximum depth of 20.
This model was then converted to firmware using the fwX package~\cite{Serhiayenka:2024han}.

\begin{figure}[tb]
    \includegraphics[width=\columnwidth]{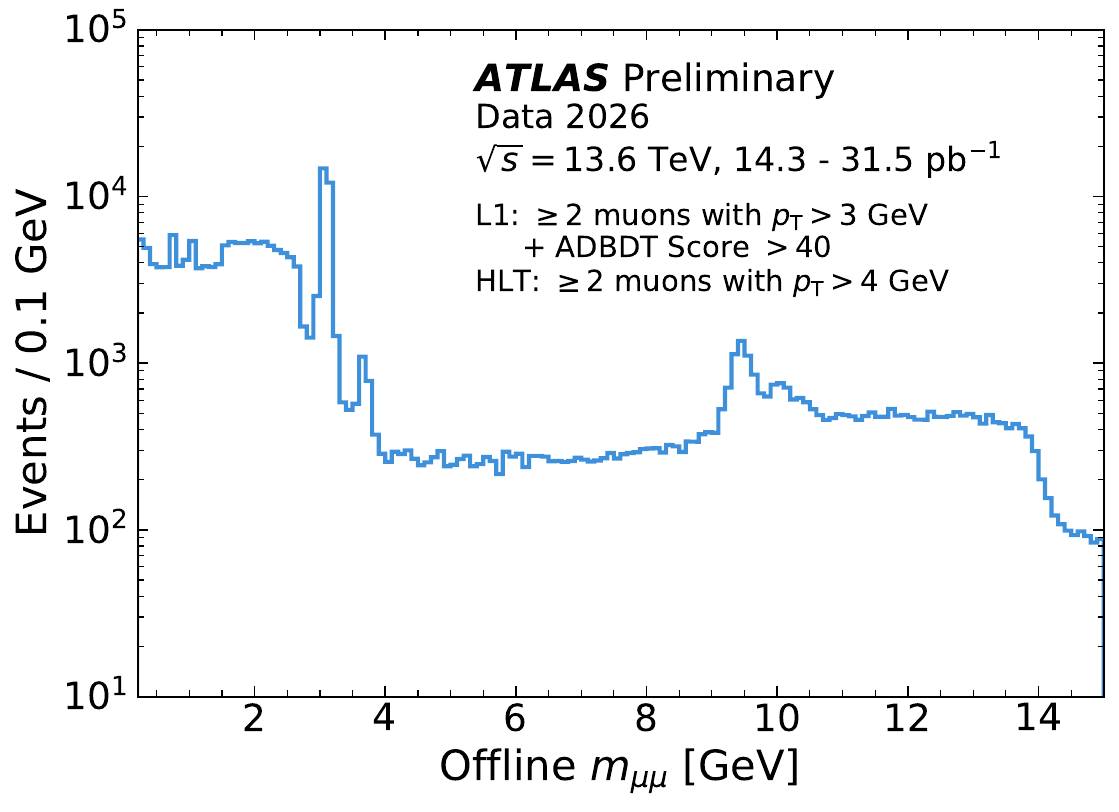}
    \caption{Offline dimuon mass distribution collected using the NomAD anomaly detection trigger.
        The trigger was prescaled and enabled at the end of fill.
        The distribution shows the $J/\psi$ and $\Upsilon$ resonances.
        Taken from Ref.~\cite{ATLAS:CombinedTriggerPublicResults}. \label{fig:talk013} }
\end{figure}

The algorithm was implemented in the ATLAS trigger menu with loose and tight thresholds of 25 and 40, respectively.
After a commissioning period that demonstrated understanding of the algorithm behavior, data were collected with a trigger that was enabled with a prescale at the end of each fill, with a total rate of several kHz, during the 2026 data-taking period.
Figure~\ref{fig:talk013} shows the distribution of the offline dimuon mass, where the $J/\psi$ and $\Upsilon$ resonances decaying to muons can be observed~\cite{ATLAS:CombinedTriggerPublicResults}.
We further measured the signal-to-background ratio using the $J/\psi$ as a function of the anomaly detection score, and found that the ratio increased with increasing score.
This test indicates that the model is more likely to identify resonant signal events like the $J/\psi$ than background events.

\subsection{Real-time plasma state estimation via FPGA-accelerated quantized recurrent probabilistic neural networks}
\label{sec:talk022}
\contribauthors{\textbf{Daniel Gaytan-Villarreal}, Aiken Xie, Tu Pham, Rohit Sonker, Chiara Amendola, Matteo Cremonesi, Cong Hao, and Jeff Schneider}

Model-predictive control of tokamak plasmas needs a dynamics model that can be evaluated many times per control cycle with deterministic latency, which a learned surrogate running on a general-purpose processor cannot provide.
We deploy a recurrent probabilistic neural network (RPNN)~\cite{char2024fullshot}, a model based on a gated recurrent unit (GRU), that predicts the next 27-dimensional plasma state and its uncertainty from the current state and 13 actuator commands, on an FPGA.
The model is trained on 19{,}648 DIII-D discharges with a chronological split, so all accuracy figures measure generalization forward in time.

\begin{figure}[htb]
    \includegraphics[width=\columnwidth]{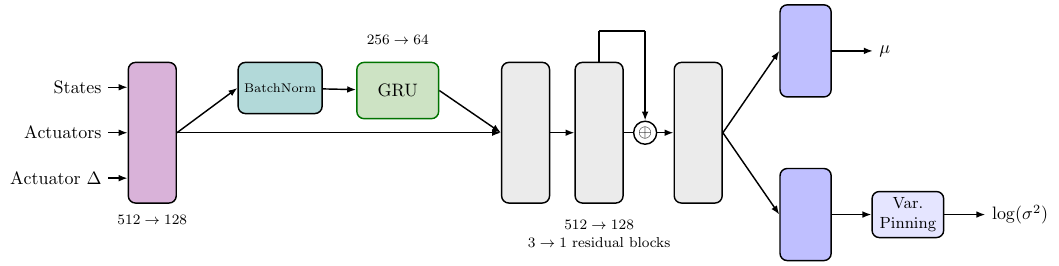}
    \caption{\label{fig:talk022-arch}Deployed RPNN architecture.
        Normalized state and actuator inputs are encoded, passed through BatchNorm and a 64-unit GRU whose hidden state is explicit kernel I/O, concatenated with the encoder output, and decoded by a residual MLP into mean and log-variance heads.
        Width reductions relative to the full-size model are noted below each block.}
\end{figure}

An architecture ablation (Fig.~\ref{fig:talk022-arch}) removes $94.9\%$ of the parameters for $+1.9\%$ in mean squared error (MSE) and $-2.7\%$ explained variance on the held-out split, and 16-bit quantization-aware training in QKeras~\cite{coelho2021qkeras} adds $+2.8\%$ and $-4.8\%$.
Synthesis with hls4ml~\cite{Duarte:2018ite} through the full Vitis/Vivado flow gives a loadable Alveo~U50 binary that uses $65\%$ of the DSPs, with an estimated latency of $2.64\,\mu$s per evaluation and a $1.17\,\mu$s initiation interval, roughly $240$ to $410\times$ faster than a CPU or a dedicated A100 at batch size one.
Bit-accurate simulation on the full test split reproduces the trained model's accuracy.
One lesson applies to any recurrent model on FPGA: streaming GRU implementations reset the hidden state between single-timestep calls, which destroys accuracy while leaving every resource and latency figure plausible; we carry the state as explicit kernel I/O instead.
We also find that the small one-step cost of compression grows under closed-loop rollout, a caveat that single-step metrics cannot reveal.

\subsection{Surrogate models for real-time thermal runaway prediction in HTS magnets}
\label{sec:talk053}
\contribauthors{\textbf{Maira Khan}, Abhijith Gandrakota, Jennifer Ngadiuba, Nhan Tran, Rose Powers, Steven Krave, Stoyan Stoynev, and Vittorio Marinozzi}

High-temperature superconducting (HTS) magnets manufactured from rare-earth barium copper oxide (REBCO) coated conductors are an enabling technology for compact fusion devices~\cite{Hartwig2024} and a future muon collider~\cite{TowardsMuC}.
A key barrier to this technology is the existence and propagation of a quench, in which a superconducting magnet suddenly enters the resistive state~\cite{TowardsMuC}.
In low-temperature superconductors, a quench is approximately adiabatic: the normal zone heats on a timescale much shorter than that of heat removal, and protection is therefore limited to detection followed by extraction of the stored energy.
HTS conductors depart markedly from this regime.
Their large heat capacity and temperature margin cause local hot spots to evolve over $\mathcal{O}(100)$\,ms, during which cooling and current sharing remain effective, and the conductor may operate in a stable dissipative state before the onset of irreversible thermal runaway~\cite{Wilson1983,Marchevsky2024}.

Although voltage-based detection may consequently be insufficient for HTS conductors~\cite{Marchevsky2022}, slower quench dynamics afford a window for active intervention, and quench protection may be formulated as a control problem: maintain the operating point at a safe distance from the runaway boundary, for instance, through real-time modulation of the current distribution among cable components~\cite{Marchevsky2024b}.
Determining this boundary requires an iterative solution of nonlinear heat-balance equations and field equations, which are incompatible with control-loop latencies.
We therefore develop machine-learning surrogates trained on a validated thermal-runaway model.
A \emph{solver-replacement} surrogate learns the runaway current $I^\ast$ as a function of distilled parameters, while an \emph{end-to-end} recurrent surrogate estimates the stability margin directly from measured voltage, current, temperature, and electromagnetic signals.

Beyond accelerating inference, the surrogate is a prerequisite for learning-based control.
Reinforcement-learning (RL) policies require extensive interaction near the runaway boundary, a region that is hazardous to probe experimentally and costly to resolve with the reference solver.
A fast, adaptive surrogate makes the most demanding regions of parameter space (reduced cooling, degraded critical current, elevated operating temperature) accessible for training policies that act through online current modulation, paralleling the tokamak control application in Sec.~\ref{sec:talk022}.
Such a surrogate also complements machine-learning detection of quench precursors~\cite{Khan2025,Wu2025} and graph-based surrogates of current redistribution~\cite{Menon2026}, which indicate that a resistive zone is developing, by quantifying \emph{how far} the conductor is from irreversible runaway.
Because the relevant thermal dynamics evolve over $\mathcal{O}(100)$\,ms, the latency budget does not require FPGA implementation: the surrogates can run offline or online on GPUs, with sensor data streamed directly into GPU memory by software-defined acquisition frameworks such as NVIDIA DAQIRI~\cite{DAQIRI}.
A GPU-based control path accommodates larger models and supports online retraining as the magnet ages.

The main open challenges are (i)~calibrated uncertainty near the sharp runaway boundary, where surrogate errors concentrate~\cite{Angelopoulos2021}, combined with boundary-focused sampling~\cite{Bryan2005}; (ii)~the gap between simulation and experiment, since runaway events are rare and destructive, which calls for multi-fidelity correction~\cite{Kennedy2000} and calibration on sample and coil tests; and (iii)~the drift of conductor properties with thermal cycling and aging, together with the extension to full windings of many coupled turns.

Within three years, we anticipate validated surrogates that report calibrated uncertainty and execute on FPGA or GPU hardware within the protection latency budget; within five years, closed-loop current modulation by surrogate-trained policies on instrumented tape stacks and test coils; and within ten years, margin-aware machine-learning control integrated into the design of fusion and muon-collider HTS magnets.

\subsection{Quantum computing: An outlook for platforms and applications}
\label{sec:talk119}
\contribauthors{\textbf{Frederic T. Chong}}

Quantum hardware has made significant advances in the last few years, but finding compelling applications with practical quantum advantage has been challenging.
We argue that real applications will be a hybrid combination of quantum and classical computation, and that the quantum and classical algorithms for these computations need to be co-designed with each other.
As an example, we explore the novel application space of finding biomarkers in multimodal cancer data, where even the classical algorithms are still under development.
We propose that quantum-classical algorithmic co-design can be applied from the beginning of application development, resulting in quantum-inspired and quantum-compatible classical algorithms that are already showing promising results.

Biomarkers are biological indicators that can be used to detect the presence or progression of a disease, such as cancer.
However, identifying these biomarkers in large, complex datasets is a daunting task that requires sophisticated computational techniques.
Because the classical algorithms are still immature, quantum-classical co-design has an opportunity to make a significant impact.

Analyzing multimodal cancer data presents two significant computational challenges.
One major difficulty lies in accurately modeling the exponentially many ways in which the features may interact within or between biologically related data modes.
Additionally, compared with domains like natural language processing, cancer data are relatively scarce: while each patient data point may be extremely high-dimensional, spanning gigapixel images and thousands of genomic features, the overall number of patients is typically much smaller than the number of features due to the expense and time required for data collection, making it challenging for machine learning models to robustly analyze the data without overfitting.
This is an interesting scenario in which the focus is on increased solution quality rather than a quantum speed advantage, although the two are not entirely independent, since classical computers can simulate small quantum algorithms with an exponential speed penalty.
Our work has found that classical optimizers begin to struggle when examining 100--200 potential biomarkers.
Furthermore, we find that quantum optimization algorithms can be used to reduce problem sizes before handing them to classical solvers, consequently improving biomarker selection.

\subsection{Sparse streaming neural decoders for real-time quantum error correction}
\label{sec:talk040}
\contribauthors{Andi Gu, \textbf{Chenyang (Eric) Jin}, and Susanne F. Yelin}

Fault-tolerant quantum computation requires classical decoders to keep pace with syndrome extraction and return decisions with low latency for feedback.
Fast union-find decoders trail matching in accuracy~\cite{Liyanage:2024mbb}, requiring larger codes and thus more physical qubits.
We co-designed Rapids, a sparse streaming neural decoder, and its FPGA implementation~\cite{Jin:2026ykm,Jin:2026fastml}.
Its $L$-block convolutional trunk computes features for round $t$ from rounds $t-L$ through $t+L$, supporting fixed-length training and pipelining across rounds.
Only a small GRU retains recurrent state, accumulating pooled features to predict the cumulative logical flip.
Added depth increases latency and hardware cost without reducing throughput.

Each block processes one stabilizer site per clock using DSP-based depthwise convolutions and synthesis-fixed 4-bit Monarch shift-and-add mixing~\cite{Sun:2025orx}.
Quantization-aware training preserves accuracy with 8-bit convolution weights and activations.
On a single AMD Versal VP1802, the 17-block distance-19 surface-code decoder uses 77.5\% of the DSP slices and processes rounds in 400 cycles ($0.944\,\mu$s), with $20.36\,\mu$s decision latency.
Circuit-level memory experiments under SI1000 noise at $p=0.15\%$ show nearly $10\times$ fewer logical errors than standard matching and $240\times$ fewer than Helios-style union-find.
Error rates remain stable over 15{,}000 rounds at $p=0.25\%$.
Scaling to two FPGAs reduces round time and latency to $0.490\,\mu$s and $12.98\,\mu$s, respectively.
The same architecture extends to the $[\![144,12,12]\!]$ bivariate-bicycle code~\cite{Bravyi:2023qpn}, achieving $0.33\,\mu$s per round and $16\times$ fewer logical errors than real-time Relay-BP-1~\cite{Maurer:2025tbw} at $p=0.1\%$.
Timings are post-route estimates.

Extending neural decoding from memory experiments to fault-tolerant computation requires tracking changing geometries and feed-forward during lattice surgery, transversal gates, and magic-state injection without layout-specific retraining.
Reaching and certifying error rates of $10^{-9}$ per round and below, and ensuring stability over millions of rounds, remain challenging.
Scarce device data, rare failures, and noise drift require simulation pretraining and limited-shot adaptation, leaving a simulation-to-hardware gap.
Beyond roughly $d=21$ at $1\,\mu$s cycles, fully pipelined decoding requires multiple FPGAs or ASICs, with control electronics included in latency measurements.
Syndrome transport---over 200 detection bits per microsecond per $d=15$ patch---and nonlocal quantum-LDPC checks further constrain scaling.

Model--hardware co-design will make neural decoders central to control, combining device-specific training for leakage, crosstalk, and correlated errors with drift adaptation and soft measurements.
Confidence estimates can guide post-selection and logical-level mitigation in early fault-tolerant systems.
Our architecture combines quantization-aware training, fixed-weight logic, a feedforward trunk with depth-independent throughput, and programmable recurrence.
Jointly configuring noise models, mitigation signals, precision, and hardware budgets enables retraining and circuit regeneration rather than redesign.
Ultimately, cryogenic decoders beside qubit controllers must feed results into subsequent control pulses within milliwatts per logical qubit.
Shared circuit, noise, and timing benchmarks will make choosing among neural, matching, and message-passing decoders an engineering decision.

\subsection{Real-time detection of charge jumps in superconducting qubits with a convolutional neural network}
\label{sec:talk019}
\contribauthors{\textbf{Daniel Gaytan-Villarreal}, Peter Eduard Meiring, Daniel Baxter, Daniel Bowring, Grace Bratrud, Matteo Cremonesi, Giuseppe Di Guglielmo, Grace Wagner, and Bowen Xiao}

\begin{figure}[htb]
    \includegraphics[width=\columnwidth]{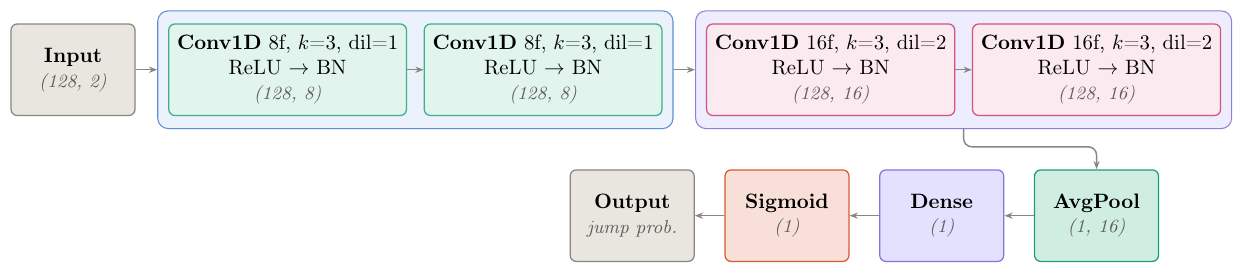}
    \caption{\label{fig:talk019}Deployed DCCNN architecture.
        Two causal convolution blocks (8 filters at dilation 1, then 16 filters at dilation 2, kernel size 3, each followed by ReLU and BatchNorm) feed an average-pooling layer, a dense layer, and a sigmoid output giving the charge-jump probability for a scan.}
\end{figure}

Ionizing radiation induces discontinuous jumps in the environmental charge of superconducting qubits, producing correlated errors that threaten fault-tolerant quantum computing while also offering a signature for quantum sensing.
Existing detection methods run offline, with latency incompatible with in-the-loop qubit control.
We present an online charge-jump detector~\cite{GaytanVillarreal:2026fastml} based on a dilated causal convolutional neural network (DCCNN, Fig.~\ref{fig:talk019}) with only 1{,}649 parameters, designed for deployment inside the Quantum Instrumentation Control Kit (QICK)~\cite{stefanazzi2022qick,DiGuglielmo:2025zod}.
The network is trained and evaluated on 100{,}000 synthetic Ramsey tomography scans generated from qubit templates measured at the NEXUS underground facility at Fermilab~\cite{Bratrud:2024qnk}.

Quantization-aware training in QKeras~\cite{coelho2021qkeras} to \texttt{ap\_fixed<16,6>} precision, followed by translation with hls4ml~\cite{Duarte:2018ite}, yields an IP block integrated into the QICK firmware on a Zynq UltraScale+ RFSoC ZCU216.
The design closes timing with a per-inference latency of $32.0\,\mu$s at the 100\,MHz processing clock, orders of magnitude faster than the millisecond-scale scan cadence, and fits alongside the baseline QICK firmware with BRAM as the binding resource at 88\% utilization.
The compiled firmware reproduces the software model's detection efficiency to within 0.002.
Evaluated with the methodology of the established offline $\chi^2$ algorithm, the DCCNN reaches a mean per-qubit efficiency of $0.843 \pm 0.022$ against $0.868 \pm 0.007$ for $\chi^2$ at matched false-positive rate, and a single model serves all five qubit configurations with no per-qubit tuning.
This moves charge-jump detection from a post-hoc diagnostic to a control-loop primitive; validation on live qubit hardware is the next step.

\subsection{Fast machine learning in neutrino experiments}
\label{sec:talk116}
\contribauthors{\textbf{Zepeng Li}}

Neutrino experiments share the challenge of extracting rare physics signals from overwhelming backgrounds, yet their requirements for fast ML span an exceptionally wide range.
LEGEND aims to lower energy thresholds while rejecting noise and crosstalk waveforms in real time~\cite{Leon2025}.
KamLAND2-Zen requires rapid photomultiplier hit extraction followed by online energy and vertex reconstruction~\cite{Migala2024}.
For nEXO, a proposed barium-tagging trigger must identify candidate events and reconstruct their positions with millimeter-scale precision within milliseconds to guide subsequent tagging operations~\cite{Medina2026}.
The Deep Underground Neutrino Experiment (DUNE) faces a different challenge: processing the large data volumes associated with liquid-argon time-projection chambers (LArTPCs) while promptly identifying and reconstructing supernova neutrino interactions~\cite{DUNE2025}.
Different detector technologies impose distinct constraints on thresholds, accuracy, throughput, and latency, precluding a universal implementation.

Meeting this diversity of requirements calls for both effective use of developments from the broader Fast ML community and the creation of new, experiment-specific tools.
Frameworks such as hls4ml~\cite{Schulte:2025mai}, FINN~\cite{Umuroglu2017}, nn2FPGA~\cite{Soldavini2025}, and SODA~\cite{Minutoli2020} offer complementary routes from trained machine-learning models to efficient FPGA or ASIC implementations.
They support quantization, hardware optimization, and design exploration, but deployment requires more than model conversion.
Waveform preprocessing, feature extraction, data movement, timing synchronization, resource allocation, and integration with acquisition and trigger logic must all be designed around the detector.
New models and architectures may be necessary to preserve physics performance within hardware limits.

A machine-learning self-trigger for the COHERENT cryogenic CsI (CryoCsI) detector illustrates this approach.
Unlike accelerator-timed measurements, a core-collapse supernova burst arrives without an external trigger, demanding continuous identification of low-energy coherent elastic neutrino--nucleus scattering (CE$\nu$NS) candidates against backgrounds~\cite{Akimov2017,Barbeau2024}.
We developed an RFSoC4x2 prototype combining four 614\,MS/s analog-to-digital converter (ADC) channels, custom waveform summing and downsampling to 125 samples, and an hls4ml-based boosted decision tree implemented directly in programmable logic~\cite{CryoCsIRepository}.
The trigger achieves sub-100\,ns latency, approximately 80\% signal efficiency, and greater than 90\% background rejection.
Its FPGA ROC AUC is 0.9405, compared with 0.9406 for the floating-point reference.
Injected-pulse bench tests validate the ADC-to-trigger chain and the combination of established tools with custom firmware.

\subsection{Capturing neutrinos and new physics at ProtoDUNE with a machine-learning-based trigger algorithm}
\label{sec:talk076}
\contribauthors{\textbf{Ciaran Hasnip}}

DUNE will deploy massive LArTPC detectors to measure the properties of neutrinos with unprecedented precision~\cite{DUNE_FDTDR2}.
Two full-scale prototypes of the DUNE detectors operate at CERN: ProtoDUNE horizontal drift (HD) and ProtoDUNE vertical drift (VD).
The ProtoDUNE detectors have the potential to detect neutrinos and long-lived BSM particles from one of the CERN targets that is exposed to the 400\,GeV Super Proton Synchrotron (SPS) beam~\cite{coloma2024new}.

LArTPC detectors produce large volumes of data at a high rate that cannot all be stored.
The trigger and data acquisition (DAQ) system therefore runs algorithms that determine what data to send to storage.
The possible sensitivity of any future neutrino or BSM physics program at the ProtoDUNE detectors will be limited by the ability of the trigger and DAQ system to capture interesting signals while rejecting the vast majority of cosmic-ray background events.
This is particularly challenging because these detectors are at the Earth's surface, where the cosmic-ray flux is greatest.

A new exclusive online self-triggering algorithm has been developed for the DUNE DAQ system~\cite{Hasnip:2026fastml} that uses an XGBoost gradient-boosted decision tree model to select data with neutrino-like properties and reject cosmic-ray background~\cite{Chen_2016}.
The trigger algorithm builds coarse two-dimensional images of activity in the detector and evaluates them with XGBoost models in real time.
Separate XGBoost models were trained for ProtoDUNE-HD and ProtoDUNE-VD to classify images as either neutrino-like or cosmic-like using simulated data.
Approximately 50\,000 neutrino and 900\,000 cosmic-ray training samples were simulated for each ProtoDUNE detector.
Each pixel in the $10\times10$ images is a feature in the XGBoost model.
The total charge deposited across the image is an additional feature.
The trained models are exported as C++ code that is compiled directly into the DUNE DAQ software.
This allows for sub-microsecond inference using CPU resources, meeting the strict low-latency requirements for trigger algorithms at ProtoDUNE.

\begin{figure}
    \centering
    \includegraphics[width=0.99\linewidth]{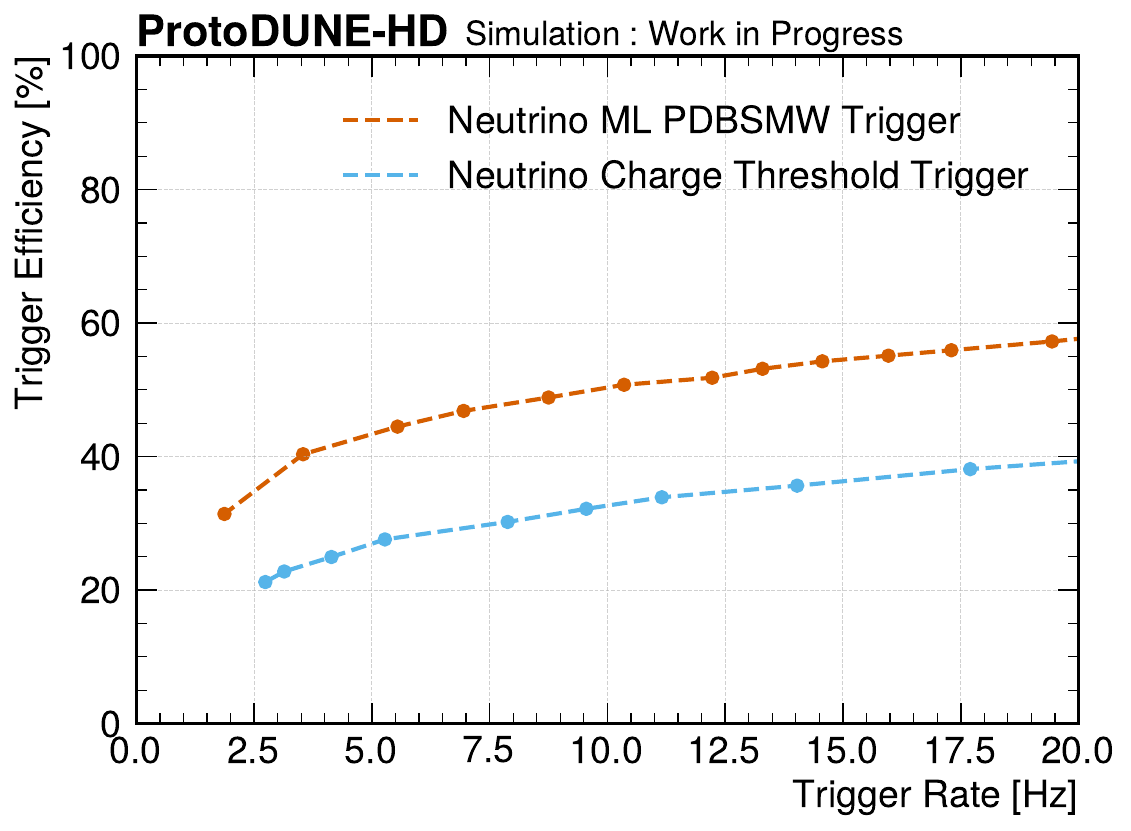}
    \caption{Performance of the ML-driven trigger algorithm relative to the existing charge threshold trigger algorithm in ProtoDUNE-HD.
        The orange line labeled as ``PDBSMW Trigger'' is the ML-driven trigger, while the blue ``Charge Threshold Trigger'' line is the algorithm previously used in ProtoDUNE neutrino searches.
        Performance is determined by the proportion of neutrinos selected by the trigger (``Trigger Efficiency'') for a given trigger rate.
        Results are produced from full ProtoDUNE-HD detector simulation.}
    \label{fig:talk076}
\end{figure}

Figure~\ref{fig:talk076} demonstrates, using full ProtoDUNE-HD detector simulations, that the ML-driven trigger algorithm significantly improves the neutrino trigger efficiency relative to the previously used charge threshold trigger.
However, it should be noted that the charge threshold trigger is not fully optimized for rare physics searches.

This trigger algorithm has been fully integrated into the DUNE DAQ software and deployed in real data-taking runs at ProtoDUNE-VD.
The trigger successfully operated at a stable 1--2\,Hz trigger rate for runs lasting several hours at a time.

To conclude, a new ML-driven trigger algorithm has been developed to enable a future neutrino and BSM physics program at the ProtoDUNE detectors.
Simulations show that this trigger algorithm improves physics performance, and real deployment at ProtoDUNE-VD demonstrates that this trigger algorithm can successfully operate under real-world detector conditions.
Future work should explore the deployment of more sophisticated ML models that better exploit the imaging capabilities of LArTPCs, such as CNNs.

\subsection{Toward FPGA-deployed anomaly detection for real-time neutrino data selection in LArTPCs}
\label{sec:talk017}
\contribauthors{\textbf{Seokju Chung} and Georgia Karagiorgi}

LArTPCs image ionization tracks using finely segmented planar sensor arrays.
A single far-detector module of DUNE reads out about 384\,000 sensor wires sampled at 2\,MHz~\cite{DUNE:2020txw}, producing raw data at the TB/s scale, far more than can be stored during its continuous, multi-year operation.
To search for rare off-beam signals, such as neutrinos from supernova bursts, nucleon decay, and other BSM interactions, data must be processed and down-selected online, often without a precise signal model~\cite{DUNE:2020lwj}.

\begin{figure}[tb]
    \centering
    \includegraphics[width=\columnwidth]{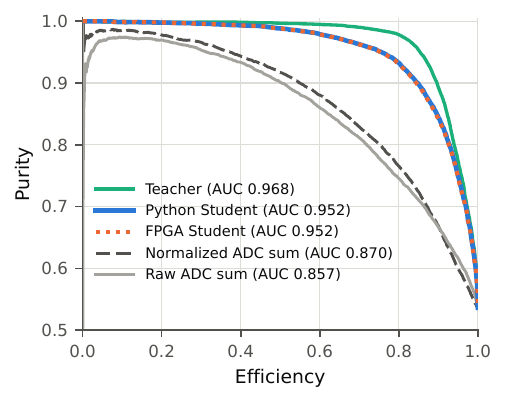}
    \caption{Purity versus efficiency for selecting simulated $\nu_e$ charged-current interactions against real MicroBooNE cosmic-ray data.
        The FPGA-deployed 897-parameter Student (dotted) overlaps its floating-point counterpart (solid blue) and outperforms thresholds on the raw and normalized ADC sum.
        The legend gives the area under each curve (AUC, higher is better).}
    \label{fig:talk017}
\end{figure}

We adapt the knowledge-distillation anomaly-detection strategy behind the CMS CICADA trigger~\cite{Pol:2023ots,Gerlach:2025brx} to LArTPC wire data~\cite{Chung:2026fastml}, building on an earlier fully unsupervised study~\cite{Chung:2025dag}.
A convolutional autoencoder (the ``Teacher'', 59{,}375 parameters) is trained on collection-plane images from the MicroBooNE Open Data samples~\cite{Cerati:2023rtv} containing real cosmic-ray data, downsampled to $64\times64$-sized images, with a small outlier-exposure sample of simulated $\nu_e$ interactions.
Its reconstruction error is the anomaly score.
The Teacher is distilled into an 897-parameter quantized convolutional network (the ``Student'') that regresses this score.
The Student is converted with hls4ml~\cite{Duarte:2018ite} and run on a Xilinx Alveo U250.
The FPGA-deployed Student separates $\nu_e$ charged-current interactions from cosmic rays as well as the floating-point Student does, and much better than can be done with a threshold on the summed image charge (Fig.~\ref{fig:talk017}).
One compute unit takes 53\,$\mu$s end to end, of which 25\,$\mu$s is computation.
It uses 16\% of the DSPs in one of the board's four super logic regions.
Board power stays at its idle level of about 26\,W.

Three challenges stand between this demonstration and a production-level trigger implementation.
\emph{First}, all results so far use simulated signals in pre-selected, downsampled windows.
The next step is deploying and demonstrating performance in operating detectors, on continuous readout.
An advantage of an in situ implementation is the large number of background events these models learn from---cosmic rays at the surface and radiological decays underground.
Over a decade of operation, however, detector conditions such as noise and dead channels will drift, so models will need routine retraining and redeployment of the firmware, with validation built in.
\emph{Second}, full-resolution LArTPC images are large and mostly empty.
Scaling to them will require sparsity-aware FPGA inference~\cite{Tsoi:2025nvg} and tools that support larger and non-grid architectures.
\emph{Third}, ``anomalous'' is defined relative to the training background.
Charged-current muon-neutrino interactions, where the outgoing muon resembles a cosmic ray, are barely separated (area under the purity-efficiency curve of 0.60, compared with 0.49 for random selection and 0.95 for $\nu_e$), and low-energy signals need dedicated inputs~\cite{2963228}.
A trigger that is model-independent in practice will need several complementary scores.
It will also need methods to estimate the selection efficiency for signals that were never simulated, without which such a trigger cannot be used in a physics measurement.
Over the next five years, we anticipate that anomaly-driven selection will run as a parallel trigger stream in a running LArTPC.
By the start of DUNE far-detector operations, it could become a standard part of a DAQ pipeline, alongside supernova and beam triggers.

\subsection{Real-time axion dark matter signal detection with a WaveNet architecture deployed on an FPGA}
\label{sec:talk073}
\contribauthors{\textbf{Akbota Assan}}
Axion dark matter searches require the identification of extremely weak, narrowband signals embedded in detector noise, motivating machine-learning methods capable of operating on high-throughput experimental data streams.
We investigate a WaveNet-based denoising architecture for the TIDMAD benchmark, derived from the ABRACADABRA axion search~\cite{Fry2024TIDMAD,Salemi2021ABRACADABRA}.
By combining causal dilated convolutions~\cite{vanDenOord2016WaveNet} with a large temporal receptive field, the model aims to recover weak signals across a broad frequency range without frequency-specific retraining.
We further investigate quantization-aware training and fixed-point representations as steps toward implementing WaveNet inference on FPGA-based data-acquisition systems~\cite{Duarte:2018ite}.

A central challenge is translating software-based denoising methods into reliable, resource-efficient hardware without compromising sensitivity to weak signals.
Quantization introduces trade-offs between numerical precision, signal preservation, latency, and FPGA resource utilization.
Deep dilated convolutional architectures additionally require careful optimization of memory buffering, data movement, and computational parallelism to sustain continuous real-time processing.

Over the next 5--10 years, we anticipate closer integration of machine-learning models with detector electronics, enabling adaptive denoising and signal extraction earlier in the data-acquisition pipeline.
Achieving this will require hardware-aware model design, robust frequency-resolved validation across changing noise conditions, and standardized benchmarks measuring not only aggregate denoising performance but also signal retention, false-positive behavior, throughput, and end-to-end latency.
Such advances could improve the sensitivity and scalability of future axion searches while reducing downstream computational demands.

\subsection{Direct parameter estimation of binary neutron star mergers with state space models}
\label{sec:talk060}
\contribauthors{\textbf{Kyungseop Yoon}, Benedict Armstrong, Christina Reissel, Bhavya Gupta, Deep Chatterjee, Philip Harris, Erik Katsavounidis, and T. Konstantin Rusch}

At the frontier of gravitational-wave astronomy, binary neutron star (BNS) mergers leave several challenges open.
First, the low observed rate makes such mergers difficult to identify and leaves our understanding incomplete.
Compared with the 259 binary black hole (BBH) merger candidates in the latest cumulative Gravitational-Wave Transient Catalog (GWTC-5.0), only two BNS mergers have been reported with confidence~\cite{LIGOScientific:2026ctl,LIGOScientific:2025slb}.
Of these two, only GW170817, which was also the first BNS merger ever observed, had a coincident kilonova.
Because BNS mergers are expected to have electromagnetic counterparts, they open a unique window onto multimessenger astronomy.
Second, the time-series analysis of gravitational waves poses additional computational challenges.
The inspiral of a BNS merger spans minutes in the detector band, evolving from $\mathcal{O}(10)$\,Hz to $\mathcal{O}(10^3)$\,Hz in a distinct chirp signal.
The noise is frequency-dependent, incorporating environmental, electronic, and quantum sources, whose contributions vary with frequency~\cite{LIGOScientific:2019hgc}.
The standard practice is to whiten the data, which removes most of the time-correlation in the noise, but unremovable features remain; for example, sharp, loud spikes in the noise, known as glitches, occur unpredictably.
Furthermore, for BNS sources distributed uniformly in space, the population density of the events at a given signal-to-noise ratio (SNR) $\rho$ falls as $\rho^{-4}$~\cite{Schutz:2011tw,Chen:2014yla}.
Current matched-filtering and ML algorithms perform worst at the lowest SNRs, which is where most of the population is expected to be.

Recently developed algorithms in ML detection and parameter estimation encode prior knowledge of the target parameters to overcome this challenge.
This is done by either relying on an estimate of the chirp mass, from the output of a matched filter pipeline or from a sweep across the prior~\cite{Dax:2024mcn}, or by combing through a grid of possible values for heterodyning~\cite{Gupta:2026paz}.
These algorithms achieve accuracy or sensitivity comparable to standard pipelines while reducing computational requirements.
However, the question remains as to whether the reliance on matched filtering can be removed altogether.

In this work, we have demonstrated the possibility of direct regression on key parameters without any prior knowledge of them.
We have shown that regression on the chirp mass, the key parameter governing the inspiral waveform, succeeds not only from windows ending at the merger, but also from pre-merger inspiral segments at higher SNRs, with implications for early-warning detection pipelines.
By placing a Gaussian likelihood on the regression target, we additionally regressed uncertainty estimates on the inferred chirp mass.
Although regression succeeds for uniformly distributed SNRs, performance degrades as expected for a power-law SNR population.

Future R\&D would have to address whether it is possible to outperform current algorithms in the power-law-distributed SNR range between $8$ and $12$ and improve sensitivity below SNR $8$.
Reducing the computational cost of these operations is essential because lower latency provides more time for alerts.
Denoising with deep learning can be particularly useful in removing specific instrumental noise~\cite{Ormiston:2020ele,Reissel:2025ykl} or mitigating glitches~\cite{Dooney:2025bfh}.
Finally, pre-merger regression remains an open question because the SNR in a pre-merger segment is significantly lower than in a window ending at the merger.
All these efforts serve the goal of improving the sensitivity to BNS merger events while enabling multimessenger astronomy.

\subsection{An asteroseismic inversion framework using physics-informed neural networks to estimate mixing-length parameters in evolved stellar grids}
\label{sec:talk084}
\contribauthors{\textbf{Pritam Singh}}

In one-dimensional stellar models, the efficiency of convection is set by the mixing-length parameter $\alpha_\mathrm{MLT}$, which is usually held at one calibrated value.
The effective temperature $T_\mathrm{eff}$ and pulsation periods of thermally pulsing asymptotic giant branch stars depend on $\alpha_\mathrm{MLT}$, but the grid of such stars that Joyce et al.~\cite{Joyce:2024rhya} computed with the stellar evolution code MESA~\cite{Paxton:2010ji} and the oscillation code GYRE~\cite{Townsend:2013lua} uses $\alpha_\mathrm{MLT}=1.931$ for every track.
We built an emulator with $\alpha_\mathrm{MLT}$ as an input and used it to estimate $\alpha_\mathrm{MLT}$ for individual stars.

We used 2.9 million models from 45 tracks of that grid, holding out 9 tracks for validation and 9 for testing.
The dependence on $\alpha_\mathrm{MLT}$ came from the linear pulsation models of Trabucchi et al.~\cite{Trabucchi:2019lpv}, computed at $\alpha_\mathrm{MLT}=1.5$, 2.0, and 2.5; we used the 14\,868 points of that grid that have models at all three values.
We fit four surrogates for the slope $S=\partial\log T_\mathrm{eff}/\partial\log\alpha_\mathrm{MLT}$: two polynomials, a Gaussian process, and an ensemble of three small networks.
The ensemble had the lowest average error: integrating its $S$ from $\alpha_\mathrm{MLT}=2.0$ to 1.5 and 2.5 reproduces $\log T_\mathrm{eff}$ of held-out stars to a root-mean-square (RMS) error of 0.0020\,dex (averaged over four ways of holding stars out), whereas $\log T_\mathrm{eff}$ itself changes by 0.042\,dex RMS over these steps.

The physics-informed neural network~\cite{Raissi:2017zsi}, which has four hidden layers of 128 units, maps the luminosity $\log L$, current mass, metallicity $Z$, and $u=\log(\alpha_\mathrm{MLT}/1.931)$ to $\log T_\mathrm{eff}$ and the periods $P$ of the fundamental mode and first overtone.
The loss function fits the grid at $u=0$ and imposes two conditions at random $u$ in the range $\alpha_\mathrm{MLT}=1.5$--2.5: $\partial\log T_\mathrm{eff}/\partial u$ must equal $S$, and $\partial\log P/\partial u$ must be a linear function of $\partial\log T_\mathrm{eff}/\partial u$ that is fit to the Trabucchi models.
Each residual is divided by its estimated uncertainty, so no loss weights are tuned by hand.
Five networks with different random seeds were each trained for 150 epochs on one GPU, in 2.2 to 5.1 minutes.

On the test tracks, the five networks reproduce $\log T_\mathrm{eff}$ to 0.0014\,dex RMS on average.
Their change in $\log T_\mathrm{eff}$ between $\alpha_\mathrm{MLT}=1.931$ and 1.5 or 2.5 differs from that of the surrogate by 0.0007\,dex RMS, compared with 0.051\,dex for networks trained without the physics term.
We compute the posterior of $\alpha_\mathrm{MLT}$, current mass, and $Z$ on a grid of network outputs.
To test how well parameters are recovered, we shifted 600 test-track models to random $\alpha_\mathrm{MLT}$ with the surrogate and period relations and added errors of 0.01\,dex in $T_\mathrm{eff}$, 0.03\,dex in $L$, and 1\% in period.
The 68\% and 95\% intervals contain the injected $\alpha_\mathrm{MLT}$ in 68\% and 97\% of cases, respectively, with a median 68\% half-width of 10\% in $\alpha_\mathrm{MLT}$, although the posterior medians are pulled toward the middle of the range (fitted slope of 0.65).

For the Mira variable R~Hydrae, assuming fundamental-mode pulsation and $[\mathrm{Fe/H}]=0\pm0.2$, the $T_\mathrm{eff}$ of 3100\,K from Andriantsaralaza et al.~\cite{Andriantsaralaza:2022agb} (with an assumed error of 150\,K) gives $\alpha_\mathrm{MLT}=1.90^{+0.32}_{-0.26}$.
The four older, cooler estimates of 2128--2830\,K listed by Joyce et al.~\cite{Joyce:2024rhya} push the posterior to the lower edge of the $\alpha_\mathrm{MLT}$ range and to metallicities above those of the Trabucchi models, so they give no reliable value.
The emulator's dependence on $\alpha_\mathrm{MLT}$ comes from the Trabucchi models ($Z\le0.017$), not from MESA models at other values of $\alpha_\mathrm{MLT}$.
The code, trained networks, and figures are available at \url{https://github.com/pritam-singh-61/agb-alpha-emulator}.

\section{Scaling up inference as a service}
\label{sec:service}
\sectionleads{Yuan-Tang Chou and Mia Liu}

ML inference is transforming a growing number of steps in scientific data-processing pipelines, so a heterogeneous computing system with a fixed CPU-to-coprocessor ratio would become suboptimal as pipelines evolve.
In inference as a service, client jobs instead send requests to servers that host the models on GPUs or other coprocessors, so that many CPU jobs can share a few accelerators and the ratio between them can be tuned to each workflow.
The contributions in this section extend this approach to more experiments, larger computing facilities, and online systems.

Over the next five to ten years, the main challenge will be keeping the software stack sustainable, so that it can support smooth operation over the lifetimes of the experiments that rely on it.
Coordinated development across the Fast ML community will be essential for this, and will keep experiments from duplicating R\&D effort.
Access to accelerators at large HPC centers is another challenge: most of their GPUs are allocated through batch systems built for jobs rather than long-running services, and each provisioning route now under development depends on support from the centers.
Industry development of inference servers focuses largely on serving LLMs, while scientific workflows often need many small models, custom back ends, and strict latency budgets.
The scientific community will need to work with industry partners to extend these tools to such workloads.
Intermediate milestones include shared benchmarks across workflows and hardware, and validation that a client obtains the same physics results whichever server or GPU vendor is behind it.
The longer-term milestone, pursued by one cross-experiment community with a shared software stack and operational experience, is to make inference servers a standard facility service that experiments use through common interfaces, at lower cost than separate deployments for each experiment.

\subsection{SONIC: Inference as a service}
\label{sec:talk111}
\contribauthors{\textbf{Yongbin Feng} and \textbf{Yuan-Tang Chou}}

The SONIC birds-of-a-feather session brought together groups that use or are exploring inference as a service to compare deployment experience and to identify where common development across experiments pays off~\cite{SONICBoF:FastML2026}.
Five lightning talks covered production physics workflows, alternative server back ends, restricted online environments, national computing facilities, and edge hardware, followed by an open discussion.
They complement the SuperSONIC server infrastructure described in Sec.~\ref{sec:talk052}.

On the production side, CMS converted its DeepTau hadronic-$\tau$ identification models~\cite{CMS:2022prd}, including the boosted variant, from TensorFlow to ONNX and deployed them within SONIC on the NVIDIA Triton server.
The scores are identical for more than 99.9\% of $2\times10^{6}$ $\tau$ candidates, while the server time per request decreases by factors of 1.5 and 2.3 for the two models at unchanged CPU cost in the client job.
IceCube tested Ray Serve~\cite{Moritz:2018ray}, which uses the same KServe inference protocol, after observing request timeouts while new servers loaded models and difficult scaling when ${\sim}1000$ jobs started at once.
A single Ray server handled more clients and scaled without request errors, at the cost of a complex configuration and large container images.
ATLAS plans to test GPU tracking as a service in its HL-LHC Event Filter (Sec.~\ref{sec:talk014}) on a Kubernetes cluster without external network access and with strict limits on what can be installed.
This motivates a lightweight SuperSONIC profile with a single Helm chart, no ingress or authentication layer, and metrics exported to the cluster's existing Prometheus instance.
At the facility scale, the American Science Cloud demonstrator served ATLAS, CMS, MicroBooNE, and DUNE workflows from NERSC and is being extended to other leadership computing facilities~\cite{AmSC:FastML2026}.
At the other extreme, a 41-node Kubernetes cluster of repurposed smartphones has run millions of jobs and distributed LLM inference, and its developers are seeking scientific workloads to determine which telemetry best predicts node failures.

Several common themes emerged.
First, clients should depend on a standard inference protocol rather than on a particular server, so that experiments can change the server or the model format without modifying their software.
Second, server infrastructure should be modular: the same validated components should be deployable both as a full stack with autoscaling and authentication and as a minimal setup in offline or tightly controlled clusters.
Third, shared benchmarks across workflows and hardware, from data-center GPUs to edge devices, are needed to compare configurations and to argue for accelerator allocations at large facilities.
Over the next five years, we aim to organize these efforts as one cross-experiment community, with shared server configurations, validation procedures, and operational experience, so that each experiment does not have to solve the same deployment problems on its own.

\subsection{SuperSONIC: Inference as a service on Kubernetes and HPC}
\label{sec:talk052}
\contribauthors{\textbf{Dmitry Kondratyev}, Benedikt Riedel, Chih-Chun Kuo, Daniel Diaz, Daniele Spiga, David Schultz, Diego Ciangottini, Giulio Bianchini, Jan Kieseler, Javier Duarte, Ka Hei Martin Kwok, Kevin Pedro, Kibeck Trevin Lee, Manuel Giffels, Matthias Schnepf, Mia Liu, Miles Cochran-Branson, Noah Paladino, Philip Harris, Yongbin Feng, and Yuan-Tang Chou}

In the next decade, large physics experiments will collect more data than can be processed with CPUs alone, while many workflows use computing resources inefficiently, for example by running ML inference on CPUs or CPU-heavy workloads on GPU nodes.
The SONIC (Services for Optimized Network Inference on Coprocessors) approach~\cite{Duarte:2019fta,Krupa:2020bwg,CMS:2024twn} addresses this by offloading inference to local or remote coprocessors, which allows the CPU-to-coprocessor ratio to be optimized for each workflow.

\begin{figure}[tb]
    \includegraphics[width=\columnwidth]{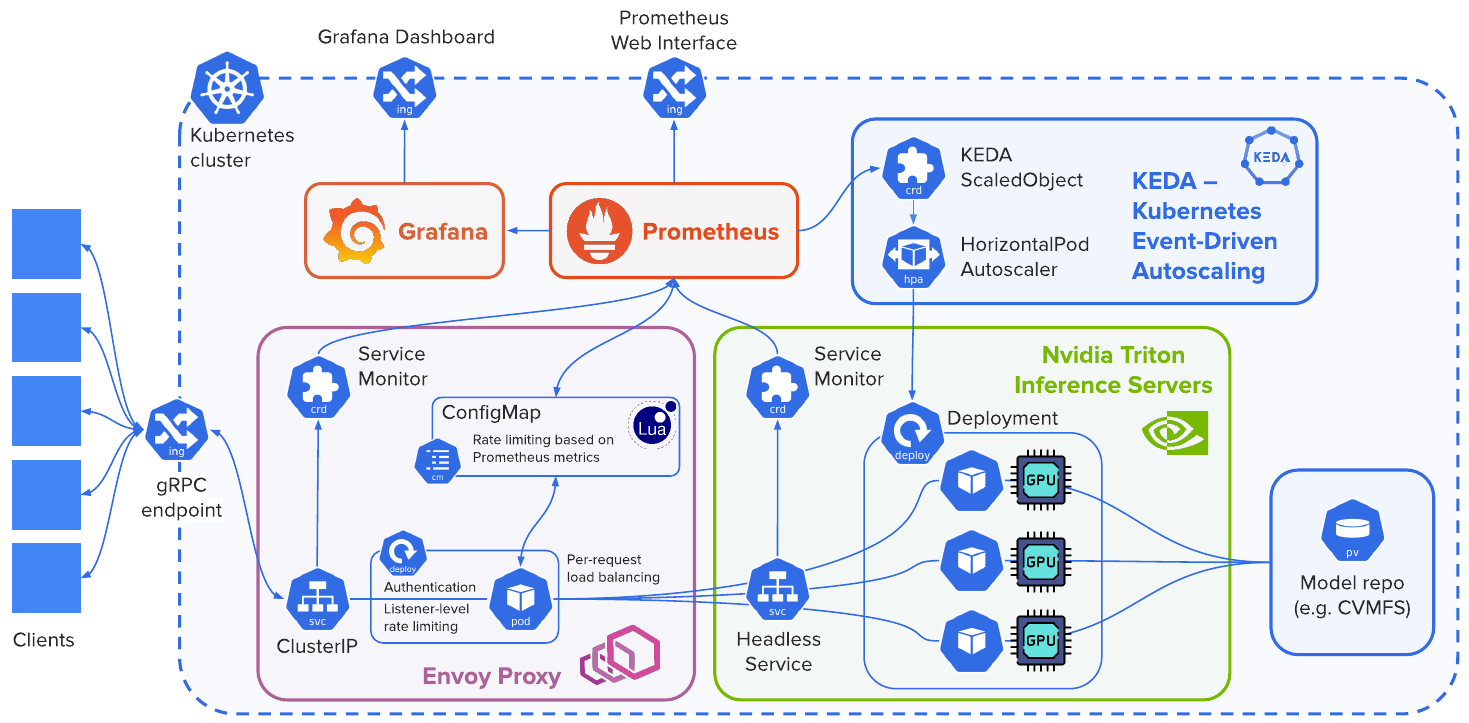}
    \caption{\label{fig:talk052}SuperSONIC architecture.
    Clients (left) send inference requests to a single gRPC endpoint of a server deployed on a Kubernetes cluster.
    Envoy Proxy distributes the requests across the inference servers, whose number is adjusted by KEDA based on metrics collected by Prometheus.}
\end{figure}

SuperSONIC~\cite{Kondratyev:2025jfj}, conceived at the 2024 Fast Machine Learning for Science Conference, is a common server infrastructure for this approach, developed jointly by CMS, ATLAS, and IceCube.
It is designed to be deployed on Kubernetes clusters with GPUs and is built mostly from mature open-source components (Fig.~\ref{fig:talk052}): inference servers such as NVIDIA Triton run behind a load-balancing Envoy proxy.
The proxy also authenticates clients and can stop accepting new connections when the servers are saturated, protecting the workflows that are already running from overload.
Given the relative scarcity of GPU resources, the number of inference servers is scaled dynamically with KEDA, an event-driven Kubernetes autoscaler, based on the ratio of in-flight requests to requests being processed, and can drop to zero while the deployment is idle.
We have previously shown that such load-based autoscaling reaches higher GPU utilization at the same or lower latency than any fixed number of GPU servers~\cite{Kondratyev:2025jfj}.

Many major HPC centers, however, provide the bulk of their coprocessors via batch systems.
With the interLink technology~\cite{interLink}, which extends Kubernetes clusters into batch systems, inference servers can run as batch jobs with no changes to SuperSONIC, as demonstrated in a proof of concept at Purdue University with realistic CMS workflows~\cite{Ciangottini:CHEP2026}.
The Inference for HEP/NP Data demonstrator of the American Science Cloud (AmSC)~\cite{AmSC:FastML2026} follows a similar design, but provisions inference servers through the Integrated Research Infrastructure (IRI) API rather than through Kubernetes.

Over the next 5--10 years, we expect the main challenge to be access to accelerators at large computing centers.
Approaches such as extending Kubernetes into batch systems, opportunistic provisioning, and controllers interfaced with facility APIs are being developed in parallel, and each of them depends on support from the facilities.
Some CMS and ATLAS workflows already work with both SuperSONIC and the AmSC demonstrator without client-side changes.
Maintaining compatibility between server implementations, as well as close collaboration between their developers, will be essential to avoid duplication of effort.

Inference as a service also has to move from tests run by experts to routine production.
This requires reliable retry and failover on the client side, authentication, and support for sites with and without Kubernetes.
With these developments, we expect inference as a service to become an established approach to efficient accelerator use in large-scale scientific workflows.

\subsection{Implementation of GPU tracking as a service for the ATLAS Event Filter}
\label{sec:talk014}
\contribauthors{\textbf{Miles Cochran-Branson}, Xiangyang Ju, Yuan-Tang Chou, and Shih-Chieh Hsu}

Particle tracking is a crucial component of event reconstruction at LHC experiments such as ATLAS, yet it remains one of the most computationally challenging tasks in this process.
As we approach the HL-LHC era, the complexity of tracking is expected to increase significantly.
Leveraging coprocessors such as GPUs presents a promising solution to the rising computational demands.
The \texttt{traccc} project is a tracking demonstrator within the ACTS software project, designed to harness GPU resources for tracking~\cite{Gessinger:2025tyn}.
Despite promising initial results, the deployment of GPU algorithms such as \texttt{traccc} in production chains remains a significant challenge.

\begin{figure}[tb]
    \includegraphics[width=\columnwidth]{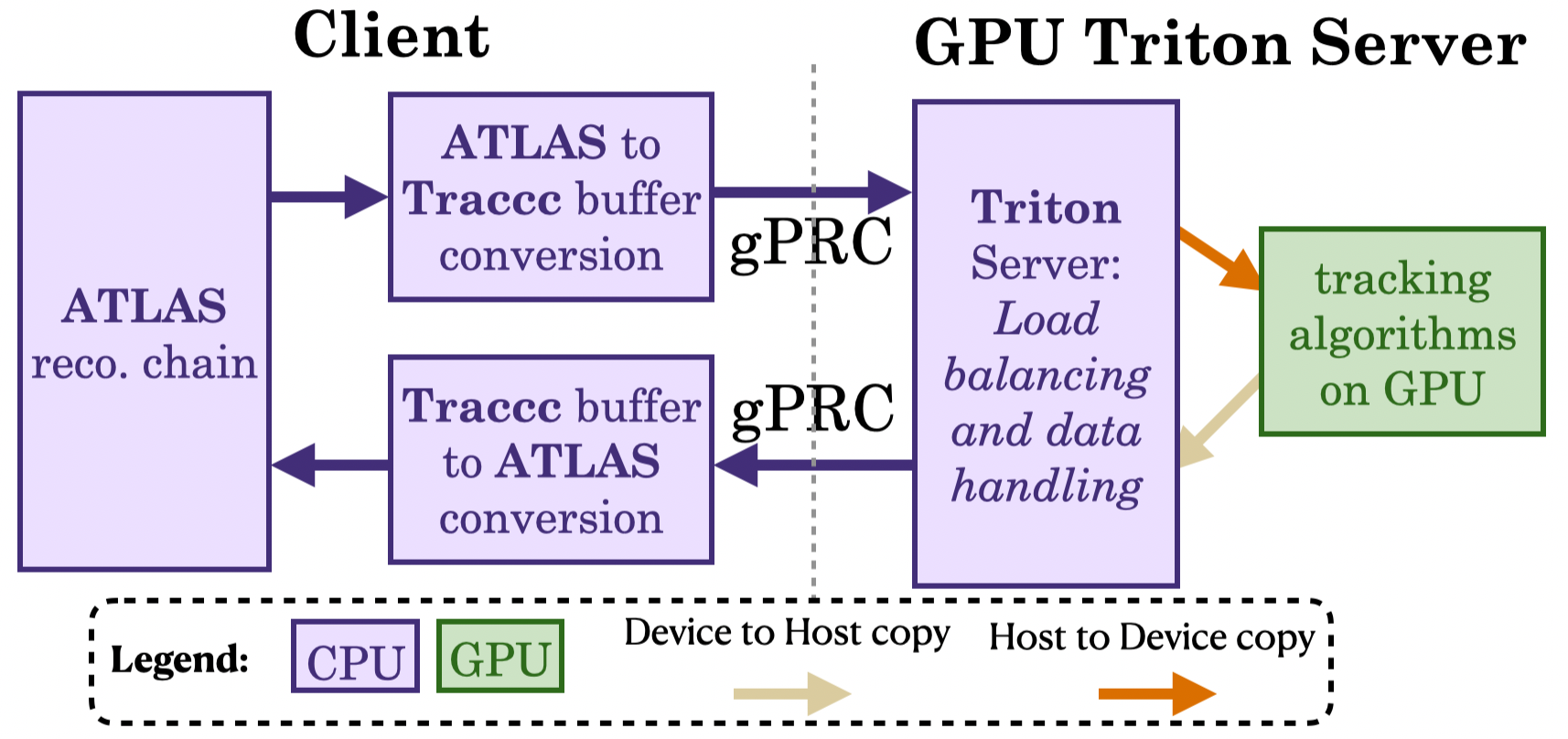}
    \caption{\label{fig:talk014} Implementation of the \texttt{traccc}-as-a-service architecture.}
\end{figure}

Inference as a service for tracking separates the CPU and GPU work, allowing flexibility in compute and algorithm design, as well as enhanced throughput and resource utilization~\cite{Zhao:2025daw}.
To implement this design, we wrote a custom back end to efficiently manage multiple concurrent requests from a custom client using the NVIDIA Triton Inference Server~\cite{tritoninferenceserver} (Fig.~\ref{fig:talk014}).
Both client and server are fully integrated into the ATLAS software stack, and the configuration is able to load tens of model instances onto a single device while managing nearly one hundred concurrent requests.
Additionally, the custom C++ back end is compatible with both NVIDIA hardware with CUDA support and AMD hardware with Alpaka and HIP/ROCm support.
Our implementation demonstrates improved resource utilization and throughput while providing a flexible framework for GPU-based tracking deployment.

Currently, this technology is being considered for online data taking at the upcoming HL-LHC.
To this end, the current infrastructure will be run at the expected HL-LHC data-taking rate of 10\,MHz to assess the viability and robustness of this technology.
Ultimately, this framework could serve as the default solution for ATLAS HL-LHC data taking.

\subsection{A-Global heterogeneous online scouting trigger}
\label{sec:talk009}
\contribauthors{Adam Thompson, Ioannis Xiotidis, \textbf{Noah Clarke Hall}, \textbf{Ramya Gurunathan}, and \textbf{Vila Andela Petrovic}}

Triggers in HEP experiments must select events under strict latency and hardware constraints.
This can limit sensitivity to rare signatures, such as low-mass axion-like particles decaying to soft photons.
A-GHOST evaluates the streaming of compact trigger-level information to a GPU back end to expand the range of analyses possible online~\cite{Xiotidis:2026dqk}.
In the proposed hybrid architecture, FPGAs perform timing-critical preprocessing while the GPU supports the latest machine learning algorithms for anomaly detection and feature extraction.

\begin{figure}[tb]
    \includegraphics[width=\columnwidth]{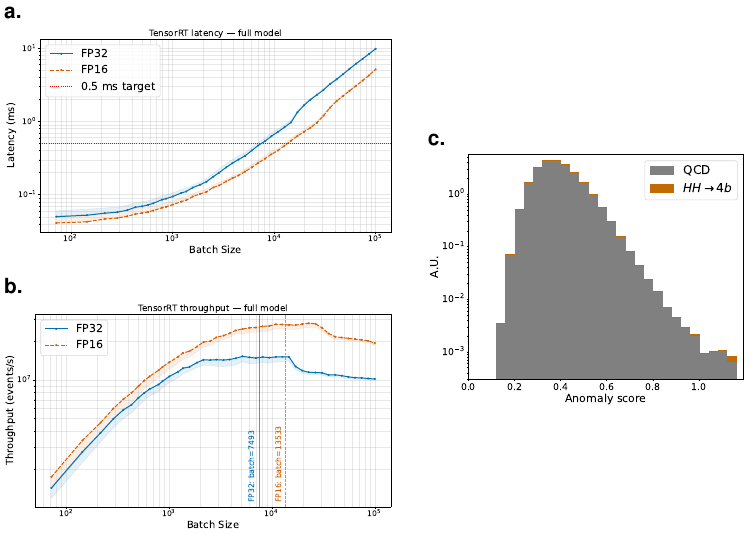}
    \caption{\label{fig:talk009}TensorRT inference latency (a) and event throughput (b) versus batch size for the full temporal workload in FP32 and FP16, with reconstruction-error distributions for the tCNN+AE model (c), comparing nominal QCD and $HH \to 4b$ samples.}
\end{figure}

The initial study evaluates anomaly detection autoencoders, including a temporal model (tCNN+VAE) that takes as input three consecutive bunch crossings.
An NVIDIA IGX Thor Developer Kit running the NVIDIA DAQIRI library orchestrates data transmission, reception, and model inference through TensorRT at a sustained input data rate of 99.69\,Gb/s while maintaining a 95th-percentile inference latency of 0.118\,ms.
Both latency and throughput depend on the batch size [Figs.~\ref{fig:talk009}(a) and~\ref{fig:talk009}(b)].
The anomaly score distribution [Fig.~\ref{fig:talk009}(c)] shows $HH \to 4b$ samples contributing to the high-score tail, consistent with the intended anomaly-detection response and providing functional validation that physics-dependent information survives the streaming and inference pipeline.

\section{Emerging directions: Foundation models, AI agents, and closed-loop instruments}
\label{sec:emerging}
\sectionleads{David W. Miller, Joseph D. Osborn, and Yue Ma}

Rapid advances in frontier LLMs have motivated new applications in nuclear and particle physics.
A recurring theme across this section's contributions is the application of self-supervised learning to a wide range of workflows.
Demonstrated examples already span nearly every stage of the data pipeline, from trigger decisions and reconstruction to physics analysis.
Foundation models, agentic workflows, and AI-powered adaptive systems aim to automate and accelerate these workflows end to end, enabling faster scientific discovery.
Realizing this vision will require broad participation from researchers across disciplines, spanning fundamental work in both AI and physics.

The field is developing rapidly, and progress flows in both directions: advances in science can improve AI, and AI can advance science.
A central challenge for the coming decade is keeping pace with improvements in frontier models while, perhaps more importantly, ensuring that results generated by closed-loop AI workflows are properly validated and verified.
Over the next several years, we expect scientific agents to take on roles at every stage of the scientific process, from hypothesis generation and experimentation to analysis.
Reliable automated benchmarks with known answers will be critical, since human review is expected to become the bottleneck.
This is especially true as experimental control loops become automated, with scientific instruments continuously tuning their performance to current conditions.

\subsection{Panda diplomacy: Cross-detector sensor-level foundation models for HEP}
\label{sec:talk126}
\contribauthors{\textbf{Kazuhiro Terao}}

Foundation models learn general-purpose representations from large unlabeled datasets and are then adapted to many downstream tasks with little supervision.
Their success in language rests on symbolic data, where each token carries high information content.
Computer vision data are different: the information density per element (e.g., a pixel) is far lower, so learning requires both a computationally scalable architecture and a learning objective that can extract semantics from such low-level inputs.
Automated learning from real data in particle physics detectors, which record raw sensor measurements, belongs to this second regime.
A variety of self-supervised learning methods have consequently been developed in computer vision, and this remains an active area of research.
Particle detector data are, however, quite different from ordinary dense 2D images or 3D scenes: they are globally sparse yet locally structured, and generated by stochastic particle interactions.
We must therefore study which methods work, how well, and why.
To this end, we developed Panda~\cite{panda,young_panda_2026}, which uses a versatile point-cloud representation of the input data and can handle inputs of $10^5$ to $10^6$ points per image.
Panda is the first sensor-level foundation model demonstrated across multiple particle and nuclear physics detectors, with the same model applied to three qualitatively different detector datasets: a LArTPC, the sPHENIX collider time-projection chamber (TPC), and a water Cherenkov detector.

\begin{figure}[tb]
    \includegraphics[width=\columnwidth]{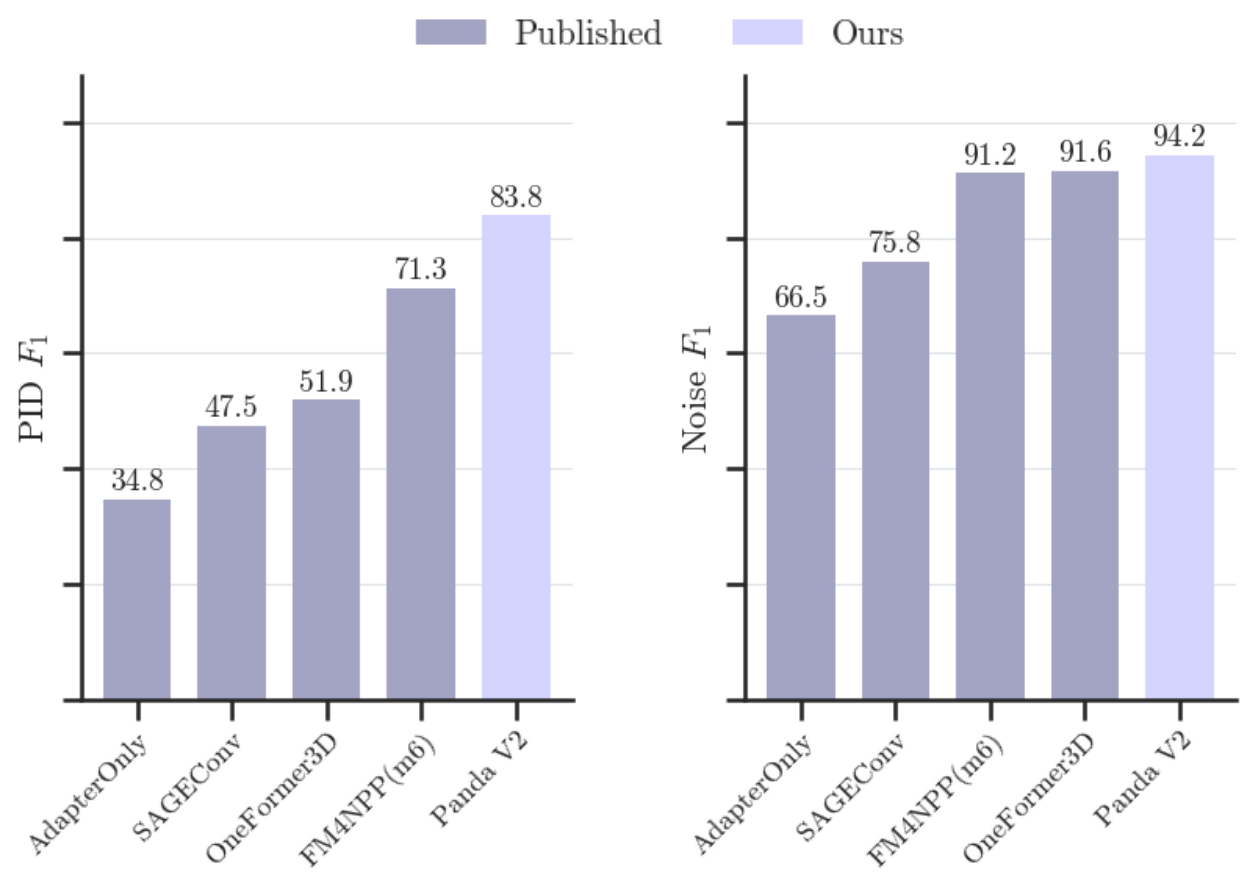}
    \caption{\label{fig:talk126}Noise hit removal and particle type identification performance of Panda, fine-tuned with 1000 labeled samples, compared with previously published benchmarks fine-tuned with 70\,000 labeled samples.}
\end{figure}

Panda represents each detector image as a sparse set of 3D points with associated sensor measurements such as charge or arrival time.
Its encoder is a four-stage hierarchical point-native network that uses sparse 3D convolutions at fine spatial resolution and local self-attention at coarser scales, producing a feature for every input point.
It is pretrained by self-distillation: a student network and its exponential-moving-average teacher encode independently augmented and masked views of the same image, and the student is trained to predict the teacher's assignments over a set of learned prototypes.
The objective contains no detector-specific rules, and only hyperparameters tied to the spatial and numerical scale of the input change between detectors.
The aim of this study is to demonstrate the quality of the pretraining itself.
Many studies fine-tune on hundreds of thousands of labeled images, but with such statistics it is difficult to tell how much of the performance comes from pretraining and how much is learned from the labels through supervision.
Since learning general, reusable features is the primary goal of a foundation model, we adapted Panda with only 1000 labeled images per task on every dataset, using lightweight heads on a frozen or low-rank-adapted encoder, after pretraining on roughly $10^5$ to $10^7$ unlabeled images.
Even so, Panda matches the particle-clustering performance of FM4NPP (Sec.~\ref{sec:talk127}) on sPHENIX with 70 times fewer labels while improving particle identification (Fig.~\ref{fig:talk126}), and on LArTPC data it matches its predecessor trained with up to 1000 times more labels.
It does so with a considerably smaller model: the Panda encoder has 53M parameters, whereas the FM4NPP reference model (``m6'' in Ref.~\cite{park_fm4npp_2025}) has 188M.

Two directions follow from this work.
The first is a deeper study of Panda itself, including hyperparameter optimization and ablation studies.
This has since been completed and released as an updated preprint~\cite{young_panda_2026}.
There, Panda matches the particle-identification performance of FM4NPP with only 100 labeled images and continues to improve as more labels are added.
The update also adds a fourth dataset, from the high-pressure gaseous xenon TPC of the NEXT neutrinoless double-beta decay experiment, where a linear classifier on frozen features outperforms the standard hand-designed signal selection.
The second direction is to move beyond reconstructed hits to digitized waveforms, the rawest tier of detector data, so that representation learning can start from the detector output itself.

\subsection{A foundation model for nuclear and particle physics (FM4NPP)}
\label{sec:talk127}
\contribauthors{\textbf{Joseph D. Osborn}}

LLMs and other foundation models have transformed many fields and continue to improve in performance because of their access to vast unlabeled training datasets.
Modern nuclear and particle physics experiments produce large amounts of unlabeled detector data and have many downstream reconstruction tasks, which naturally fit the foundation model paradigm.
The Foundation Model for Nuclear and Particle Physics (FM4NPP) project aims to show that particle physics data exhibit neural scaling behavior and that multiple downstream tasks can benefit from a single pretrained backbone.

\begin{figure}[tb]
    \includegraphics[width=\columnwidth]{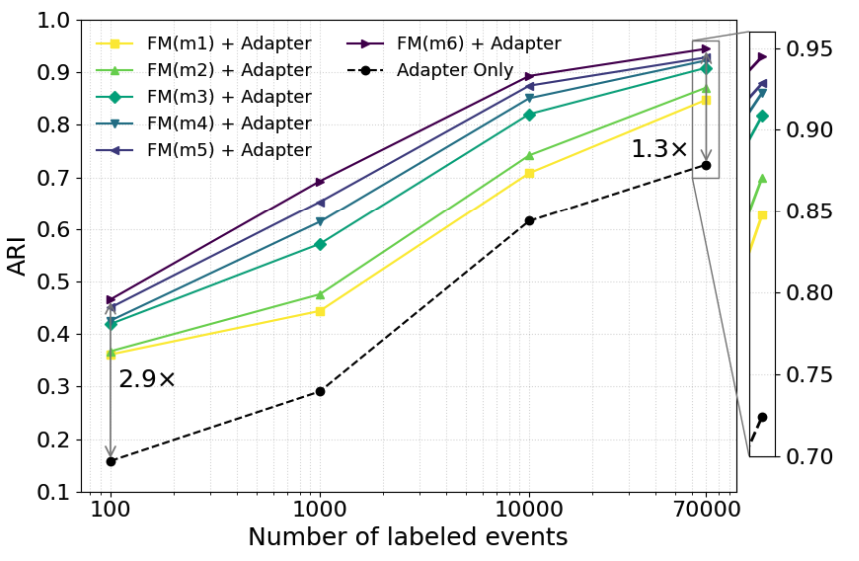}
    \caption{\label{fig:talk127}Track-finding ARI as a function of the number of labeled training events for several different foundation model backbone sizes.}
\end{figure}

The model was pretrained on simulated $\sqrt{s}=200$\,GeV $pp$ minimum-bias \textsc{Pythia} events, run through the sPHENIX \textsc{Geant4} geometry, using low-level TPC spacepoints $(E, x, y, z)$.
Spacepoints are mapped to a normalized $(\eta,\phi,r)$ space, voxelized, and serialized hierarchically.
The backbone is a stack of Mamba layers with NeRF positional encoding, trained on an autoregressive surrogate task using a $k$-nearest-neighbor objective.
Six models were trained, from 0.34M to 188M parameters, on up to 12M events using over 10k GPU hours on Perlmutter.
The trained models show clean power-law scaling in parameters, dataset size, and compute, consistent with LLM behavior observed in, for example, the GPT models~\cite{openai2024gpt4technicalreport}.
For downstream tasks, the backbone is frozen and small adapters are trained on labeled data.
A MaskFormer-inspired transformer decoder architecture is used for track finding, and a single attention layer plus MLP is used for particle identification and noise tagging.
All three tasks improve with model size, and the largest model reaches roughly 90\% or better accuracy or adjusted Rand index (ARI).
For track finding, pretraining improves ARI by about $2.9\times$ with 100 labeled events and about $1.3\times$ with 70\,000, as shown in Fig.~\ref{fig:talk127}.

We envision the growth of the model paralleling the development of the GPT models, in which increases in model size and training data enable a wider range of downstream tasks and better performance.
The roadmap runs from multi-detector models to multi-facility models, and ultimately to a self-evolving LLM-assisted system~\cite{Ren:2026abc}.
Several projects have already begun to apply the existing model to different datasets and expand the training data to include different detector technologies from other experiments.

\subsection{AI for science and science for AI: Physics, AI, and their entanglement}
\label{sec:talk123}
\contribauthors{\textbf{Rose Yu}}

AI for science and science for AI are usually treated as separate directions.
We argue that they form one entangled system, in which physical structure makes AI trustworthy for science, and physics in turn provides a language for understanding AI~\cite{yu2024learning}.

\emph{AI for science.}
Physical structures make ML generalizable, reliable, and data-efficient.
For example, inductive biases from fluid dynamics produce turbulence forecasts that remain physically consistent, whereas generic architectures fail outside the training domain~\cite{wang2020towards}.
Exactly and approximately equivariant networks build in known symmetries while still letting the model balance prior and data when the symmetry is imperfect~\cite{wang2020incorporating,wang2022approximately}.
AI can also discover governing laws and equations from data.
When symmetries are unknown, generative adversarial symmetry discovery learns them directly from data.
It rediscovers Lorentz symmetry from LHC data~\cite{yang2023generative} and extends to latent spaces~\cite{yang2023latent} and to symmetry-informed governing-equation discovery~\cite{yang2024symmetry}.
At scale, AI is becoming critical infrastructure for accelerating physics simulation.
For instance, dynamics-informed diffusion models~\cite{ruhling2024dyffusion} emulate a global climate model probabilistically and about $25\times$ faster~\cite{ruhling2024probabilistic}.

\emph{Science for AI.}
Scientific principles offer a new language to understand AI.
For example, symmetry can be used to understand the training behavior of neural networks.
Parameter-space symmetry refers to parameter transformations that leave the loss unchanged.
\emph{Symmetry teleportation} moves along these loss level sets to points with steeper gradients, which accelerates convergence and improves generalization~\cite{zhao2022symmetry,zhao2023improving}.
In the spirit of Noether's theorem, the same symmetries imply conserved quantities of gradient flow.
These conserved quantities help explain flat minima~\cite{zhao2022symmetries} and mode connectivity~\cite{zhao2025mode}, and they show how initialization shapes training.

\emph{The entanglement.}
Physics and AI are deeply entangled.
Both directions meet in scientific agents that reason like scientists.
KeplerAgent~\cite{yang2026kepler}, an LLM agent for equation discovery, calls symmetry discovery as a \emph{tool} instead of training a model for it, which gives higher symbolic accuracy and more robustness to noise.
Related agents ground LLMs in simulations with adaptive tool use~\cite{lyu2025adapting}, reason about weather~\cite{varambally2026zephyrus}, and combine informal and formal reasoning for theorem proving~\cite{varambally2026hilbert}.

\emph{Outlook.}
Several challenges stand out.
First, \emph{verification}: agents will increasingly propose non-obvious hypotheses and experiments, so we need principled verifiers against physical constraints, calibrated uncertainty, and formal guarantees.
Second, \emph{imperfect structure}: real systems often do not have perfect symmetries, and methods must learn how much structure to impose and discover it in high-dimensional, partially observed data.
Third, \emph{physics of learning}: the conservation-law view should extend to large transformers and foundation-model training, giving interpretable and more efficient optimization.
Fourth, \emph{infrastructure}: multiscale foundation emulators, benchmarks that measure discovery, open data and code, and fast, low-latency deployment of physics-structured models alongside instruments and simulators.
Over the next 5--10 years, we expect scientific agents to close the loop of hypothesis, simulation, experiment, and proof.
Physics will constrain what they may propose, and their behavior will in turn be explained by physics.

\subsection{SIDERIUS: Resource-aware multi-agent system for automated machine learning}
\label{sec:talk125}
\contribauthors{\textbf{Yue Ma}}
SIDERIUS is an open-source multi-agent framework for long-horizon automated machine learning in science~\cite{ma2026siderius}.
It provides contract-defined, composable capabilities that can be orchestrated by human experts, deterministic workflows, or LLM-based agents.
The framework integrates scientific evaluation and resource-aware exploration, aiming to produce scientifically valid models rather than simply maximizing numerical scores.
On the TIDMAD dark-matter time-series benchmark, SIDERIUS achieved a 63.8\% valid-model proposal rate, compared with 1.6\% for a general-purpose coding agent using the same underlying GPT model.
The framework is publicly available at \url{https://github.com/yuema137/SIDERIUS}.

Looking ahead over the next 5--10 years, we envision scientific agents evolving from automated ML assistants toward autonomous collaborators capable of conducting end-to-end, long-horizon scientific research.
Three major challenges remain.
First, \textit{scientific reliability} requires evaluation protocols that distinguish numerical performance from scientific validity, incorporating physical constraints, robustness, and detection of reward hacking.
Second, \textit{resource efficiency} requires agents to reason about heterogeneous costs, including computation, LLM inference, experiments, and human intervention.
Rather than relying on brute-force exploration, agents must learn when to gather information, conduct experiments, or refine existing solutions.
Third, \textit{long-horizon decision-making} requires reusable action representations, adaptive policies, and mechanisms for maintaining scientific objectives and knowledge across extended research trajectories.

Addressing these challenges will require not only more capable foundation models, but also reliable scientific evaluation, resource-aware decision policies, and closer integration between AI agents and domain scientists.

\subsection{Structured knowledge for operational agents}
\label{sec:talk120}
\contribauthors{\textbf{Jason Mohoney}}

Scientific computing scatters operational knowledge across separate systems and live services.
To find why a data transfer stalled or which software release changed a workflow setting, an operator checks wikis, ticket threads, configuration files, git commits, and live service APIs.
Since February 2026, Archi~\cite{Lugato:2026archi}, our open-source assistant, has supported CMS Computing Operations (CompOps) at CERN by searching internal records and calling read-only live tools.
Plain vector search often fails on these tasks: it misses exact error codes and ticket keys, cuts off long ticket threads, and confuses old documentation with newer fixes.
Reliable answers require bringing these sources together and keeping each record's source and date intact.

Archi combines a deployment's operational sources into one versioned knowledge base.
One reader per source type loads tickets, documentation pages, repository files, code symbols, git commits, and release tags directly.
Each record keeps its original fields (project, status, timestamps, and source), and links between records come from the sources themselves, such as files changed by a commit and ticket citations.
Each rebuild publishes a fixed, numbered version served alongside read-only live tools over the Model Context Protocol (MCP), so multiple agents can read the same data.

Later tests across benchmarks in CMS CompOps, CMS CRAB, and MIT's SubMIT facility~\cite{Acosta:2026submit} measured how the search interface affects answer quality on real user questions.
Access to the knowledge base raised fact recall in CompOps from at most 12\% without tools to 90\%, and to 81\% in CRAB and SubMIT.
For strong models, plain files searched with \texttt{grep} or a read-only shell matched a knowledge graph, and vector search showed no consistent benefit.
Multi-round search, reading whole documents, and read-only live tools made a much larger difference than the search interface.

Three open challenges remain for operational agents in scientific computing over the next five to ten years.
First, knowledge bases go stale as code, hardware, and policies change; facilities need agents that flag contradictions between old documentation and recent tickets or commits, track which guidance is current, and draft updates for human review.
Second, moving from read-only agents to active agents that take actions, such as automated repair, will require strict permissions, clear links to the evidence behind each step, and checks against live services before and after any change.
Third, static private benchmarks age quickly as models and services evolve, so facilities need ongoing fact-level tests drawn from real operational traffic.
Solving these problems will let scientific facilities keep shared operational knowledge current and safely delegate routine repairs to active agents as data volumes and computing complexity grow.

\subsection{Just Furnish Context: Autonomous agents compress the HEP analysis cycle from years to hours}
\label{sec:talk090}
\contribauthors{\textbf{Eric Moreno}, Andrzej Novak, Dolores Garcia, Philip Harris, Samuel Kai Bright-Thonney, and Yiyang Zhao}

An experimental HEP analysis takes years, mostly spent writing code that resembles earlier analyses and needs little physics insight.
We showed that LLM agents can already run this pipeline autonomously~\cite{Moreno:2026mqk}.
Just Furnish Context (JFC) is a deliberately simple framework built on Claude Code: an orchestrator delegates artifact-gated phases to fresh-context subagents, SciTreeRAG~\cite{McGreivy:2025rrz} supplies literature retrieval, and specialized reviewer agents mirror collaboration review.
Statistical requirements (validated backgrounds, signal injection, a 10\% partial unblinding) are hard gates, and one human approval before full unblinding is the only human input, unlike step-by-step supervision~\cite{Electron-PositronAlliance:2026uja}.
Most of the gain came from injecting expert knowledge into the specification.

\begin{figure}[tb]
\includegraphics[width=\columnwidth]{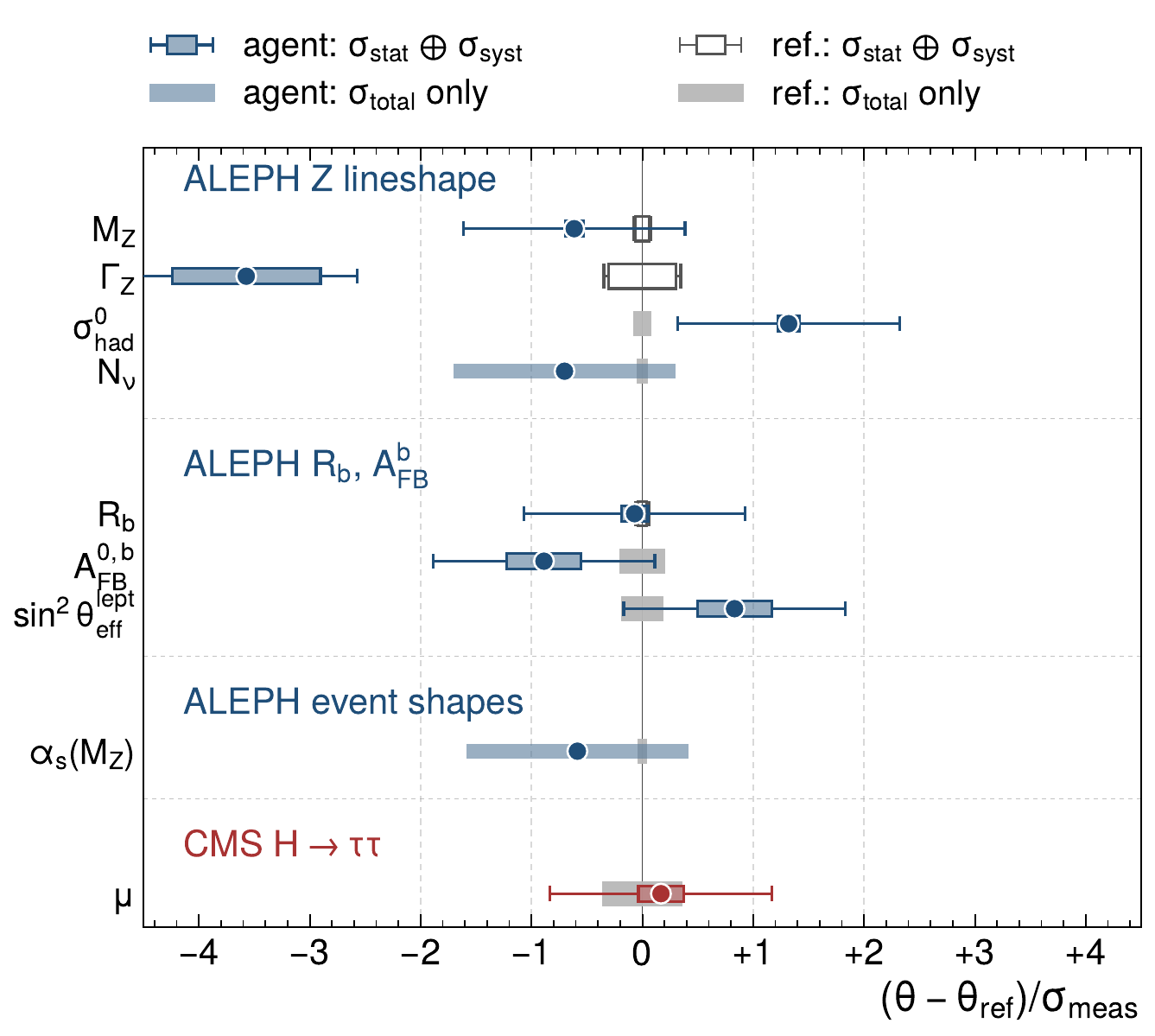}
\caption{\label{fig:talk090}Agent-produced measurements on ALEPH and CMS open data versus published references, in units of the agent's total uncertainty.
Adapted from Ref.~\cite{Moreno:2026mqk}.}
\end{figure}

From a short prompt, JFC produced electroweak, QCD, and Higgs measurements on ALEPH, DELPHI, and CMS open data in roughly ten hours each.
Eight of nine scalar results agree with published values within $2\sigma$ (Fig.~\ref{fig:talk090}), with larger uncertainties.
The CMS Run~1 $H\to\tau\tau$ signal strength, $\hat{\mu}=1.20\pm1.13$, is consistent with the published $\mu\tau_\mathrm{h}$ value of $1.01\pm0.41$.
The primary Lund jet plane density in ALEPH $Z$ decays is, to our knowledge, the first such measurement in $e^+e^-$ collisions and the first novel HEP measurement produced autonomously by an AI agent.

Quality rose with each harness revision and model generation, but open problems remain.
Agents diagnose issues correctly yet defer fixing them; plausible-looking analyses can hide subtle errors; instructions in long contexts get ignored; and outputs vary between runs, so a single run is an anecdote.
The strongest models are closed and costly.

Over the next 5--10 years, as implementation cost falls by orders of magnitude, the bottleneck shifts from coding to physics ideas and human review bandwidth.
This calls for end-to-end benchmarks on real data with known answers, run as ensembles; collaboration rules for disclosure and accountability; and affordable or open-weight models.
For fast ML, we expect agents in the slow loop and neural networks in the fast loop.
JFC's statistical gates map onto hardware gates: an agent driving hls4ml~\cite{Duarte:2018ite} synthesis can iterate until latency, initiation interval, and FPGA resource use fit the budget.
We propose a benchmark: given a model, a budget, and a target device, produce a passing bitstream, scored on resources and accuracy.

\subsection{From fast inference to intelligent instruments: AI across the life cycle of scientific instrumentation}
\label{sec:talk113}
\contribauthors{\textbf{David W. Miller}}

The entire life cycle of scientific instrumentation---from conception to design, deployment, operation, and ultimately discovery---is becoming not only \textit{faster} but also more \textit{intelligent}.
Models that interpret sensor data can represent the physics of the measured system in their architecture, the instrument can be optimized against the scientific objective rather than a proxy, and it can adapt to what it measures while it measures it.

\emph{Design.}
Building known symmetries into the model reduces its size and its appetite for training data.
PELICAN, a permutation-equivariant and Lorentz-invariant network for jet tagging, matches or exceeds general-purpose architectures with one to two orders of magnitude fewer parameters~\cite{PELICAN2022, PELICANJHEP2024, Bogatskiy:2023fug}, which puts symmetry-aware models within FPGA and AIE resource budgets for trigger applications.

\emph{Optimization.}
Differentiable models of the readout and selection chain allow choices that were historically fixed by hand, such as quantization, thresholds, and data formats, to be optimized against the physics objective~\cite{ClarkeHall:2026Triggers}, as discussed in Sec.~\ref{sec:talk012}.
Bayesian optimization reduces the tuning and characterization of a sensor from a manual scan to an automated campaign, thereby reducing the time required from weeks to hours~\cite{Cuevas-Zepeda:2025kmt}.

\begin{figure}[tb]
	\includegraphics[width=\columnwidth]{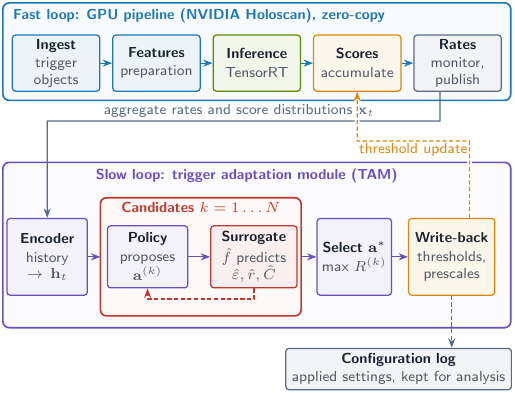}
	\caption{\label{fig:talk113}Two-loop architecture design for an adaptive (self-driving) trigger.
	In the fast loop, trigger objects are processed in GPU memory by an NVIDIA Holoscan pipeline that prepares features, runs inference, accumulates anomaly scores, and publishes rates.
	In the slow loop, the trigger adaptation module (TAM) encodes the recent history of aggregate rates and score distributions; a policy proposes candidate threshold and prescale changes, a learned surrogate predicts the efficiency, rate, and cost of each, and the selected configuration is written back to the fast loop and logged for use in analysis.
	The problem formulation and benchmark are described in Refs.~\cite{Emami:2026zhi, Ding:2026rza}.}
\end{figure}

\emph{Operation.}
Trigger menus are static and hand-tuned, yet detector conditions drift during every LHC fill.
Threshold and prescale adaptation can be cast as a sequential decision problem and studied with an ecosystem of simulated streams and open data~\cite{Emami:2026zhi, Ding:2026rza}.
The target architecture has two loops: a fast inner loop in which learned models run on the trigger-object stream, and a slow outer loop in which a controller updates thresholds and prescales once per luminosity block (Fig.~\ref{fig:talk113}).
For the inner loop, A-GHOST, developed with R.~Gurunathan, C.~Burdick, and A.~Thompson of NVIDIA, is a laboratory proof of concept that streams trigger-level data into GPU memory at 40--100\,Gb/s with a 95th-percentile inference latency of 0.118\,ms~\cite{Xiotidis:2026dqk} (see also Sec.~\ref{sec:talk009}).

\emph{Open challenges.}
The hardest problems are in the operation stage.
A system under closed-loop control cannot be fully characterized from the data it records, because the controller shapes those data.
Two consequences follow.
First, evaluation of a learned controller must be strictly causal, with each action committed before the data it governs arrive, and it must be compared against a matched classical feedback controller rather than against a static menu.
Second, a fraction of the bandwidth must remain under fixed, reference selections so that efficiencies can still be measured.
Physics analyses must also be able to integrate over a changing selection, which requires recording every applied configuration with the data.
Finally, the stages of the life cycle share no common interfaces: a model designed with built-in symmetry, compiled to a hardware budget, and adapted in operation passes through three separate toolchains.

\emph{Outlook.}
Over the next 5--10 years, we expect stability criteria for learned controllers analogous to gain and phase margins, causal closed-loop benchmarks with classical baselines, and the first adaptive loop on a running experiment, introduced alongside the nominal trigger rather than in place of it.
The longer-term goal is an instrument that learns while it measures, so that what we learn from operating it shapes the next run.

\subsection{Beyond fast inference: Toward adaptive scientific systems}
\label{sec:talk107}
\contribauthors{Adam Thompson, Andrew Whitbeck, David W. Miller, Matthew R. Walter, \textbf{Nhan Tran}, and Ramya Gurunathan}

\noindent
\paragraph*{Summary.}

Scientific ML has become very fast at inference, model compression, and edge deployment, yet most experiments remain open-loop.
Scientists still interpret results, recalibrate instruments, update models, and adjust control strategies.
The session's vision is a closed loop.
Streaming measurements update state estimates, surrogate models make rapid predictions, digital twins track the experiment, optimizers choose the next action, and embedded controllers act in real time.
The approach applies to trigger systems, quantum control, accelerator tuning, fusion and plasma control, autonomous labs, and microscopy.
The aim is to move intelligence from a stand-alone inference step into the sensing and control loop itself, so that instruments improve their own performance and respond to changing conditions.
The session also set out to build a shared vocabulary and begin a community roadmap.\footnote{Session abstract: \url{https://indico.cern.ch/event/1654479/contributions/7188977/}}

Robotics has long worked on the same problem: a system must act and adapt in a world it cannot fully simulate, and trial-and-error learning is often unsafe or infeasible.
The robotics themes most relevant to scientific instruments were:
\begin{itemize}[itemsep=0pt]
  \item adapting versus fine-tuning foundation models;
  \item learned surrogate (``world'') models as a route to better generalization;
  \item sensor fusion and estimation for combining data of differing modality and quality;
  \item benchmarking;
  \item safe deployment during adaptation.
\end{itemize}
These parallel the challenges in accelerator control.

\begin{figure}[tb]
\includegraphics[width=\columnwidth]{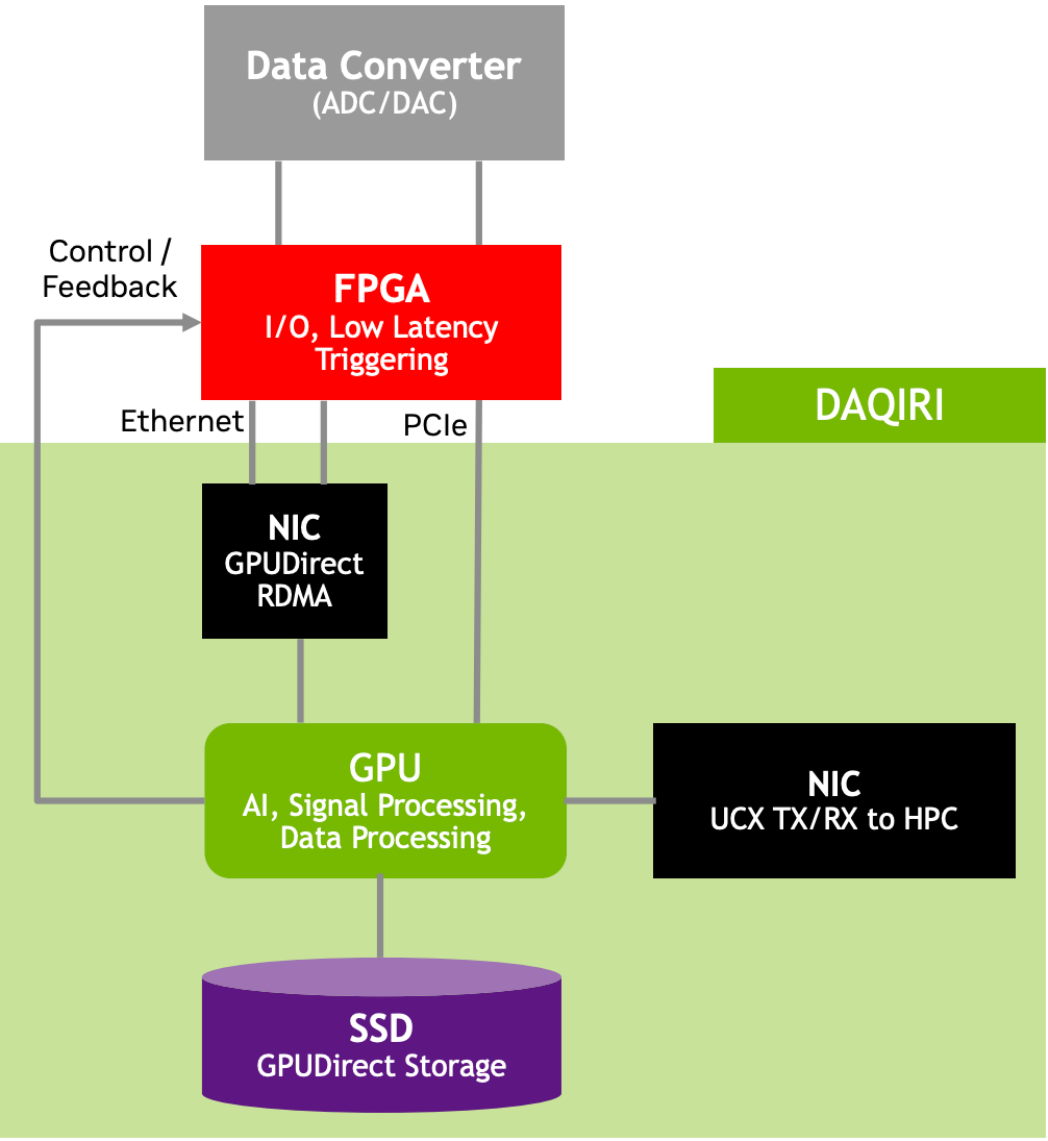}
\caption{\label{fig:talk107}Example of AI-native heterogeneous hardware architecture with high bandwidth, low latency, and feedback.}
\end{figure}

Edge supercomputing, presented through NVIDIA's DAQIRI, addresses the hardware side.
Next-generation instruments produce data faster than people can inspect them, so computation has to move to the point of readout.
An ``AI-native'' DAQ architecture streams detector data from the front-end electronics directly into GPU memory over Ethernet (GPUDirect/RDMA) and keeps AI in the loop (Fig.~\ref{fig:talk107}).
Software-defined processing replaces fixed hardware paths.
Platforms range from embedded modules to data-center-class systems, and benchmarks show near line-rate transfers at 100\,Gb/s with no dropped packets.
Presented applications show the loop closing:
\begin{itemize}[itemsep=0pt]
  \item a trigger-level analysis path over the roughly 99\% of the LHC collision stream that is never stored, pointing toward a self-driving trigger;
  \item real-time signal detection in radio astronomy;
  \item live fusion diagnostics that feed a digital twin during the shot rather than after it.
\end{itemize}

\noindent
\paragraph*{Outcomes.}

\begin{itemize}[itemsep=0pt]
  \item \textbf{Data and validation:} A practical gap raised was connecting data from construction and commissioning into operations.
  This is closely tied to the difficulty of integrating multimodal telemetry, which is a major pain point for building adaptive instruments.
  Adaptive systems need data curation against validation data from other sources, and real-time validation.
  \item \textbf{Open technical problems:} Safety, robustness, reproducibility, and scientific trust under continuous adaptation remain open.
  One concrete example is how to compute trigger efficiency for a self-driving trigger when distributions shift.
  \item \textbf{Evaluation:} The community needs shared benchmarks and measures of generalizability, plus a reference architecture for future intelligent instruments.
\end{itemize}

\section{Community infrastructure and benchmarks}
\label{sec:community}
\sectionleads{Benedikt Maier and Jan-Frederik Schulte}

The widespread adoption of fast ML in science depends on shared infrastructure spanning software, datasets, hardware, computing resources, and sustained community support.
Open-source deployment tools and training activities already enable researchers to translate models into implementations.
In addition, community benchmarks and datasets can provide ways to evaluate performance and implementation efficiency.
Accessible data-acquisition platforms and shared accelerator facilities extend these capabilities to groups with different technical expertise and resources.
The contributions in this section illustrate this emerging ecosystem, from hls4ml tutorials and the COLLIDE-2V challenge to STRIDE, KrIO, Voyager, and the Fast ML Research Foundation.

Over the next five to ten years, a central challenge is to connect and sustain these efforts as models, hardware, and scientific requirements evolve.
Priorities include reproducible benchmarks that jointly assess scientific performance and computing constraints; documented datasets that support studies across tasks, devices, and toolchains; and reusable deployment workflows.
Progress will also depend on reducing the expertise and cost required to access these capabilities, while addressing the growing maintenance burden of supporting diverse platforms.
Dedicated software engineering, continued education, and durable institutional and industry partnerships are therefore integral to the roadmap.
Milestones should include maintained reference implementations, reproducible comparisons across hardware platforms, and adoption across scientific domains, supported by community structures that preserve expertise and continuity beyond individual projects.

\subsection{hls4ml tutorial and developers forum}
\label{sec:talk079}
\contribauthors{Javier Duarte, \textbf{Georgios Flengas}, \textbf{Marius Snella K{\"o}ppel}, Jovan Mitrevski, Benjamin Ramhorst, Jan-Frederik Schulte, and Chang Sun}

For the deployment of ML models with strict requirements on latency and computing resources, FPGAs have emerged as a preferred hardware platform, as they offer low-level hardware control and easy reprogrammability.
However, deploying models on these devices requires expert knowledge of dedicated programming techniques, such as HLS.

As a solution to this, hls4ml~\cite{Duarte:2018ite,Schulte:2025mai} enables conversion of models from most standard ML libraries, such as Keras~\cite{chollet2015keras} and PyTorch~\cite{torch}, into optimized HLS code that can be synthesized using industry-standard tools such as AMD Vivado/Vitis HLS, Siemens Catapult HLS, or Altera HLS.
Many common model types, such as MLPs, CNNs, recurrent neural networks, and some versions of GNNs and transformers, are supported.
To meet the required latency and resource budgets, model compression techniques such as QAT and pruning are essential.
The hls4ml library supports most QAT libraries, such as QKerasV3~\cite{qkerasv3}, HGQ~\cite{hgq}, and PQuantML~\cite{Niemi:2026rha}.

This tight integration with the growing community infrastructure is one of hls4ml's greatest strengths and is emphasized in the frequent tutorials given at community events.
These tutorials cover the full hls4ml model conversion pipeline, from training small example models to converting them into HLS code and running HLS synthesis to obtain FPGA resource estimates.
Model compression with tools such as QKerasV3 and HGQ and its impact on inference performance on FPGAs are also discussed.

Different vendors' HLS tools are supported by hls4ml to varying degrees in terms of feature set and maturity of the generated HLS code.
Recently, this has been supplemented with support for open-source HLS frameworks such as Google XLS~\cite{google_xls} and PandA-bambu~\cite{Ferrandi:2022}.
The growing number of supported HLS frameworks also increases the maintenance burden.
A key challenge for the future will therefore be continued community engagement to motivate existing and new collaborators.
The flexibility of the tool might also be improved by LLM-guided code generation instead of fixed HLS templates.
Other avenues of development include designs that are reprogrammable at runtime and multi-FPGA designs.

\subsection{COLLIDE-2V challenge: Edge AI and foundation model development for high-energy physics}
\label{sec:talk088}

\contribauthors{Abhijith Gandrakota, Alexander Tapper, Arianna Cox, \textbf{Benedikt Maier}, Christopher Edward Brown, David Shih, Dimitrios Danopoulos, Donatella Genovese, Ellison Scheuller, Eric Moreno, Javier Duarte, Jennifer Ngadiuba, Joosep Pata, Lauri Laatu, Leo Rozanov, Maciej Mikolaj Glowacki, Maurizio Pierini, Philip Harris, Philip Ploner, Sebastian Dittmeier, Sioni Paris Summers, Thea Aarrestad, and Zhiqiang Que}

The planned COLLIDE-2V community challenge aims to establish a common framework for evaluating machine learning across real-time event selection and offline analysis at the LHC.
Its foundation is a large-scale simulated collision dataset spanning SM and BSM processes under HL-LHC conditions, obtained with an approximate model of the CMS detector and reconstruction~\cite{deFavereau:2013fsa}.
A defining feature is the paired reconstruction of each collision in two detector views: an offline reconstruction and a coarser representation reflecting the information available to the L1 trigger.
These pairs provide a controlled setting for studying how reduced detector information affects physics performance, and whether knowledge learned offline can improve inference at the edge through transfer learning, self-supervised pretraining, or teacher--student distillation.

The challenge program is being developed around complementary physics and deployment objectives.
Candidate tasks include jet and event classification, anomaly detection, and regression of event observables such as missing transverse momentum, with extensions to generative modeling and robustness under changing detector conditions.
A central research direction is to assess whether broadly pretrained representations offer measurable advantages over task-specific models, particularly when labeled training samples are limited or evaluation involves previously unseen processes. %

For fast ML, the online tracks will make hardware feasibility an explicit part of evaluation, combining physics performance with microsecond-scale inference latency and bounded FPGA resource usage.
This will enable systematic comparisons of the trade-offs introduced by model architecture, quantization, compression, and firmware implementation.
Shared data splits, reference models, reproducible data access, and held-out evaluation are envisaged to support meaningful comparisons across submissions.
The objective is a standardized community benchmark that connects advances in representation learning to deployable algorithms.
Success would be measured by reproducible gains in physics sensitivity and transferability within realistic computing constraints, providing evidence to guide future trigger and reconstruction strategies.

\subsection{STRIDE: An automated design space exploration workflow for generating AI training datasets from hierarchical mathematical kernels}
\label{sec:talk072}
\contribauthors{\textbf{Angelos Ioannou}, Fabien Chaix, Doru Thom Popovici, Mario Vega, Tan Nguyen, \textbf{Giuseppe Di Guglielmo}, Benjamin Hawks, Aaron R. Young, Xiaokun Yang, Dania Mosuli, Nhan Tran, and \textbf{John Shalf}}

\begin{figure}[tb]
    \centering
    \includegraphics[width=0.43\columnwidth]{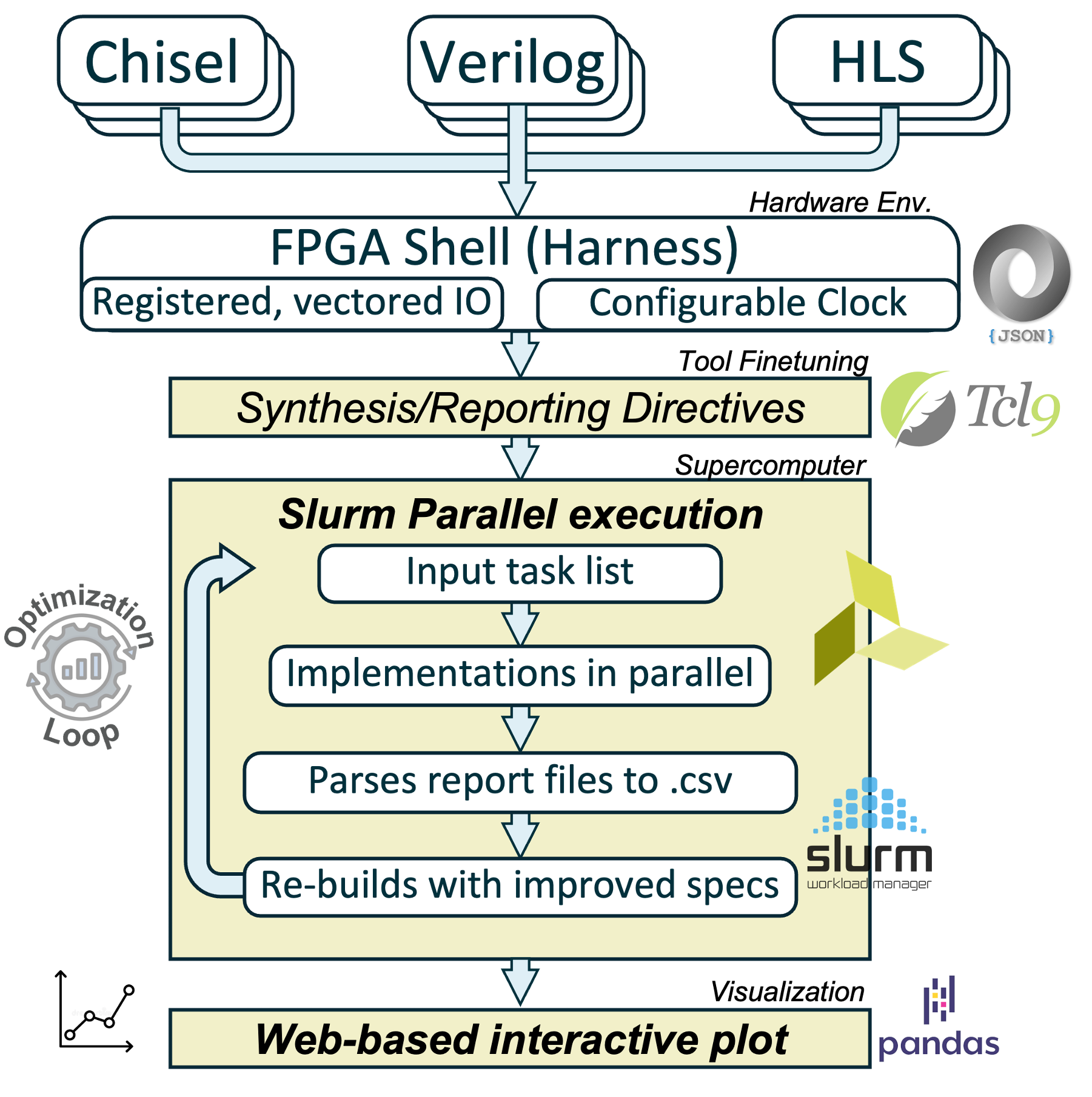}
    \hfill
    \includegraphics[width=0.54\columnwidth]{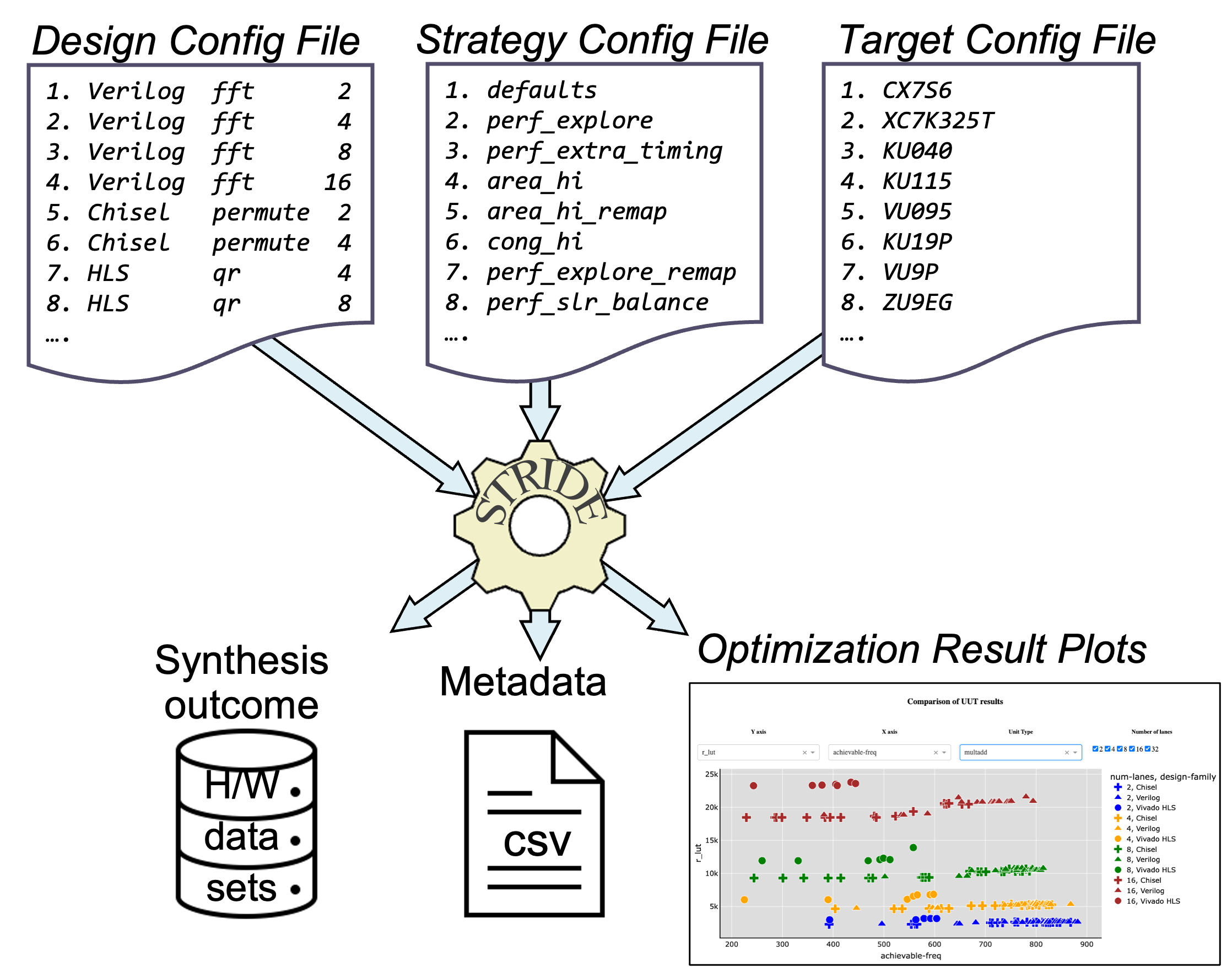}
    \caption{\label{fig:two-figures}STRIDE's iterative hardware generation flow (left) and the ingestion of kernels and parameters into full implementations and metadata (right).}
\end{figure}

STRIDE (Synthesis Tool for Rapid Integrated Design Engineering)~\cite{talk72_fastML26} automates the construction of FPGA implementation datasets from hierarchical mathematical kernels.
Building on a methodology for comparing hardware designs~\cite{talk72_arXiv25,talk72_fpga26}, STRIDE expresses GEMM, streaming fast Fourier transforms, and QR factorization as compositions of reusable primitives.
Parameters such as streaming width, precision, and pipeline depth expose implementation choices at each level.
STRIDE ingests RTL and configuration files, drives AMD Vivado synthesis and implementation across primitive parameters, FPGA targets, and tool strategies, and extracts resource utilization, timing, and failure labels, among other metrics.
STRIDE runs on the Perlmutter supercomputer at NERSC, spawning parallel jobs, reusing synthesized netlists, and checkpointing progress.
Figure~\ref{fig:two-figures} shows the iterative hardware generation flow (left) and the mapping from kernel configurations to implementations and metadata (right).

The growing dataset contains approximately 100\,000 fully implemented designs across primitives and composed kernels.
Each data point retains its hierarchy, parameter settings, FPGA target, and tool configuration alongside implementation results.
This combination of structural metadata and implementation outcomes makes the dataset well suited to training surrogate models for resource and timing prediction, feasibility assessment, and design-space pruning.

Looking forward, priorities are extending coverage to additional scientific kernels, devices, and toolchains, and establishing reproducible evaluation protocols.
Holding out entire kernels, FPGA families, and tool versions will be essential to measure generalization.
Preserving raw tool reports, constraints, and failure annotations is equally important for comparing datasets and interpreting predictions.

\subsection{KrIO: Standardized hardware for accelerated science}
\label{sec:talk057}
\contribauthors{\textbf{Noah Paladino}, Amitav Mitra, and Philip Harris}

The past few years have seen a rise in the adoption of low-latency machine learning techniques in data collection and processing across various domains.
While this rise in usage yields significant progress, there are some notable barriers to adoption in many fields.
In particular, the lack of a standardized, flexible, and scalable hardware platform on which to run these accelerated algorithms at the data acquisition stage makes such algorithms difficult to implement in fields where custom electronics are less common.
As for existing off-the-shelf options, most FPGA manufacturers provide a few development kits to demonstrate device capabilities, but the majority of these lack the raw inputs necessary to cost-effectively build custom data acquisition systems.

\begin{figure}[tb]
\includegraphics[width=0.8\columnwidth]{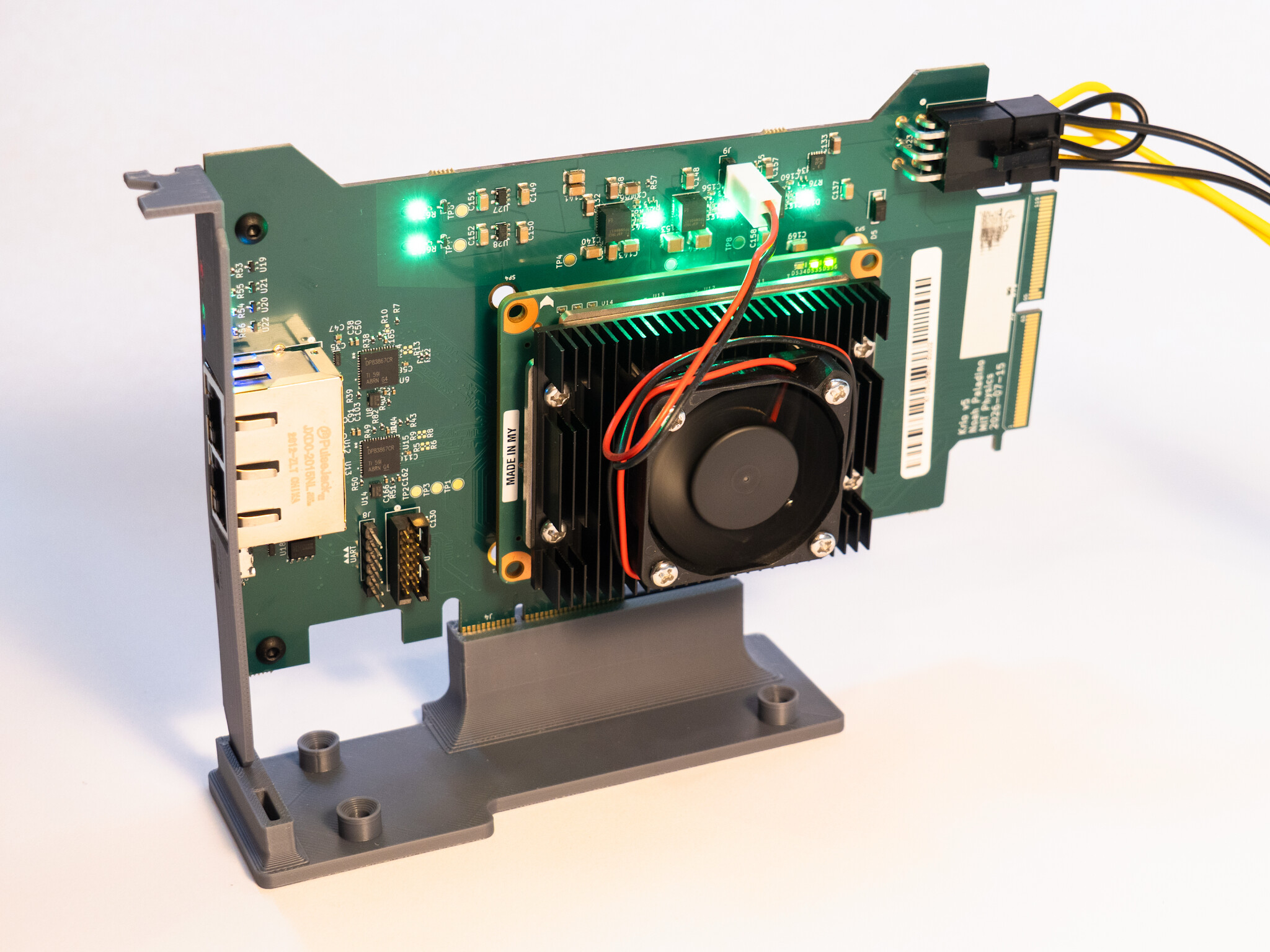}
\caption{\label{fig:talk057}The KrIO board running on its own with a 3D-printed PCIe bracket and powered by a standard ATX computer power supply.}
\end{figure}

We present the KrIO platform as a potential solution to this issue.
KrIO is a low-cost and high-throughput FPGA platform centered around the AMD Kria K26 System-on-Module (Fig.~\ref{fig:talk057}).
This provides each KrIO board with four application processing cores and two real-time cores, as well as a powerful FPGA fabric and 4\,GB of memory.
The KrIO platform allows for simple adoption of semi-custom data acquisition systems that are able to integrate low-latency neural network inference via hls4ml, without requiring advanced hardware engineering design.
High-speed, flexible, low-cost readout is provided via 68 single-ended and 5 differential digital general-purpose input/output endpoints with the option to transfer data over two Gigabit Ethernet ports or four lanes of PCIe connectivity.
Power is provided by the +12\,V rail of a standard ATX computer power supply to reduce cost and complexity for larger-scale installations.
Up to four KrIO boards can fit in a standard computer chassis, or the 3D-printable PCIe bracket can be removed and the boards slid into a more traditional card rack with a custom backplane.
Application development is accelerated by hls4ml and AMD's robust existing ecosystem.
KrIO makes it possible to build a high-performance data acquisition system with integrated real-time ML/AI on a budget for experiments of all sizes.

\subsection{AI applications porting, running, and scalability analysis on Voyager, an AI-focused Intel/Habana Gaudi processor-based supercomputer}
\label{sec:talk074}
\contribauthors{Amit Majumdar, \textbf{Javier Hernandez Nicolau}, \textbf{Madhusudan Gujral}, and \textbf{Mahidhar Tatineni}}

The past few years have witnessed explosive growth across ML and AI.
At the forefront of this expansion are generative AI models, fueled by novel transformer architectures.
However, hosting and running inference with these models requires complex accelerator hardware produced by a select group of vendors.
As the demand has surged across both academia and industry, the need for dedicated, scalable AI clusters has become critical.
To alleviate hardware bottlenecks and democratize access to cutting-edge accelerators, the National Science Foundation (NSF) issued solicitations for Category II cluster awards.

\begin{figure}[tb]
    \includegraphics[width=\columnwidth]{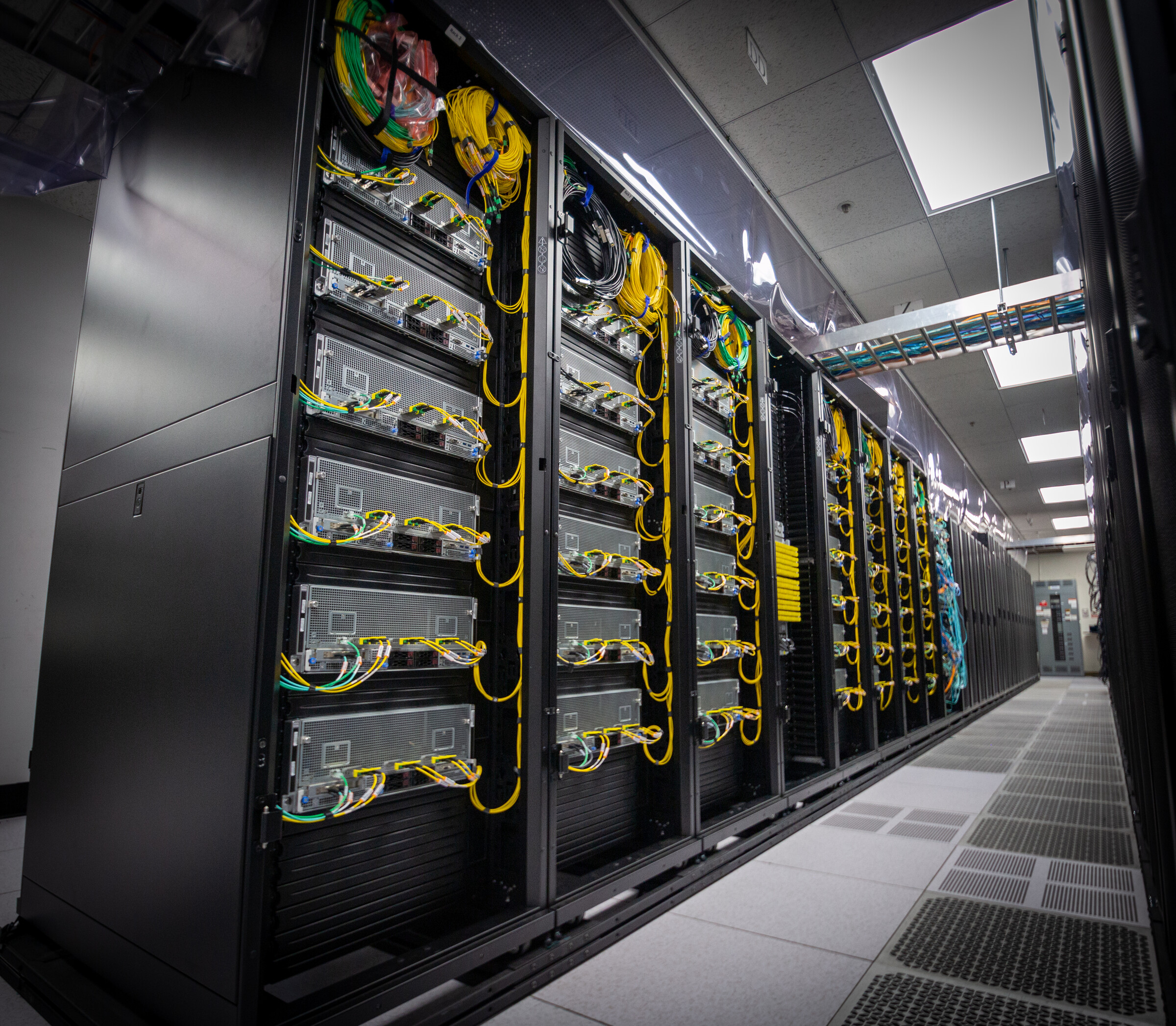}
    \caption{\label{fig:talk074} Voyager, an HPC system designed for AI workloads, at the San Diego Supercomputer Center.}
\end{figure}

In response to this initiative, the San Diego Supercomputer Center (SDSC) deployed Voyager~\cite{voyager_pearc23}, an NSF-funded Category II HPC system (Fig.~\ref{fig:talk074}).
Designed specifically as an exploratory testbed and production resource, Voyager gives researchers, educators, and students open access to innovative AI hardware tailored for deep learning workflows.

The core architecture of Voyager features 42 compute nodes, each equipped with eight second-generation Intel Gaudi accelerators explicitly engineered to accelerate deep learning training and inference.
A large number of projects from different scientific domains have taken advantage of the Intel Gaudi accelerators on Voyager, in areas such as particle physics~\cite{Pata:2023rhh}, brachytherapy dose prediction~\cite{Moore2024MP}, and high-energy ultrafast laser optimization~\cite{Nicolau2026aplml}.

During its initial testbed phase, researchers evaluated and optimized a diverse array of AI architectures on the Gaudi system, gaining critical insights into the platform's performance advantages.
Now in its production phase, Voyager provides compute resources to the broader research community through NSF-funded ACCESS and NAIRR allocations, empowering users to scale and accelerate advanced AI workloads.

\subsection{Fast ML Research Foundation}
\label{sec:talk128}
\contribauthors{\textbf{Philip Harris}, \textbf{Thea Aarrestad}, \textbf{Alexander Tapper}, \textbf{Ryan Kastner}, and \textbf{Javier Duarte}}

\begin{figure}[tb]
\includegraphics[width=\columnwidth]{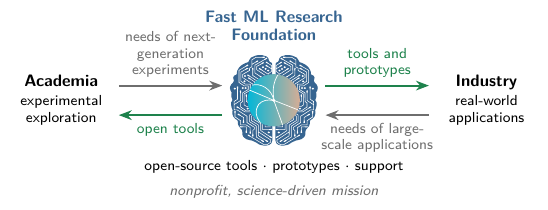}
\caption{\label{fig:talk128}%
The Fast ML Research Foundation (center) links academia and industry by supporting the needs of next-generation experiments and of large-scale applications with open-source tools, prototypes, and support.}
\end{figure}

The Fast ML Research Foundation is a 501(c)(3) nonprofit corporation, incorporated in Delaware in September 2025, whose mission is to build an ecosystem that enables real-time AI for scientific discovery.
Activities previously organized informally across collaborating institutes, such as the annual conference, the community meetings, and the shared software, are now overseen by the Foundation, which links academic research with industry (Fig.~\ref{fig:talk128}).

The purpose of the Fast ML Research Foundation is to cultivate resources in support of the multidisciplinary Fast ML for Science community of domain science, ML, and engineering researchers for the advancement of accelerated and autonomous scientific experimentation.
These resources are used to share, support, and maintain the community's shared research, software tools, and hardware platforms for scientific applications with the highest standards of inclusiveness, openness, accountability, and transparency.

The Foundation pursues this by \emph{connecting researchers} through the annual Fast Machine Learning for Science Conference, a monthly general meeting, regular working-group meetings on hls4ml and on coprocessors and heterogeneous computing, a Slack workspace with more than 2500 members, and resources such as papers, project descriptions, and community examples on its website.
It oversees the \emph{maintenance of community tools} on the Fast ML GitHub organization, including hls4ml~\cite{Duarte:2018ite,Schulte:2025mai}, QONNX~\cite{Pappalardo:2022nxk}, and SuperSONIC~\cite{Kondratyev:2025jfj}, with the aim of providing a stable codebase, user support, and tutorials.
The Foundation also \emph{supports new research directions} by integrating new efficient algorithms, processor technologies such as AIEs and NPUs, and scientific applications into these core tools.
Finally, it \emph{promotes ties to industry} by engaging hardware and design-tool companies as members, sponsors, and collaborators.

The Foundation's voting members are dues-paying institutions from academic or nonprofit and industry sectors, each represented by a delegate.
The delegates elect a Board of Directors of two to seven members for two-year terms, and the Board elects its officers each year.
The current Board has five members: Philip Harris (Chair), Thea Aarrestad (Vice Chair), Alexander Tapper (Secretary), Ryan Kastner (Treasurer), and Javier Duarte (Conference Chair).
Member institutes also form an Advisory Board, which meets quarterly with the Board.
The 22 academic and research institutes that are currently voting members are listed in Table~\ref{tab:talk128}.
The Board also appoints the lead developers of the software on the Fast ML GitHub, who decide commit rights and manage releases.

\begin{table}[tb]
\caption{\label{tab:talk128}Academic and research institutes that are currently voting members of the Fast ML Research Foundation.}
\footnotesize
\begin{ruledtabular}
\begin{tabular}{p{0.47\columnwidth}p{0.47\columnwidth}}
\raggedright California Institute of Technology & \raggedright Norwegian University of Science and Technology \tabularnewline
\raggedright Carnegie Mellon University & \raggedright Pacific Northwest National Laboratory \tabularnewline
\raggedright CERN & \raggedright Purdue University \tabularnewline
\raggedright ETH Zurich & \raggedright Universit\'e de Sherbrooke \tabularnewline
\raggedright Fermi National Accelerator Laboratory & \raggedright University of Bristol \tabularnewline
\raggedright Heidelberg University & \raggedright University of California San Diego \tabularnewline
\raggedright Imperial College London & \raggedright University of Chicago \tabularnewline
\raggedright Karlsruhe Institute of Technology & \raggedright University of Colorado Boulder \tabularnewline
\raggedright Massachusetts Institute of Technology & \raggedright University of Illinois Urbana-Champaign \tabularnewline
\raggedright National Tsing Hua University & \raggedright University of Pennsylvania \tabularnewline
\raggedright Northwestern University & \raggedright University of Washington \tabularnewline
\end{tabular}
\end{ruledtabular}
\end{table}

In its first year, the Foundation focused on registering as a nonprofit, obtaining 501(c)(3) status, and running the conference, funded through registration fees, membership dues, sponsorships, and grant support.
Over the next five to ten years, it aims to grow its institutional and industry membership, fund dedicated software engineers who sustain hls4ml and related packages long term, develop research prototypes into mature open-source tools, and support shared hardware-integration projects, such as low-cost, AI-enabled data acquisition systems built on hls4ml.

The Foundation is embedded within a wider scientific landscape of fast ML for science, encompassing multi-institutional research institutes such as the NSF HDR Institute A3D3 (``Accelerated AI Algorithms for Data-Driven Discovery'')~\cite{a3d3}, research networks such as the COST Action EPIGRAPHY (``Edge Deep Learning for Particle Physics'')~\cite{epigraphy}, and broader European coordination initiatives such as EuCAIF~\cite{eucaif}.
These complementary structures help connect research, training, and infrastructure development across disciplines and regions, reducing duplication of effort and providing routes for project-level advances to become widely adopted and sustainably maintained community resources.

\begin{acknowledgments}

We thank the NSF HDR Institute for Accelerated AI Algorithms for Data-Driven Discovery (A3D3); the Exploring Neural Network Processors for AI in Science and Engineering (Voyager) project at the San Diego Supercomputer Center (SDSC); Leidos; AMD; Intel; Supermicro; CAEN Technologies; and Altera for sponsoring the 7th Fast Machine Learning for Science Conference, and the University of California San Diego for hosting it.
We thank Andrew Schmidt for support and hardware donations and Joseph Melber and Erika Hunhoff for technical discussions on IRONSmith; Mar{\'\i}a Liz Crespo and Maynor Ballina of the Multidisciplinary Laboratory (MLab) at the Abdus Salam International Centre for Theoretical Physics (ICTP) for access to the HyperFPGA cluster used for the KalEdge tutorial; Yeil Kwon for advising the work on stellar convection emulation; and the MicroBooNE Collaboration for making its open data publicly available~\cite{Cerati:2023rtv,MicroBooNE:2022inclusive,MicroBooNE:2022nue}.

Doug Berry, Giuseppe Di Guglielmo, Farah Fahim, Abhijith Gandrakota, Lindsey Gray, Benjamin Hawks, James Hirschauer, Maira Khan, Ron Lipton, Jennifer Ngadiuba, Benjamin Parpillon, Chinar Syal, and Nhan Tran are supported by FermiForward Discovery Group, LLC under Contract No.~89243024CSC000002 with the U.S. Department of Energy (DOE), Office of Science, Office of High Energy Physics (HEP).
Abhijith Gandrakota, Maira Khan, and Jennifer Ngadiuba are also supported by the DOE Office of Science under Award No.~DE-SC0023524 and by Fermilab LDRD L2024-066-1.
The DOE Office of Science supports the ``Designing efficient edge AI with physics phenomena'' Project (DE-FOA-0002705), which funds Abhijith Gandrakota, Maira Khan, Jennifer Ngadiuba, and Chang Sun, and, through the Office of Advanced Scientific Computing Research (ASCR), the ``Real-time Data Reduction Codesign at the Extreme Edge for Science'' Project (DE-FOA-0002501), which funds Javier Duarte, Abhijith Gandrakota, Benjamin Hawks, Jennifer Ngadiuba, and Nhan Tran.
DOE Early Career Research Program awards support Max Michael Cohen and Dylan Sheldon Rankin (HEP, DE-SC0025324), Jennet Dickinson and Benjamin Weiss (DE-SC0026236), Javier Duarte (HEP, DE-SC0021187), Benjamin Hawks and Nhan Tran (DE-0000247070), and Gian Michele Innocenti (DE-SC0026323).
Further DOE Office of Science awards support Zihan Zhao and Javier Duarte (HEP, DE-SC0009919); Tae Min Hong, Rajat Gupta, and Sergey Alexander Scoville (DE-SC0007914); Jannicke Pearkes, Ricardo Silvestre, and Keith Ulmer (DE-SC0010005); Yongbin Feng (HEP, DE-SC0015592); Chang Sun (HEP, DE-SC0011925); Mark S. Neubauer (HEP, DE-SC0023365); Mark S. Neubauer and David Jiang (HEP, DE-SC0015655); and Amit Ranjan Trivedi and Corrinne Mills (DE-SC0023715, 482662/EB645).
The work in Sec.~\ref{sec:talk100} was supported in part by the DOE Office of Science, Office of Nuclear Physics, under Award No.~DE-SC0011088.
Sagar Addepalli, Prajita Bhattarai, Abhilasha Dave, Qibin Liu, and Julia Gonski are supported by the DOE under Contract No.~DE-AC02-76SF00515.
Giuseppe Di Guglielmo and Benjamin Parpillon are supported by the DOE Office of Science, HEP and ASCR, as part of the Co-design and Heterogeneous Integration in Microelectronics for Extreme Environments (CHIME) Microelectronics Science Research Center (DOE Lab Announcement No.~LAB 24-3320), and Aaron R. Young is partially funded by the VIAS Project of CHIME.
Giuseppe Di Guglielmo and Lindsey Gray are partially supported by the DOE project ``HAAI: Designing Smart Detectors with a ML-to-Silicon Platform'' (LAB 24-3305).
Benjamin Hawks and Nhan Tran are also supported by the DOE BIA Microelectronics Science Research Center and the Transformational Model Consortium.
Jason Weitz is supported by a Western Advanced Training for Computational High Energy Physics (WATCHEP) fellowship sponsored by the DOE Office of Science, HEP, under Award No.~DE-SC0023527.
Dmitry Kondratyev and Mia Liu are supported by the U.S. CMS Software and Computing Operations Program under the U.S. CMS HL-LHC R\&D Initiative.
Angelos Ioannou, Doru Thom Popovici, Mario Vega, Tan Nguyen, Xiaokun Yang, Dania Mosuli, and John Shalf were supported by the DOE Office of Science, ASCR, under Contract No.~DE-AC02-05CH11231, ASCR Competitive Portfolios for Computer Science, and the DOE Genesis Mission.
The DOE Genesis Mission also supports the development of SIDERIUS (Award No.~DE-SC0026807) and Amit Ranjan Trivedi (through Argonne National Laboratory Subcontract No.~6F-60178).
Frederic T. Chong is supported in part by the DOE ASCR Accelerated Research for Quantum Computing Program.
Joseph D. Osborn was supported by the Laboratory Directed Research and Development Program at Brookhaven National Laboratory (LDRD 25-045 and LDRD 27-025), which is operated and managed for the DOE Office of Science by Brookhaven Science Associates under Contract No.~DE-SC0012704.
Aaron R. Young is supported by UT-Battelle, LLC and has authored this manuscript under Contract No.~DE-AC05-00OR22725 with the US Department of Energy.
By accepting the article for publication, the publisher acknowledges that the US government retains a non-exclusive, paid-up, irrevocable, worldwide license to publish or reproduce the published form of the manuscript or allow others to do so, for US government purposes.
The DOE will provide public access to these results in accordance with the DOE Public Access Plan (\href{http://energy.gov/downloads/doe-public-access-plan}{link}).

The NSF supports A3D3 under Cooperative Agreement No.~PHY-2117997, which funds Yuan-Tang Chou, Deep Chatterjee, Miles Cochran-Branson, Javier Duarte, Shitij Govil, Bhavya Gupta (through its post-baccalaureate fellowship program), Philip Harris, Shih-Chieh Hsu, David Jiang, Erik Katsavounidis, Pan Li, Mia Liu, Siqi Miao, Mark S. Neubauer, Christina Reissel, Benedikt Riedel, Jack Patrick Rodgers, Jan-Frederik Schulte, David Schultz, Kyungseop Yoon, and Zihan Zhao, as well as the development of hls4ml.
Further NSF awards support Siqi Miao, Shitij Govil, and Pan Li (IIS-2435957); Deep Chatterjee, Bhavya Gupta, Philip Harris, Erik Katsavounidis, Christina Reissel, and Kyungseop Yoon (PHY-2309200 to the LIGO Laboratory); Christina Reissel (the NSF Institute for Artificial Intelligence and Fundamental Interactions, PHY-2019786); Ben Carlson and Isaiah Conway (PHY-2209370); Karri Folan Di Petrillo and Eliza Howard (CAREER, 2443370); Morris Swartz (PHY-2012584); Corrinne Mills and Danush Shekar (PHY-2513237); Amit Ranjan Trivedi (2046435); Seokju Chung and Georgia Karagiorgi (OAC-2209917); David W. Miller (PHY-2310094); Javier Hernandez Nicolau, Mahidhar Tatineni, Madhusudan Gujral, and Amit Majumdar (Office of Advanced Cyberinfrastructure, 2005369); Rose Powers (Graduate Research Fellowship Program, DGE-2444107); Rayan Saab (DMS-2410717); Rose Yu (2205093, 2146343, 2134274, and 2441832); Mark S. Neubauer, David Jiang, and the development of hls4ml (POSE Phase II, 2303700); and Frederic T. Chong (the STAQ project, PHY-2325080, and the Quantum Leap Challenge Institute for Hybrid Quantum Architectures and Networks, 2016136).
Chang Sun acknowledges the NSF ACCESS allocation PHY240298.
Any opinions, findings, and conclusions or recommendations expressed in this material are those of the authors and do not necessarily reflect the views of the NSF.

Rose Yu is also supported by the U.S. Army Research Office under Army-ECASE Award No.~W911NF-07-R-0003-03, the DOE Office of Science, the Advanced Research Projects Agency for Health (ARPA-H) under program ARPA-H-SOL-24-101, the Intelligence Advanced Research Projects Activity (IARPA) HAYSTAC Program, and the U.S. Centers for Disease Control and Prevention (CDC) under CDC-RFA-FT-23-0069.
Susanne F. Yelin and Andi Gu acknowledge support from the Defense Advanced Research Projects Agency (DARPA) through the MeasQuIT program (Grant No.~HR0011-24-9-0359).
The development of hls4ml is also supported by DOE ASRSP GCFA Grant ID SP0062070.
Zihan Zhao and Javier Duarte are supported by the Research Corporation for Science Advancement under Grant No.~CS-CSA-2023-109, and Javier Duarte also by the Alfred P. Sloan Foundation under Grant No.~FG-2023-20452.
Aaron Wang and Danush Shekar are supported by the Visiting Scholars Award Program of the Universities Research Association.
Karri Folan Di Petrillo, Benjamin Ryan Roberts, Benjamin Rosser, and Daniel Abadjiev are supported by the Simons Foundation through award SFI-MPS-T-MPS00010555, and Karri Folan Di Petrillo also by the Neubauer Family Assistant Professor Program.
Tsz Ngong You and Ryan Michaud are supported by the University of Chicago's Quad Undergraduate Research Scholar program and the Jeff Metcalf Internship program, and Deniz Yilmaz by the Office of the Vice Provost for Undergraduate Education at Stanford University.
Pritam Singh was supported by the Jayne and Glenn Milburn Fellowship of the Graduate School and by the Department of Physics at Wichita State University for travel to the conference.
Siqi Miao, Shitij Govil, and Pan Li are supported by the Georgia Institute of Technology IDEaS Cyberinfrastructure Awards and the NVIDIA Academic Award, and David W. Miller by the NVIDIA Academic Grant Program.
Kyungseop Yoon and Christina Reissel were supported by the MIT Generative AI Impact Consortium project ``Building a Time Series Foundation Model to Listen to the Universe'', and Kyungseop Yoon in part by the Henry W. Kendall (1955) Fellowship Fund.
Frederic T. Chong is also supported in part by the IBM--UChicago Quantum Collaboration.
The development of IRONSmith is supported in part by a gift from AMD.

Lauri Laatu is funded by the UK Science and Technology Facilities Council (STFC) under Grant No.~ST/W000636/1, and Benedikt Maier acknowledges support from the STFC Ernest Rutherford Programme.
Leo Rozanov, Arianna Cox, and Lauri Laatu acknowledge support from COST Action CA24153 (EPIGRAPHY), supported by COST (European Cooperation in Science and Technology).
Christina Reissel acknowledges support from the Swiss National Science Foundation (SNSF) under its postdoctoral mobility fellowship program (Grant No.~22234), and Marius Snella K{\"o}ppel is supported by the NCCR Muoniverse, a National Centre of Competence in Research funded by the SNSF (Grant No.~51NF-0\_229254).
Benedict Armstrong and T. Konstantin Rusch were supported by the Hector Foundation.
Yuan-Tang Chou acknowledges partial support from the Yushan Fellow Program of the Ministry of Education, Taiwan (Grant No.~MOE-115-YSFMS-0002-004-P1).
Christopher Edward Brown, Sabrina Giorgetti, Maciej Mikolaj Glowacki, and Sioni Paris Summers are supported by the Eric \& Wendy Schmidt Fund for Strategic Innovation through the CERN Next Generation Triggers project (Grant Agreement No.~SIF-2023-004).
Oleksandr Borysov, Rotem Dover, and Noam Tal Hod are supported by a research grant from the Estate of Dr.\ Moshe Gl{\"u}ck, the ISRAEL SCIENCE FOUNDATION (Grant No.~1235/24), the Anna and Maurice Boukstein Career Development Chair, the Benoziyo Endowment Fund for the Advancement of Science, the Estate of Emile Mimran, the Estate of Betty Weneser, a research grant from the Estate of Gerald Alexander, a research grant from the Potter's Wheel Foundation, a research grant from Adam Glickman and the Sassoon \& Marjorie Peress Legacy Fund, and the Deloro Center for Space and Optics.
Eilam Gross and Nilotpal Kakati are supported by Minerva Grant No.~715027 and by Grant No.~2024220 from the United States--Israel Binational Science Foundation (BSF).
All five are also supported by the Krenter-Perinot Center for High-Energy Particle Physics and by the Knell Family Institute for Artificial Intelligence.

This work used resources of the National Energy Research Scientific Computing Center (NERSC), a DOE Office of Science User Facility supported under Contract No.~DE-AC02-05CH11231, under award DDR-ERCAP0034643 and project amsc011-2026; the National Research Platform~\cite{10.1145/3708035.3736060}, supported by NSF Awards CNS-1730158, ACI-1540112, ACI-1541349, OAC-1826967, OPP-2042807, OAC-2112167, CNS-2100237, and CNS-2120019 and by community partners; the Imperial College Research Computing Service (\url{http://doi.org/10.14469/hpc/2232}); the BeoShock high-performance computing cluster at Wichita State University; the Experimental Computing Laboratory (\href{https://excl.ornl.gov/}{ExCL}) at Oak Ridge National Laboratory, supported by the DOE Office of Science under Contract No.~DE-AC05-00OR22725; and the AMD Heterogeneous Accelerated Compute Cluster at ETH Zurich, donated by AMD.
Work was performed in the Dietrich School Electronics Shop Core Facility (RRID:SCR\_025113) of the University of Pittsburgh, which supported, in part, the services and instruments used in this project.
\end{acknowledgments}

\section*{Data Availability}
No new dataset was created for this Roadmap.
The contributions use publicly available datasets, including the hls4ml LHC jet dataset~\cite{pierini_hls4ml_2020}, the LHC dataset for unsupervised new physics detection~\cite{govorkova2021lhcphysicsdatasetunsupervised}, COLLIDE-2V~\cite{Moreno:2025collide}, the CMS HGCAL trigger cell dataset~\cite{shenoy:2023}, the MicroBooNE public datasets~\cite{Cerati:2023rtv,MicroBooNE:2022inclusive,MicroBooNE:2022nue}, and TIDMAD~\cite{Fry2024TIDMAD}.
Open-source software described here includes hls4ml~\cite{fastml_hls4ml}, Alkaid~\cite{Sun:2026alkaid}, HGQ~\cite{hgq}, and pyrtlnet~\cite{pyrtlnet-github}.
Requests for data should be sent to the authors of the corresponding contribution.

\section*{Conflicts of Interest}
Thea Aarrestad, Javier Duarte, Philip Harris, Ryan Kastner, and Alexander Tapper are members of the Board of Directors of the Fast ML Research Foundation, a nonprofit organization described in one section of this article.
Some authors are employed by companies that develop or use technologies related to this article: Bu{\u{g}}ra Ceylan, Suleyman Demirsoy, and Alisa Nikiforova (Altera); Stephen Neuendorffer (AMD); Joey McClenaghan (General Atomics); Jen Switzer (Google); Luca Buonanno, James Ignowski, John Moon, and Aishwarya Natarajan (HPE Labs); Romina Soledad Molina (KaleidoForge); Ramya Gurunathan and Adam Thompson (NVIDIA); and David Burnette and Harish Jamakhandi (Siemens EDA).
AMD, Altera, and Intel sponsored the conference.
As sponsors, they had no role in the content of this article beyond the contributions of the authors listed above.
Company support for individual authors is listed in the Acknowledgments.
No other conflicts of interest have been declared.

\section*{AI Use Disclosure}
Claude Code (Anthropic), with models Opus 5.5 and 5.6, was used to prepare the \LaTeX{} templates, draft and edit text for language, consistency, and length, and assist with preparing figures.
The authors provided the source material, directed this work, reviewed and revised the output, and take full responsibility for the content.

\bibliography{references}

\end{document}